\documentclass[12pt]{article}
\pdfoutput=1
\usepackage{putex}
\usepackage{graphicx}
\usepackage{caption}
\usepackage{amsmath}
\usepackage{amssymb}
\usepackage{array}
\usepackage{bm}
\usepackage{multirow}
\usepackage{mathtools}
\usepackage{comment}
\usepackage{subcaption}
\usepackage{epstopdf}
\usepackage{enumerate}
\usepackage{cite}
\usepackage{youngtab}
\usepackage{tensor}
\usepackage{slashed}
\usepackage[aligntableaux=center]{ytableau}
\usepackage[utf8]{inputenc}
\usepackage{rotating}
\usepackage{bigfoot}
\usepackage[
      colorlinks=true,
      linkcolor=blue,
      urlcolor=blue,
      filecolor=black,
      citecolor=red,
      linktocpage=true
      ]{hyperref}
\usepackage{braket}
\usepackage{color}
\usepackage{mathrsfs}
\usepackage{enumitem}

\newcommand {\beq} {\begin {equation}}
\newcommand {\eeq} {\end {equation}}

\newcommand {\bes} {\begin {equation*}}
\newcommand {\ees} {\end {equation*}}

\newcommand{\es}[2] {\begin{equation} \label{#1} \begin{split} #2 \end{split} \end{equation}}

\newcommand{\cA}{{\mathcal A}}
\newcommand{\cB}{{\mathcal B}}
\newcommand{\cC}{{\mathcal C}}

\newcommand{\cE}{{\mathcal E}}
\newcommand{\cF}{{\mathcal F}}
\newcommand{\cG}{{\mathcal G}}
\newcommand{\cH}{{\mathcal H}}

\newcommand{\cK}{{\mathcal K}}
\newcommand{\cL}{{\mathcal L}}

\newcommand{\cO}{{\mathcal O}}
\newcommand{\cP}{{\mathcal P}}

\newcommand{\cR}{{\mathcal R}}
\newcommand{\cS}{{\mathcal S}}

\newcommand{\cM}{{\mathcal M}}

\newcommand   \zb  {\bar{z}}

\newcommand{\rmd}{\mathrm{d}}

\newcommand{\bea}{\begin{equation}\begin{aligned}}
\newcommand{\eea}[1]{\label{#1}\end{aligned}\end{equation}}

\def\ie{\begin{equation}\begin{aligned}}
\def\fe{\end{aligned}\end{equation}}

\numberwithin{equation}{section}

\def\<{\langle}
\def\>{\rangle}

\newcommand{\ii} {\mathrm{i}}

\begin{document}

\preprint{Imperial--TP--2026--KN--1}

\institution{oxford}{Mathematical Institute, University of Oxford,
Woodstock Road, Oxford, OX2 6GG, UK }
\institution{imperial}{Abdus Salam Centre for Theoretical Physics, Imperial College London, London SW7 2AZ, UK}
\institution{china}{Institute of Theoretical Physics, Chinese Academy of Sciences, Beijing 100190, China}
\institution{chinaa}{School of Physical Sciences, University of Chinese Academy of Sciences, Beijing 100049, China}

\title{AdS$_3\times \text{S}^3$ Virasoro-Shapiro amplitudes with mixed NSNS-RR flux}

\authors{Luis F. Alday,\worksat{\oxford} Shai M. Chester,\worksat{\imperial} Kiarash Naderi,\worksat{\imperial} and De-liang Zhong\worksat{\china,\chinaa}  }

\abstract{
We compute scattering of closed string modes in tree level type IIB string theory on AdS$_3\times \text{S}^3\times \text{M}_4$ for general mixed NSNS-RR flux in an expansion around flat space. For both $\text{M}_4=\text{K}3$ and $\mathbb{T}^4$, we consider the full Kaluza-Klein (KK) tower of the half-BPS multiplets containing the dilaton, whose tree-level amplitudes coincide. For $\mathbb{T}^4$, we consider correlators of all five half-BPS multiplets that together contain the 20 moduli (as well as their higher KK towers), which transform as $\mathbf{1}\oplus\mathbf{4}$ under an $\text{SO}(4)$ flavor symmetry that emerges in the planar limit. In all cases, we combine the block expansion with a novel worldsheet ansatz, that includes insertions of the NSNS $B$-field, to compute the first AdS correction. We then extract CFT data at strong coupling and mixed flux, which we verify against independent pure NSNS and string field theory calculations. Lastly, we provide evidence for our worldsheet ansatz from the pure spinor formalism.
}
\date{}

\maketitle

\tableofcontents

\section{Introduction}\label{sec:intro}

Graviton scattering is one of the most basic observables in quantum gravity. In flat space string theory, this is famously computed at any energy (but leading order in the string coupling) by the Virasoro-Shapiro amplitude:
\es{flatVS}{
\frac{\Gamma(-S)\Gamma(-T)\Gamma(-U)}{\Gamma(S+1)\Gamma(T+1)\Gamma(U+1)}=-\frac{1}{3U^2}\int \mathrm{d}^2 z |z|^{-2S-2}|1-z|^{-2T-2}+\text{crossed}\,,
}
where $S$, $T$ and $U=-S-T$ are Mandelstam variables, and we have also written it as an integral in the 2d worldsheet theory. It is not yet understood how to compute graviton scattering in a general curved spacetime from string theory. Indeed, even for string theory in anti-de Sitter (AdS) spacetime, which in principle is related to a conformal field theory (CFT) according to AdS/CFT \cite{Maldacena:1997re}, there is no top down derivation of tree level graviton scattering at finite AdS radius. The reason is that string theory in AdS often requires non-zero Ramond-Ramond (RR) flux, and the standard Neveu-Schwarz-Ramond (NSR) worldsheet formalism cannot handle finite RR flux.

Alternative worldsheet formalisms have been proposed to address this problem. The pure spinor formalism was worked out for $\text{AdS}_5\times \text{S}^5$ in \cite{Berkovits:2000fe}. Recently, it was used to compute three-point functions of protected operators \cite{Alday:2026xfe}, and even part of the answer for tree level graviton scattering to all orders in a small AdS curvature (i.e. large 't Hooft coupling $\lambda$) expansion \cite{Alday:2026pij}. Another worldsheet formalism is the Green-Schwarz string \cite{Green:1981yb}, whose quantization is not known, but at tree level can in principle be solved for finite $\lambda$ using integrability \cite{Bena:2003wd,Metsaev:1998it}. This was accomplished in practice for scaling dimensions using the quantum spectral curve (QSC) \cite{Gromov:2013pga}, and very recently for certain three-point functions \cite{Ekhammar:2026sli}. String field theory has also been used to compute scaling dimensions at large $\lambda$ \cite{Alday:2026jkn,Cho:2026kue} and, more recently, four-point functions in the same limit \cite{Cho:2026agh}. For four-point functions, however, no top-down approach has yet computed the answer at finite $\lambda$ or gone beyond the first correction at large $\lambda$ for $\text{AdS}_5\times \text{S}^5$ \cite{Cho:2026agh}.

Instead, progress on tree level AdS graviton scattering in a large $\lambda$ expansion has been made using a bottom up approach called the worldsheet bootstrap~\cite{Alday:2023jdk}. The strict flat space limit, i.e. $\lambda\to\infty$, of the holographic correlator is given by a Borel transform of the Mellin transform of the correlator \cite{Penedones:2010ue}. The worldsheet bootstrap supposes that $\lambda^{-\frac{1}{2}}$ corrections are also given by the same Borel transform, which has been recently justified from the pure spinor perspective \cite{Alday:2026pij}. One then assumes that the $\lambda^{-m/2}$ (i.e. AdS radius $R_\text{AdS}^{-2m}$ with $m\in \mathbb{Z}_{\geq 0}$) correction is given by worldsheet integrals similar to \eqref{flatVS}, except the integrand is now an ansatz formed from functions of $(z,\bar{z})$ given by single valued multiple polylogarithms (SVMPLs) of weight $3m$ times polynomials in $S,T$ of degree $2m$. The worldsheet bootstrap demands the equivalence of this ansatz to the block expansion, which thereby fixes the coefficients of the polynomials in the ansatz.

This program has been carried out for type IIB string theory on $\text{AdS}_5\times \text{S}^5$ \cite{Alday:2022uxp,Alday:2022xwz,Alday:2023mvu,Fardelli:2023fyq,Wang:2025pjo,Alday:2026ukh,Ekhammar:2026deo,Ekhammar:2026pxr} and type IIA string theory on $\text{AdS}_4\times \mathbb{CP}^3$ \cite{Chester:2024esn}, as well as open string scattering on flavor branes in these theories \cite{Alday:2024yax,Alday:2024ksp,Wang:2025owf,Chester:2026lro}. In all these cases, the first AdS correction was completely fixed by the worldsheet bootstrap, while subsequent corrections required further input from CFT data fixed by integrability \cite{Cavaglia:2014exa,Gromov:2014bva}, or the low energy expansion as fixed by supersymmetric localization \cite{Binder:2019jwn,Chester:2020dja,Binder:2019mpb,Behan:2023fqq,Chester:2022sqb}. The result can be used to read off the large $\lambda$ expansion of the scaling dimension and OPE coefficient squared of the leading Regge trajectory (LRT), parameterized by spin $\ell$ and R-symmetry charge $p$, which is the only family of states in these correlators which is not degenerate at large $\lambda$.

This program was recently extended to type IIB string theory on $\text{AdS}_3\times \text{S}^3\times \text{M}_4$, where $\text{M}_4$ can be either K3 or $\mathbb{T}^4$, which is dual to the so-called D1-D5 CFT~\cite{Maldacena:1997re,Seiberg:1999xz,David:2002wn,Aharony:2024fid}. In this case of holographic duality, unlike the aforementioned higher dimensional cases, one can turn on both RR and NSNS flux. The AdS/CFT dictionary thus takes the form~\cite{Berkovits:1999im}
\es{dictionary}{
\lambda\equiv \frac{R_\text{AdS}^4} {\ell_s^4}=g_s^2N^2+k^2\,,\qquad q\equiv \frac{k}{\sqrt{\lambda}}\,,
}
where $\ell_s$ is the string length, $g_s$ is the 10d string coupling, $N$ and $k$ are the number of units of RR and NSNS flux through $\text{S}^3$, respectively, and $q$ parametrizes the ratio of NSNS to RR flux (i.e.\ $q=0$ is pure RR, $q=1$ is pure NSNS; also $|q|\in [0,1]$). The pure NSNS case can be solved using the standard NSR formalism in terms of a Wess-Zumino-Witten (WZW) model \cite{Giveon:1998ns,Maldacena:2000hw,Maldacena:2000kv,Maldacena:2001km}, while the mixed flux case is as hard as higher dimensions. We consider the KK tower of half-BPS multiplets whose lowest mode is the dilaton; the tree level correlator of these operators is not sensitive to $\text{M}_4$ and thus is identical for K3 and $\mathbb{T}^4$. We can then apply the worldsheet bootstrap, using the same worldsheet ansatz as the higher dimensional cases, to get a unique answer for the first $\lambda^{-1/2}$ AdS correction \cite{Chester:2024wnb,Jiang:2025oar,Jiang:2026xnh}.

It is not, however, immediately obvious what ratio $q$ of NSNS to RR flux this bottom up result applies to. While the quantum spectral curve has been proposed for the pure RR case \cite{Cavaglia:2021eqr,Ekhammar:2021pys,Cavaglia:2022xld}, it has so far only been used to extract strong coupling data for a family of states that do not appear in studied correlators \cite{Ekhammar:2026ykk}, and not the leading Regge trajectory. Instead, string field theory was used in \cite{Alday:2026jkn} to compute the leading Regge trajectory scaling dimension at large $\lambda$ and arbitrary $q$, which showed that the worldsheet bootstrap solution of \cite{Chester:2024wnb,Jiang:2025oar} applied to the pure RR case $q=0$.

In this paper, we extend the pure RR result of \cite{Chester:2024wnb,Jiang:2025oar} in two ways. Firstly, we generalize the worldsheet ansatz to accommodate mixed flux. In particular, the previously used worldsheet ansatz was motivated by considering the bosonic Polyakov action, and expanding the AdS spacetime metric around flat space to $m$ orders \cite{Alday:2023jdk}. The $\lambda^{-m/2}$ AdS correction to four-point closed string scattering then receives a contribution from an integrated $4+m$-point function in flat space bosonic string theory, which led to the aforementioned ansatz of weight $3m$ SVMPLs multiplied by degree $2m$ polynomials in $S,T$. Turning on NSNS flux introduces a $B$-field coupling of order $q\lambda^{-1/4}$.
For $2r$ such insertions at order $q^{2r}\lambda^{-r/2}$, our ansatz uses
SVMPLs of weight $4r$ multiplied by homogeneous polynomials of degree $3r$
in $S,T$.\footnote{With $m$ insertions of the metric correction and $a$ insertions of the $B$-field, the contribution is of order $q^a\lambda^{-(2m+a)/4}$. After integration by parts, our ansatz for even $a=2r$ consists of SVMPLs of weight $3m+4r$ multiplied by homogeneous polynomials in $S,T$ of degree $2m+3r$. For odd $a=2r+1$, we use $(z-\bar z)$ times SVMPLs odd under $z\leftrightarrow\bar z$ of weight $3m+4r+2$ multiplied by polynomials of degree $2m+3r$ and, for $m+r>0$, also of weight $3m+4r+1$ multiplied by polynomials of degree $2m+3r-1$.} Note that these $B$ insertions lead to corrections to CFT data for every order in $\lambda^{-1/4}\sim R_\text{AdS}^{-1}$, unlike the pure RR case where we only had $\lambda^{-1/2}\sim R_\text{AdS}^{-2}$ corrections.\footnote{The exception was the first $\lambda^{-1/4}$ correction to scaling dimensions, which took a universal form in the pure RR cases in both AdS$_3$ and the higher dimensional cases. This correction was shown in \cite{Caron-Huot:2024tzr,Chester:2026lro} to correspond to shadow invariance of the scaling dimension, while the normalization of OPE coefficients could be chosen so that they only included $\lambda^{-1/2}$ corrections.}

The second generalization we consider is special to the $\mathbb{T}^4$ theory. This theory has twenty moduli, which correspond to five half-BPS multiplets, each of which includes four marginal operators. In the planar limit, T-duality gives this theory an enhanced $\text{SO}(4)$ symmetry \cite{Taylor:2007hs}, where four of these multiplets $\cO^I$ transform as a vector with $I=1,2,3,4$, and one as a singlet $\cO$.\footnote{The K3 theory has an $\text{SO}(21)$ symmetry in the supergravity limit~\cite{Rastelli:2019gtj}, which rotates the 21 half-BPS multiplets that correspond to the 84 moduli, but this symmetry is broken by stringy corrections even at tree level.} The previous bootstrap studies considered $\langle\cO\cO\cO\cO\rangle$ as well as higher KK modes, which as discussed also applies to the K3 theory. Here, we also consider $\langle\cO\cO\cO^I\cO^J\rangle$ and $\langle\cO^I\cO^J\cO^K\cO^L\rangle$ as well as their higher KK modes. For $\langle\cO\cO\cO\cO\rangle$ and $\langle\cO\cO\cO^I\cO^J\rangle$, the worldsheet parity restricts us to even insertions of $B$, while for $\langle\cO^I\cO^J\cO^K\cO^L\rangle$ the existence of the $\epsilon^{IJKL}$ structure allows for odd insertions of $B$.

In all cases, we use the worldsheet bootstrap to fix up to the $\lambda^{-1/2}$ correction to the correlators for finite $q$ in terms of three coefficients for $\langle\cO\cO\cO\cO\rangle$, four for $\langle\cO\cO\cO^I\cO^J\rangle$, and four for $\langle\cO^I\cO^J\cO^K\cO^L\rangle$. These remaining coefficients can be fixed by comparing CFT data of the LRT to string field theory and to the $q=1$ pure NSNS case, whose scaling dimensions were computed for finite $k$ in \cite{Ferreira:2017pgt}, and whose OPE coefficients we compute here. We can then read off the large $\lambda$ and finite $q$ CFT data of families of states that are not degenerate at large $\lambda$. For $\langle\cO^I\cO^J\cO^K\cO^L\rangle$, this includes the standard singlet $(\mathbf1,\mathbf1)$ LRT as well as states in the rank-2 symmetric traceless ($T{}=(\mathbf3,\mathbf3)$), the self-dual ($\mathrm{SD}{}=(\mathbf3,\mathbf1)$), and anti-self-dual ($\mathrm{ASD}{}=(\mathbf1,\mathbf3)$) irreps. The cross channel of $\langle\cO\cO\cO^I\cO^J\rangle$ also gives us access to a family of states in the vector ($V{}=(\mathbf2,\mathbf2)$) irrep.\footnote{There are two such families, which we denote as $V_+$ and $V_-$, with worldsheet $\mathrm{SU}(2)$ spins $(p-2)/2$ and $p/2$, respectively. In fact, for $p \geq 2$, two vector LRT states are degenerate at large $\lambda$, but at $p=1$, only $V_-$ appears. For $p\geq 2$, we compute the individual scaling dimensions perturbatively around $q=1$ and obtain weighted sums of the CFT data at general $q$.} The scaling dimensions of these states are
\es{introDelta}{
\Delta_{\mathbf{1}}
&= \sqrt{2\ell}\,\lambda^{1/4}-1
+\frac{2p^2+\ell(3\ell-2)(1-q^2)}
{4\sqrt{2\ell}\lambda^{1/4}}
+\mathcal{O}(\lambda^{-3/4})\,,
\\
\Delta_{V_-}|_{p=1}
&= \sqrt{2(\ell+1)}\,\lambda^{1/4}-1
+\frac{8q^2+(1-q^2)
(\ell+1)(3\ell-1)}{4\sqrt{2(\ell+1)}\lambda^{1/4}}
+\mathcal{O}(\lambda^{-3/4})\,,
\\
\Delta_T
&= \sqrt{2(\ell+2)}\,\lambda^{1/4}-1
+\frac{2p^2+3\ell(\ell+2)(1-q^2)}
{4\sqrt{2(\ell+2)}\lambda^{1/4}}
+\mathcal{O}(\lambda^{-3/4})\,,
\\
\Delta_{\mathrm{SD}}
&= \sqrt{2(\ell+1)}\,\lambda^{1/4}-1-q
+\frac{2p^2+(3\ell^2+2\ell+1)(1-q^2)}
{4\sqrt{2(\ell+1)}\lambda^{1/4}}
+\frac{\ell q(1-q^2)}{\sqrt{\lambda}}
+\mathcal{O}(\lambda^{-3/4})\,,
\\
\Delta_{\mathrm{ASD}}
&= \sqrt{2(\ell+1)}\,\lambda^{1/4}-1+q
+\frac{2p^2+(3\ell^2+2\ell+1)(1-q^2)}
{4\sqrt{2(\ell+1)}\lambda^{1/4}}
-\frac{\ell q(1-q^2)}{\sqrt{\lambda}}
+\mathcal{O}(\lambda^{-3/4})\,,
}
while the OPE coefficients are described in the main text. In each case, $\ell$ is the spin of the bottom component. On these trajectories, $\ell$ is positive even for $\mathbf1$, non-negative even for $T$ and odd for SD, ASD and $V_-$. The $\text{SU}(2)\times \text{SU}(2)$ R-symmetry irrep of the bottom component is $\left(\frac{p-1}{2},\frac{p-1}{2}\right)$. Note that for the SD and ASD states we have $q$-dependence at orders $\lambda^0$ and $\lambda^{-1/2}$ from odd $B$ insertions multiplying $\epsilon^{IJKL}$. The singlet LRT scaling dimension matches results from the string field theory calculation in \cite{Alday:2026jkn}, and we obtained and checked the other results using new string field theory calculations for these states. Finally, we generalized the pure spinor methods of \cite{Alday:2026pij} to our mixed flux case, which allows us to compute part of the worldsheet answer and thereby give more evidence for our worldsheet ansatz.

The rest of this paper is organized as follows. In Section~\ref{sec:corr}, we discuss the correlators, their block expansions, and the strong coupling expansion. In Section~\ref{sec:lrt-states}, we discuss the explicit construction of the states discussed above in the WZW model that describes the pure NSNS theory. In Section~\ref{sec:ope}, we compute their scaling dimensions using string field theory, and also their OPE coefficients in the pure NSNS theory. In Section~\ref{sec:ansatz}, we discuss the worldsheet ansatz for the mixed flux theory and compute the first AdS correction for various correlators. In Section~\ref{sec:ope-vs}, we extract the CFT data and study low- and high-energy limits. We conclude in Section \ref{sec:conclusion} with a review of our results and a discussion of future directions. Technical details of the calculations are given in the various Appendices, which also include the check using the pure spinor formalism.

\section{Half-BPS correlators}\label{sec:corr}

In this section, we review the CFT setup for computing four-point functions in type IIB string theory on $\text{AdS}_3\times \text{S}^3\times\mathbb{T}^4$. The framework has been discussed extensively in \cite{Chester:2024wnb,Jiang:2025oar,Jiang:2026xnh}, so we summarize only the ingredients needed for our analysis.

\paragraph{Symmetry group.}

The global superconformal symmetry of the two-dimensional CFT is $\text{PSU}(1,1|2)_L\times \text{PSU}(1,1|2)_R$, acting on the left- and right-moving sectors. Its bosonic subgroup, up to discrete quotients, is
\beq
\text{SL}(2,\mathbb R)_L\times \text{SU}(2)_L\times \text{SL}(2,\mathbb R)_R\times \text{SU}(2)_R\, ,
\eeq
which corresponds to the isometry group $\text{SO}(2,2)\times \text{SO}(4)$ of the $\mathrm{AdS}_3\times \text{S}^3$ background.

Each operator is characterized by its left- and right-moving conformal weights $(h,\bar h)$ and $\text{SU}(2)$ quantum numbers $(\mathbf{j}^\prime,\bar{\mathbf{j}}^\prime)$. Its scaling dimension $\Delta$ and spin $\ell$ are given by
\beq
\Delta=h+\bar h,\qquad \ell=h-\bar h\, .
\eeq

\paragraph{Kaluza--Klein modes.}

Compactifying the tensor multiplets of six-dimensional $\mathcal N=(2,2)$ supergravity on $\text{S}^3$ gives five Kaluza--Klein (KK) towers~\cite{Rastelli:2019gtj} transforming as a vector under $\text{SO}(5)$ flavour symmetry. This flavour symmetry of supergravity is broken to $\text{SO}(4)$ in string theory~\cite{Taylor:2007hs}. For each KK level $p\geq1$, we denote these half-BPS operators by $\cO_p$ and $\cO_p^I$ ($I=1,\ldots,4$), transforming as a singlet and a vector under $\text{SO}(4)$, respectively. They all have quantum numbers
\beq
h=\mathbf{j}^\prime=\bar h=\bar{\mathbf{j}}^\prime=\frac{p}{2}\, .
\eeq

\subsection{Superconformal kinematics in position space}

All operators transform in the $(p/2,p/2)$ representation
of $\text{SU}(2)_L\times \text{SU}(2)_R$. Suppressing the flavour index when present,
we use spinor polarizations $(y^\alpha,\bar y^{\dot\alpha})$ to write
\beq
\cO_p(x,\bar x;y,\bar y)
=
\cO_p^{\alpha_1\cdots\alpha_p,\dot\alpha_1\cdots\dot\alpha_p}
(x,\bar x)\,
y_{\alpha_1}\cdots y_{\alpha_p}\,
\bar y_{\dot\alpha_1}\cdots\bar y_{\dot\alpha_p}\, .
\eeq
The basic kinematic building blocks are
\beq
x_{ij}=x_i-x_j,
\qquad \bar x_{ij}=\bar x_i-\bar x_j, \qquad
y_{ij}=\epsilon_{\alpha\beta}y_i^\alpha y_j^\beta,
\qquad \bar y_{ij}
=\epsilon_{\dot\alpha\dot\beta}
\bar y_i^{\dot\alpha}\bar y_j^{\dot\beta}.
\eeq
These define the conformal and R-symmetry cross ratios,
\beq
x=\frac{x_{12}x_{34}}{x_{13}x_{24}},
\qquad
\bar x=\frac{\bar x_{12}\bar x_{34}}
{\bar x_{13}\bar x_{24}},\qquad
\alpha=\frac{y_{13}y_{24}}{y_{12}y_{34}},
\qquad
\bar\alpha=\frac{\bar y_{13}\bar y_{24}}
{\bar y_{12}\bar y_{34}}.
\eeq
We also use $\mathsf U=x\bar x$, $\mathsf V=(1-x)(1-\bar x)$,
$\sigma=\alpha\bar\alpha$ and $\rho=(1-\alpha)(1-\bar\alpha)$. Suppressing flavour indices, we write the four point as
\beq
\langle p_1p_2p_3p_4\rangle
=\mathbf K\,
\cG_{p_1p_2p_3p_4}(x,\bar x;\alpha,\bar\alpha)\, ,
\eeq
where the kinematic prefactor is
\beq
 \mathbf K=(\bm g_{12}\bm g_{34})^L
 \prod_{i<j}\bm g_{ij}^{\max(p_i+p_j-\Sigma,0)}\, ,
\eeq
with $\bm g_{ij}=y_{ij}\bar y_{ij}/(x_{ij}\bar x_{ij})$ and
\beq\label{extremL}
 \Sigma=\frac12\sum_{i=1}^4 p_i\, ,\qquad
 L=\min_i\{p_i,\Sigma-p_i\}\, .
\eeq
We restrict to configurations with integer $\Sigma$ and $L\geq 1$. Throughout this paper, we normalize the two-point functions of the half-BPS operators so that $\langle(\cO_p)_1(\cO_p)_2\rangle=\bm g_{12}^p$ and $\langle(\cO_p^I)_1(\cO_p^J)_2\rangle=\delta^{IJ}\bm g_{12}^p$. The superconformal Ward identities constrain the correlator to the form~\cite{Rastelli:2019gtj}
\beq
\cG=\cG_0+
(1-x\alpha)(1-\bar x\bar\alpha)\,
\cH(x,\bar x;\alpha,\bar\alpha)\, .
\eeq
Here $\cG_0$ is coupling-independent. The \textit{reduced correlator} $\cH$ contains protected and unprotected contributions and has degree $L-1$ in each of $\alpha$ and $\bar\alpha$.

\paragraph{$\text{SO}(4)$ flavour structure.}

We now restore the $\text{SO}(4)$ flavour structure and decompose the reduced correlator in each case as
\beq\label{eq:ads-s-flavour}
\begin{aligned}
 \langle\cO_{p_1}\cO_{p_2}\cO_{p_3}\cO_{p_4}\rangle
 &\;\longmapsto\; \cH\, ,\\
 \langle\cO_{p_1}\cO_{p_2}\cO^I_{p_3}\cO^J_{p_4}\rangle
 &\;\longmapsto\; \cH^{IJ}=\delta^{IJ}\,\cH_{\rm mix}\, ,\\
 \langle\cO^I_{p_1}\cO^J_{p_2}\cO^K_{p_3}\cO^L_{p_4}\rangle
 &\;\longmapsto\; \cH^{IJKL}
 =\delta^{IJ}\delta^{KL}\,\cH_s+\delta^{IL}\delta^{JK}\,\cH_t 
 +\delta^{IK}\delta^{JL}\,\cH_u+\epsilon^{IJKL}\,\cH_\epsilon\, .
\end{aligned}
\eeq
Here $\epsilon^{1234}=1$ and we suppress the arguments
$(x,\bar x;\alpha,\bar\alpha)$ for simplicity.

The decomposition of $\cH^{IJKL}$ is not yet organized into irreducible representations of $\text{SO}(4)$. To obtain the irreducible components, we use the four projectors associated with the decomposition of $\mathbf4\otimes\mathbf4$:
\beq \label{eqn-SO4projector}
\begin{aligned}
 P_{(\mathbf1,\mathbf1)}^{IJKL}
 &=\tfrac14\delta^{IJ}\delta^{KL}\, ,\\
 P_{(\mathbf3,\mathbf3)}^{IJKL}
 &=\tfrac12\bigl(\delta^{IK}\delta^{JL}+\delta^{IL}\delta^{JK}\bigr)
   -\tfrac14\delta^{IJ}\delta^{KL}\, ,\\
 P_{(\mathbf3,\mathbf1)}^{IJKL}
 &=\tfrac14\bigl(\delta^{IK}\delta^{JL}-\delta^{IL}\delta^{JK}+\epsilon^{IJKL}\bigr)\, ,\\
 P_{(\mathbf1,\mathbf3)}^{IJKL}
 &=\tfrac14\bigl(\delta^{IK}\delta^{JL}-\delta^{IL}\delta^{JK}-\epsilon^{IJKL}\bigr)\, .
\end{aligned}
\eeq

\paragraph{Crossing.}

Let $\cP=\mathbf K(1-x\alpha)(1-\bar x\bar\alpha)$ be the prefactor of the reduced correlator. Denoting by prime the quantities that are obtained by applying any of the crossing transformations listed below, we have $\cH=(\cP'/\cP)\cH'$. The crossing factor $\cP'/\cP$ is the same for all flavour configurations:
\beq\label{eq:ads-s-crossing}
\begin{array}{c|cccc}
 \text{Points} & \text{Channels} & x' & \alpha' & \cP'/\cP \\\hline
 1\leftrightarrow3 & S\leftrightarrow T & 1-x & \alpha/(\alpha-1) & (\mathsf U/\mathsf V)^L\rho^{L-1} \\
 2\leftrightarrow3 & S\leftrightarrow U & 1/x & 1/\alpha & (\mathsf U\sigma)^{L-1} \\
 1\leftrightarrow2 & T\leftrightarrow U & x/(x-1) & 1-\alpha & 1/\mathsf V
\end{array}
\eeq
Barred variables transform likewise. KK charges are permuted together with the external operators. For four vectors, the subscripts $s,t,u$ are permuted in the same way as the corresponding channels. Thus, $1\leftrightarrow2$ swaps $\cH_t$ and $\cH_u$ and fixes $\cH_s$. The antisymmetry of $\epsilon^{IJKL}$ gives $\cH_\epsilon$ a minus sign in each case.

\subsection{$\mathrm{AdS}_3\times \text{S}^3$ Mellin amplitude}
\label{sec:ads-s-mellin}

To the orders considered in this paper, the components of the reduced correlator above, except for the $\cH_\epsilon$ term, are even under $x\leftrightarrow\bar x$, while the $\cH_\epsilon$ term is odd and its Mellin transform needs to be defined separately.\footnote{\label{fn:parity}
For $L=1$, these statements are exact since $\cH$ is independent of $\alpha,\bar\alpha$. For $L\geq2$, the simultaneous exchange $(x,\alpha)\leftrightarrow(\bar x,\bar\alpha)$ also allows terms proportional to $(x-\bar x)(\alpha-\bar\alpha)$ in the five even components and to $\alpha-\bar\alpha$ in $\cH_\epsilon$. Both types of terms receive contributions only from intermediate states with unequal $\text{SU}(2)$ spins $\mathbf{j}^\prime \neq \bar{\mathbf{j}}^\prime$. For such states, the flat-space amplitude implies that the three-point coefficients vanish at leading order in the near-flat expansion. Since the OPE data $f$ are products of two such coefficients, we have $f_0=f_1=0$, while $f_2$ can be nonzero. With this input, our bootstrap finds that neither type contributes at the orders displayed in~\eqref{eq:ads-s-curvature} for arbitrary KK charges and $q$.}
We denote by $\cH^+$ any of the five functions $\cH$, $\cH_{\rm mix}$, $\cH_s$, $\cH_t$ and $\cH_u$ in \eqref{eq:ads-s-flavour}. For the odd contribution, we strip off the odd factor $x-\bar x$ and define~\cite{Behan:2024srh}
\beq\label{eq:ads-s-odd-epsilon}
 \cH_\epsilon
 =(x-\bar x)
 \cH_\epsilon^-(\mathsf U,\mathsf V;\sigma,\rho)\, ,
\eeq
such that $\cH^-\equiv\cH_\epsilon^-$ is even under $x\leftrightarrow\bar x$.

We define the conventional Mellin amplitudes $M^\pm$ of
$\cH^\pm$ by
\begin{equation}
\begin{aligned}
 \cH^\pm={}&
 \int\frac{\mathrm ds\,\mathrm dt}{(4\pi\ii)^2}\,
 \mathsf U^{\frac{s-p_3-p_4}{2}+L}
 \mathsf V^{\frac{t+p_4-p_1}{2}-L}
 M^\pm(s,t;\sigma,\rho)
 \\
 &\times
 \Gamma\!\left(\frac{p_1+p_2-s}{2}\right)
 \Gamma\!\left(\frac{p_3+p_4-s}{2}\right)
 \Gamma\!\left(\frac{p_1+p_4-t}{2}\right)
 \Gamma\!\left(\frac{p_2+p_3-t}{2}\right)
 \\
 &\times
 \Gamma\!\left(\frac{p_1+p_3-\tilde u_\pm}{2}\right)
 \Gamma\!\left(\frac{p_2+p_4-\tilde u_\pm}{2}\right),
\end{aligned}
\label{eq:ads-s-spacetime}
\end{equation}
where
\begin{equation} \label{eq:Sigma-def}
 s+t+\tilde u_+=2\Sigma-2,\qquad
 s+t+\tilde u_-=2\Sigma-4,\qquad
 \Sigma=\frac12\sum_{i=1}^4p_i.
\end{equation}
Under $2\leftrightarrow3$ in
\eqref{eq:ads-s-crossing}, $x-\bar x\to-(x-\bar x)/\mathsf U$.
The minus sign cancels that of $\epsilon^{IJKL}$, while the factor $1/\mathsf U$ gives $\tilde u_-=\tilde u_+-2$.

The Mellin transform in \eqref{eq:ads-s-spacetime} maps the spacetime
cross-ratios $(\mathsf U,\mathsf V)$ to the Mellin variables $(s,t)$.
We now perform an analogous transform in the R-symmetry cross-ratios
$(\sigma,\rho)$~\cite{Aprile:2020luw,Aprile:2021mvq}. Since $M^\pm$ are polynomials in $\sigma$ and $\rho$,
this transform is a finite sum. The non-negative integers $m_{ij}=m_{ji}$ specify the powers of $(y_{ij}\bar y_{ij})$ in each term of the polynomial expansion of $\frac{\mathbf K}{\bm g_{12}\bm g_{34}}\cH^\pm$ and satisfy
\begin{equation}
 \sum_{j\neq i}m_{ij}=p_i-1.
\end{equation}
Among $m_{ij}$ only two variables are independent. Choosing $m_{24}$ and $m_{34}$ gives
\begin{equation}
\begin{aligned}
 m_{12}&=p_1+p_2-\Sigma+m_{34},
 &\qquad m_{13}&=p_1+p_3-\Sigma+m_{24},\\
 m_{14}&=p_4-1-m_{24}-m_{34},
 &\qquad m_{23}&=\Sigma-p_1-1-m_{24}-m_{34},
\end{aligned}
\end{equation}
see eq.~\eqref{eq:Sigma-def}. It is convenient to define
\begin{equation}
 m_s=m_{12}+m_{34},\quad
 m_t=m_{14}+m_{23},\quad
 m_u=m_{13}+m_{24},\quad
 m_s+m_t+m_u=\Sigma-2.
\end{equation}
The $\mathrm{AdS}_3\times \text{S}^3$ Mellin amplitudes $\cM^\pm$ are
then defined by\footnote{For the two additional structures discussed in footnote~\ref{fn:parity}, we strip off $\alpha-\bar\alpha$ and define analogous $\mathrm{AdS}_3\times\mathrm{S}^3$ Mellin amplitudes with $\sum_{j\neq i}m_{ij}=p_i-2$~\cite{Aprile:2025kfk}. Accordingly, $L-1$ in~\eqref{eq:ads-s-sphere} is replaced by $L-2$.}
\begin{equation}
 M^\pm(s,t;\sigma,\rho)
 =
 \sum_{\substack{m_{24},m_{34}\geq0\\
                  m_{24}+m_{34}\leq L-1}}
 \frac{\sigma^{m_{24}}\rho^{L-1-m_{24}-m_{34}}}
      {\prod_{i<j}m_{ij}!}\,
 \cM^\pm(s,t;m_s,m_t).
 \label{eq:ads-s-sphere}
\end{equation}
In the following, we will always refer to \eqref{eq:ads-s-sphere} as Mellin amplitudes. Equations \eqref{eq:ads-s-spacetime}
and \eqref{eq:ads-s-sphere} assume $p_1\geq p_2\geq p_3\geq p_4$.
For other orderings, crossing permutes the external charges and the pairs
$(s,m_s)$, $(t,m_t)$ and $(\tilde u_\pm,m_u)$ with no extra sign. Suppressing $m_s,m_t$, we define the AdS Virasoro--Shapiro (VS) amplitudes by the Borel transform
\begin{equation}
 \cA^\pm(S,T)=\Gamma(\Sigma)
 \int\frac{\mathrm d\eta}{2\pi\ii}\,e^\eta w_\pm(\eta)\,
 \cM^\pm\!\left(\frac{2\sqrt{\lambda}\,S}{\eta}+c_\pm,
               \frac{2\sqrt{\lambda}\,T}{\eta}+c_\pm\right), 
 \label{eq:ads-s-borel}
\end{equation}
where $c_\pm=(2\Sigma-3\pm1)/3$ so that $S+T+U=0$. Here we choose
$w_+(\eta)=\sqrt{\lambda}\,\eta^{-\Sigma-1}$ and
$w_-(\eta)=\lambda^{5/4}\eta^{-\Sigma-2}$.\footnote{
The extra factor of $\lambda^{3/4}$ in $w_-$ puts both leading CFT contributions in~\eqref{eq:ads-s-leading-block} at the same order $\lambda^0$.} The AdS VS amplitude admits the following near-flat expansion
at fixed $q$ and KK charges,
\begin{equation}
 \begin{aligned}
 \cA^+(S,T;m_s,m_t;q)
 &=\cA^{(0)}(S,T)
 +\lambda^{-1/2}\cA^{(1)}(S,T;m_s,m_t;q)
 +\mathcal O(\lambda^{-1}),\\
 \cA^-(S,T;m_s,m_t;q)
 &=\lambda^{-1/4}\cA_\epsilon^{(1/2)}
 +\lambda^{-3/4}\cA_\epsilon^{(3/2)}
 +\mathcal O(\lambda^{-5/4}) .
 \end{aligned}
 \label{eq:ads-s-curvature}
\end{equation}
The odd amplitude vanishes in the flat-space limit. 

\paragraph{Flat limit.}

The flat-space VS amplitude is
\begin{equation}
 \cA^{(0)}(S,T)
 =-\sqrt{p_1p_2p_3p_4}\left(\frac{C_s}{S}+\frac{C_t}{T}+\frac{C_u}{U}\right)
 \frac{\Gamma(1-S)}{\Gamma(1+S)}\frac{\Gamma(1-T)}{\Gamma(1+T)}\frac{\Gamma(1-U)}{\Gamma(1+U)}\, .
 \label{eq:ads-s-flat}
\end{equation}
We fix the overall factor by requiring unit two-point functions. The flavour factors are
\beq
\begin{array}{c|ccc} \hline
 \text{Correlator} & C_s & C_t & C_u \\ \hline
 \langle\cO_{p_1}\cO_{p_2}\cO_{p_3}\cO_{p_4}\rangle
 &1&1&1\\
 \langle\cO_{p_1}\cO_{p_2}\cO^I_{p_3}\cO^J_{p_4}\rangle
 &\delta^{IJ}&0&0\\
 \langle\cO^I_{p_1}\cO^J_{p_2}\cO^K_{p_3}\cO^L_{p_4}\rangle
 &\delta^{IJ}\delta^{KL}&\delta^{IL}\delta^{JK}&\delta^{IK}\delta^{JL} \\ \hline
\end{array} 
\eeq

\paragraph{Supergravity.}

For arbitrary KK charges, the analytic bootstrap gives the tree-level
Mellin amplitude~\cite{Rastelli:2019gtj,Wen:2021lio,Behan:2024srh,Aprile:2025kfk},
\begin{equation}
 \cM_{\rm SG}^+
 =
 -2\sqrt{p_1p_2p_3p_4}\left[
 \frac{C_s}{s-\Sigma+m_s+2}
 +\frac{C_t}{t-\Sigma+m_t+2}
 +\frac{C_u}{\tilde u_+-\Sigma+m_u+2}\right]\, .
\end{equation}
See also~\cite{Giusto:2019pxc} for pairwise equal charges.
Since $\cM_{\rm SG}^-=0$, the $\epsilon^{IJKL}$ channel has no massless poles.

Performing the Borel transform \eqref{eq:ads-s-borel}, we obtain the supergravity part of $\cA^{(1)}$:
\begin{equation}
 \cA_{\rm SG}^{(1)}
 =
 -\frac{(\Sigma-1)\sqrt{p_1p_2p_3p_4}}{6}
 \biggl[
 \frac{C_s(\Sigma-3m_s-4)}{S^2}
 +\frac{C_t(\Sigma-3m_t-4)}{T^2}
 +\frac{C_u(\Sigma-3m_u-4)}{U^2}
 \biggr].
 \label{eq:ads-s-sugra-poles}
\end{equation}

\subsection{CFT data and pole matching}
\label{sec:cft-data}

We expand the reduced four-point functions $\cH^{\pm}$ in the $s$-channel. Here we take $\ell \geq 0$ (and $\ell \geq 1$ in the odd channel) combining contributions of opposite spins. In Mellin space, a single-trace long multiplet of twist $\tau=\Delta-\ell$ gives an infinite series of poles at $s=\tau+2r$ ($r\in \mathbb{Z}_{\geq 0}$) with residues proportional to Mack polynomials~\cite{Mack:2009mi,Dey:2017fab}. Summing over single-trace long multiplets $\mathcal{V}$ and their descendants, we obtain
\begin{equation}
 \left.\cM_{\rm long}^\pm\right|_{s\text{-poles}}
 =
 \sum_{\mathcal V}
 \mathcal C_{\mathcal V}^\pm(m_s,m_t;q)
 \sum_{r=0}^{\infty}
 \frac{
 \mathcal Q_s^\pm(\tilde u_\pm;\tau_{\mathcal V}(q),
                         \ell_{\mathcal V},r)}
 {s-\tau_{\mathcal V}(q)-2r}\,.
 \label{eq:ads-s-mellin-blocks}
\end{equation}
For the reduced correlator, $\mathcal Q_s^+$ is the $d=2$ Mack polynomial
with the shift $(p_i,\tau)\to(p_i+1,\tau+2)$~\cite{Chester:2024wnb,Jiang:2026xnh}.
For the $\epsilon^{IJKL}$ term, stripping $x-\bar x$ from the difference of the
opposite-spin blocks gives the $d=4$ Mack polynomial $\mathcal Q_s^-$
with $(p_i,\tau,\ell)\to(p_i+2,\tau+4,\ell-1)$~\cite{Behan:2024srh}.

At strong coupling, the OPE coefficients scale with $\lambda$. For convenience, we define the rescaled OPE products $f_{\mathcal V}^\pm$ by
\beq \label{eq:prefactor-ope-coeff}
 \mathcal C_{\mathcal V}^\pm
 =\frac{(1+\delta_{\ell,0})\, \pi^3 \,\lambda^{\Sigma/2+1/4}}
 {4^{\tau+\ell}\tau^2\Gamma(\Sigma)
  \sin\!\left[\frac{\pi}{2}(p_1+p_2-\tau)\right]
  \sin\!\left[\frac{\pi}{2}(p_3+p_4-\tau)\right]}
 \,f_{\mathcal V}^\pm\, .
\eeq
Applying \eqref{eq:ads-s-borel} to \eqref{eq:ads-s-mellin-blocks} gives
\begin{equation}
 \left.\cA^\pm\right|_{\text{massive }S\text{-poles}}
 =
 \left.
 \sum_{\mathcal V}f_{\mathcal V}^\pm(m_s,m_t;q)
 \sum_{a=0}^{\infty}
 \lambda^{-a/4}
 R_{\tau_{\mathcal V},\ell_{\mathcal V}}^{(a),\pm}(S,U)
 \right|_{\text{massive }S\text{-poles}} .
 \label{eq:ads-s-borel-blocks}
\end{equation}
With $\widetilde\tau=\tau/\lambda^{1/4}$, the leading kernels are
\begin{equation}
 \begin{aligned}
 R_{\tau,\ell}^{(0),+}(S,U)
 &=\frac{16S^{-\Sigma}\mathrm{T}_\ell(1+2U/S)}
 {\widetilde\tau(\widetilde\tau^2-4S)}\, ,\\
 R_{\tau,\ell}^{(0),-}(S,U)
 &=-\frac{32S^{-\Sigma-1}\mathrm{U}_{\ell-1}(1+2U/S)}
 {\widetilde\tau^2(\widetilde\tau^2-4S)}\, ,
 \end{aligned}
 \label{eq:ads-s-leading-block}
\end{equation}
where $\mathrm{T}_\ell$ and $\mathrm{U}_{\ell-1}$ are Chebyshev polynomials of the first and second kinds, respectively. 

Matching \eqref{eq:ads-s-flat} at $S=n\in\mathbb Z_{>0}$ fixes the
leading twist and weighted sum of $f_0(m_s,m_t)$ over degenerate operators at each spin.
Suppressing these labels, we write
\begin{equation}
 \begin{aligned}
 \tau&=2\sqrt{n}\,\lambda^{1/4}
       +\tau_1(q)+\lambda^{-1/4}\tau_2(q)
       +\lambda^{-1/2}\tau_3(q)+\cdots,\\
 f&=f_0(q)+\lambda^{-1/4}f_1(q)
       +\lambda^{-1/2}f_2(q)
       +\lambda^{-3/4}f_3(q)+\cdots\, .
 \end{aligned}
 \label{eq:ads-s-cft-expansion}
\end{equation}
We match \eqref{eq:ads-s-borel-blocks} at $S=n$ and fixed
$U,m_s,m_t$ to the worldsheet ansatz of Section~\ref{sec:ansatz}.
At order $\lambda^{-1/4}$, $\cA^+$ has no poles and $\cA^-$ has at most
double poles. At order $\lambda^{-1/2}$ the kernel
$R_{\tau,\ell}^{(2),+}$ gives rise to poles of up to fourth order.

The R-symmetry blocks determine a linear transformation
from the internal Mellin coefficients $f(m_s,m_t)$
to the OPE data $f(\mathbf{j}^\prime,\bar{\mathbf{j}}^\prime)$ at fixed R-charges~\cite{Jiang:2026xnh}.
For our purposes we need the following relations
\begin{equation}\label{eq:ads-s-r-projection}
\begin{alignedat}{3}
 &11pp:\qquad
 &&\left.f\right|_{\mathbf{j}^\prime=\bar{\mathbf{j}}^\prime=0}
 &&=\frac{f(p-1,0)}{(p-1)!}\, ,\\
 &1p1p:\qquad
 &&\left.f\right|_{\mathbf{j}^\prime=\bar{\mathbf{j}}^\prime=(p-1)/2}
 &&=\frac{f(0,0)}{(p-1)!}\, ,\\
 &2222:\qquad
 &&\left.f\right|_{\mathbf{j}^\prime=\bar{\mathbf{j}}^\prime=0}
 &&=f(2,0)+\tfrac14\big[f(0,0)+f(0,2)\big]\, .
\end{alignedat}
\end{equation}

\section{Singlet, vector and tensor LRT states} \label{sec:lrt-states}

We now focus on the pure NS-NS theory where one in principle can compute quantities exactly. In this section, we find explicit expressions for the fields that appear as intermediate operators in some of the $\text{SO}(4)$ external operators considered in the previous section. We will collectively refer to these states as the leading Regge trajectory (LRT) states. These LRT states may transform as in the singlet, vector or traceless rank-two tensor (matrix) representation of $\text{SO}(4)$. We will frequently refer to the latter states as tensor LRT states.

As mentioned, the pure NS-NS background has an explicit world-sheet description in terms of Wess-Zumino-Witten (WZW) models \cite{Witten:1983ar} in the NSR formalism. We will exactly follow the conventions spelled out in \cite{Alday:2026jkn}. For the sake of completeness, we will first briefly review the necessary backgrounds, and then focus on finding the LRT states. The singlet LRT states are identified in \cite{Ferreira:2017pgt} and explicit expressions are provided in \cite{Alday:2026jkn}. We will extend these results to vector and tensor LRT states.

\subsection{A brief review of the pure NS-NS world-sheet theory} \label{sec:ws-review}
The world-sheet theory has an $\mathcal{N}=1$ super Lie algebra $\mathfrak{sl}(2,\mathbb{R})_k^{(1)} \oplus \mathfrak{su}(2)_{k}^{(1)} \oplus [\mathfrak{u}(1)^{(1)}]^{4}$. We will denote the decoupled currents of $\mathfrak{sl}(2,\mathbb{R})_k^{(1)}$ and $\mathfrak{su}(2)_{k}^{(1)}$ as $\mathcal{J}^a$ and $\mathcal{K}^a$ with $a\in\{+,-,3\}$ respectively. Similarly, the fermions of $\mathfrak{sl}(2,\mathbb{R})_k^{(1)}$ and $\mathfrak{su}(2)_{k}^{(1)}$ are denoted as $\psi^a$ and $\chi^a$ with $a\in\{+,-,3\}$ respectively. `$a$' labels the corresponding adjoint representation. These fields satisfy the following non-trivial (anti-)commutation relations:
\begin{subequations}
\begin{equation} \label{eq:sl2-r-comm-rel}
      \begin{split}
            [\mathcal{J}^3_n,\mathcal{J}^{\pm}_m] &= \pm \mathcal{J}^{\pm}_{n+m} \ , \quad [\mathcal{J}^3_n,\mathcal{J}^3_m]=-\frac{k+2}{2} n \delta_{n+m,0} \ , \\ &[\mathcal{J}^+_n,\mathcal{J}^-_m] = (k+2) n \delta_{n+m,0} - 2 \mathcal{J}^3_{n+m} \ ,
      \end{split}
\end{equation}
\begin{equation}
      \{\psi^+_r,\psi^-_s\} = k \delta_{r+s,0} \ , \quad \{\psi^3_r,\psi^3_s\} = -\frac{k}{2} \delta_{r+s,0} \ ,
\end{equation}
\end{subequations}
and
\begin{subequations}
\begin{equation}
      \begin{split}
            [\mathcal{K}^3_n,\mathcal{K}^{\pm}_m] &= \pm \mathcal{K}^{\pm}_{n+m} \ , \quad [\mathcal{K}^3_n,\mathcal{K}^3_m]=\frac{k-2}{2} n \delta_{n+m,0} \ , \\ &[\mathcal{K}^+_n,\mathcal{K}^-_m] = (k-2) n \delta_{n+m,0} + 2 \mathcal{K}^3_{n+m} \ ,
      \end{split}
\end{equation}
\begin{equation}
      \{\chi^+_r,\chi^-_s\} = k \delta_{r+s,0} \ , \quad \{\chi^3_r,\chi^3_s\} = \frac{k}{2} \delta_{r+s,0} \ .
\end{equation}
\end{subequations}
In particular, we note that the decoupled currents $\mathcal{J}^a$ form a bosonic affine Lie algebra $\mathfrak{sl}(2,\mathbb{R})_{k+2}$ and similarly, $\mathcal{K}^a$ form an affine Lie algebra $\mathfrak{su}(2)_{k-2}$.\footnote{The equality of the supersymmetric levels of these super affine Lie algebras follows from the criticality of the world-sheet theory, see e.g.\ eq.~(2.7) in \cite{Alday:2026jkn}.} In the NS-sector, we label the representations as follows:\footnote{In Sections~\ref{sec:lrt-states} and~\ref{sec:ope} and Appendix~\ref{app:2-3-pt-functions}, $j^\prime$ denotes the spin of the decoupled $\mathfrak{su}(2)_{k-2}$, while in other sections, $\mathbf{j}^\prime$ denotes the space-time R-symmetry spin which is measured by the \textit{coupled} currents $K^a_0$, see eqs.~\eqref{eq:coupled-currents}.}
\begin{subequations}
\begin{equation} \label{eq:sl2-action}
	\mathcal{J}^\pm_0 \ket{j,m} = (m\pm j) \ket{j,m\pm1} \ , \quad \mathcal{J}^3_0 \ket{j,m} = m \ket{j,m} \ ,
\end{equation}
\begin{equation} \label{eq:su2-action}
	\mathcal{K}^\pm_0 \ket{j^\prime,m^\prime} = \mp (m^\prime\mp j^\prime) \ket{j^\prime,m^\prime\pm1} \ , \quad \mathcal{K}^3_0 \ket{j^\prime,m^\prime} = m^\prime \ket{j^\prime,m^\prime} \ .
\end{equation}
\end{subequations}
In the following, we will write these states as $\ket{j,m} \ket{j^\prime,m^\prime}$, where the first state refers to $\text{AdS}_3$ while the second state refers to $\text{S}^3$. In the R-sector, we label the states as $\ket{j,m,\alpha;j^\prime,m^\prime,\beta;\gamma}$ where $\alpha,\beta,\gamma\in\{+,-\}$.\footnote{Throughout this paper, wherever symbols `$\pm$' appear in mathematical expressions, they are understood as $\pm 1$.} The actions of the decoupled currents are exactly as before while
\begin{subequations}\label{eq:spin-fields-rep}
      \begin{equation} \label{eq:psi-spinfield-0-mode}
	\psi^a_0 \ket{j,m,\alpha;j^\prime,m^\prime,\beta;\gamma}=(t^a_\gamma)^\alpha_{\alpha^\prime} \ket{j,m,\alpha^\prime;j^\prime,m^\prime,\beta;-\gamma} \ ,
\end{equation}
\begin{equation} \label{eq:chi-spinfield-0-mode}
	\chi^a_0 \ket{j,m,\alpha;j^\prime,m^\prime,\beta;\gamma}=(T^a_\gamma)^\beta_{\beta^\prime} \ket{j,m,\alpha;j^\prime,m^\prime,\beta^\prime;-\gamma} \ ,
\end{equation}
\end{subequations}
with the following non-zero elements
\begin{subequations} \label{eq:tmatrices-sl2-su2}
      \begin{equation}
	(t^3_+)^{\pm}_{\pm} = \frac{\pm 1}{2} \ , \quad (t^3_-)^{\pm}_{\pm} = \frac{\mp k}{2} \ , \quad (t^\pm_+)^{\mp}_{\pm} = \pm 1 \ , \quad (t^\pm_-)^{\mp}_{\pm} = \mp k \ ,
\end{equation}
\begin{equation}
	(T^3_+)^{\pm}_{\pm} = \frac{\pm 1}{2} \ , \quad (T^3_-)^{\pm}_{\pm} = \frac{\pm k}{2} \ , \quad (T^\pm_+)^{\mp}_{\pm} = 1 \ , \quad (T^\pm_-)^{\mp}_{\pm} = k \ ,
\end{equation}
\end{subequations}
see Appendix~A of \cite{Alday:2026jkn} for more details. The coupled currents $J^a$ and $K^a$, in terms of decoupled currents, are given as
\begin{subequations} \label{eq:coupled-currents}
\begin{equation}
      J^\pm = \mathcal{J}^{\pm} \mp \frac{2}{k} (\psi^3 \psi^{\pm}) \ , \quad J^3 = \mathcal{J}^3 + \frac{1}{k} (\psi^+ \psi^-) \ .
\end{equation}
\begin{equation}
      K^\pm = \mathcal{K}^{\pm} \pm \frac{2}{k} (\chi^3 \chi^{\pm}) \ , \quad K^3 = \mathcal{K}^3 + \frac{1}{k} (\chi^+ \chi^-) \ . 
\end{equation}
\end{subequations}
They in particular form $\mathfrak{sl}(2,\mathbb{R})_{k}$ and $\mathfrak{su}(2)_{k}$ affine Lie algebras, while the fermions transform in the adjoint representations, i.e.\
\begin{subequations}
      \begin{equation}
            [J^{\pm}_n,\psi^3_r] = \mp \psi^{\pm}_{n+r} \ , \quad [J^3_n,\psi^{\pm}_r]= \pm \psi^{\pm}_{n+r} \ , \quad [J^{\pm}_n,\psi^{\mp}_r] = \mp 2 \psi^3_{n+r} \ ,
      \end{equation}
      \begin{equation}
            [K^{\pm}_n,\chi^3_r] = \mp \chi^{\pm}_{n+r} \ , \quad [K^3_n,\chi^{\pm}_r]= \pm \chi^{\pm}_{n+r} \ , \quad [K^{\pm}_n,\chi^{\mp}_r] = \pm 2 \chi^3_{n+r} \ .
      \end{equation}
\end{subequations}
The currents that we have discussed so far, together with the $\mathbb{T}^4$ fields, form an $\mathcal{N}=1$ superconformal algebra by setting
\begin{equation} \label{eq:tot-t-g}
	L^{\text{tot}}_m = L^{\text{AdS}_3}_m + L^{\text{S}^3}_m + L^{\mathbb{T}^4}_m \ , \quad G^{\text{tot}}_r = G^{\text{AdS}_3}_r + G^{\text{S}^3}_r + G^{\mathbb{T}^4}_r \ ,
\end{equation}
where\footnote{We conventionally denote the modes of stress-tensors $T$ as $L_m$ with $m\in \mathbb{Z}$.}
\begin{subequations} \label{eq:ads3-n=1}
	\begin{equation}
		T^{\text{AdS}_3} = \frac{1}{2k}\left( \mathcal{J}^+ \mathcal{J}^- + \mathcal{J}^- \mathcal{J}^+ - 2 \mathcal{J}^3 \mathcal{J}^3 \right) + \frac{1}{2k} \left( -\psi^+\partial \psi^- - \psi^- \partial \psi^+ + 2\psi^3 \partial \psi^3 \right) \ ,
	\end{equation}
	\begin{equation}
		G^{\text{AdS}_3} = \frac{1}{k} \left( \mathcal{J}^+ \psi^- + \mathcal{J}^- \psi^+ - 2 \mathcal{J}^3 \psi^3 \right) - \frac{2}{k^2} ((\psi^+ \psi^-)\psi^3) \ ,
	\end{equation}
\end{subequations}
and
\begin{subequations} \label{eq:s3-n=1}
	\begin{equation}
		T^{\text{S}^3} = \frac{1}{2k}\left( \mathcal{K}^+ \mathcal{K}^- + \mathcal{K}^- \mathcal{K}^+ + 2 \mathcal{K}^3 \mathcal{K}^3 \right) + \frac{1}{2k} \left( -\chi^+\partial \chi^- - \chi^- \partial \chi^+ -2\chi^3 \partial \chi^3 \right) \ ,
	\end{equation}
	\begin{equation}
		G^{\text{S}^3} = \frac{1}{k} \left( \mathcal{K}^+ \chi^- + \mathcal{K}^- \chi^+ + 2 \mathcal{K}^3 \chi^3 \right) + \frac{2}{k^2} ((\chi^+ \chi^-)\chi^3) \ .
	\end{equation}
\end{subequations}
In the following, we will also need the spin fields of $\mathbb{T}^4$. First, we write the fermions of $\mathbb{T}^4$ as
\begin{equation} \label{eq:t4-fermions}
	\Lambda^s = e^{iH^s} \ , \quad \underline{\Lambda}^s = e^{-i H^s} \ ,
\end{equation}
where we have chosen $s\in\{4,5\}$ with the following (chiral) OPEs:
\begin{equation}
	H^i(z) H^j(w) \sim -\delta^{ij} \ln(z-w) \ .
\end{equation}
The $\mathbb{T}^4$ spin fields are defined as
\begin{equation} \label{eq:t4-spin-fields}
	\Theta^{\alpha\beta} =2^{-\frac{1}{4}} e^{\frac{\alpha}{2}(iH^4+i \beta H^5)} \ , \quad \alpha,\beta\in \{+,-\} \ .
\end{equation}
As we will not use the fields of $\mathbb{T}^4$ in this paper more than this, we do not write the rest explicitly here, see e.g.\ Appendix~A of \cite{Alday:2026jkn} for more detail. The physical fields, in the old covariant quantization (OCQ), are defined via\footnote{We have subtracted the Ramond ground state weights from the $m=0$ condition in \eqref{eq:old-physical}. The conditions also apply to the right-moving sector.}
\begin{equation} \label{eq:old-physical}
	(L^{\text{tot}}_m - \nu_{\text{sector}} \, \delta_{m,0}) \Psi = G^{\text{tot}}_r \Psi = 0 \ , \quad (m\geq 0) \ , \quad (r\geq \nu_{\text{sector}}) \ ,
\end{equation}
where $\nu_{\text{sector}}$ is defined as
\begin{equation} \label{eq:def-nu}
	\nu_{\text{sector}} =
	\begin{cases}
	\frac{1}{2} \ , & \text{NS sector} \\
	0 \ , & \text{R sector}
	\end{cases} \ .
\end{equation}
An important property of the coupled currents $J^a$ and $K^a$ is that they generate the global boundary CFT symmetries on the world-sheet. In particular, their zero-modes commute with $L^{\text{tot}}_m$ and $G^{\text{tot}}_r$. The boundary CFT M\"{o}bius generators are
\begin{equation}
      L^{\text{CFT}}_1 = J^-_0 \ , \quad L^{\text{CFT}}_0 = J^3_0 \ , \quad L^{\text{CFT}}_{-1} = J^+_0 \ ,
\end{equation}
and similarly for the right-moving sectors of the dual CFT. In particular, the scaling dimension $\Delta$ and spin $\ell$ in the dual CFT are given as
\begin{equation} \label{eq:ws-scaling-spin}
      (J^3_0 + \bar{J}^3_0) \ket{\Psi} = \Delta \ket{\Psi} \ , \quad (J^3_0 - \bar{J}^3_0) \ket{\Psi} = \ell \ket{\Psi} \ .
\end{equation}
One can formulate the world-sheet theory in an equivalent but different way in the BRST formalism \cite{Friedan:1985ge}, where the physical fields $V$ are characterized by the following cohomology:\footnote{The physical fields are further required to be in the so-called \textit{small} Hilbert space, i.e.\ $\eta_0 V=0$.}
\begin{equation} \label{eq:brst-physical}
	Q V = 0 \ , \quad V \sim V + Q W \ .
\end{equation}
The BRST charge is defined as
\begin{subequations} \label{eq:q-brst-charge}
\begin{equation}
	Q = Q^{(0)} + Q^{(1)} + Q^{(2)} \ ,
\end{equation}
where
\begin{equation} \label{eq:brst-q0}
	Q^{(0)} = \oint \text{d}z \big[ c (T^{\text{tot}} + T_{\beta\gamma}) - b ((\partial c) c) \big]\ ,
\end{equation}
\begin{equation} \label{eq:brst-q1-q2}
	Q^{(1)} = \oint \text{d}z \, \gamma \, G^{\text{tot}} \ , \quad Q^{(2)} = - \oint \text{d}z \, \gamma^2 \, b \ .
\end{equation}
\end{subequations}
$bc$ is the usual diffeomorphism ghost with central charge $(-26)$, and $\beta\gamma$ is the superpartner with central charge $(+11)$. The bosonization is given as \cite{Friedan:1985ge}
\begin{equation} \label{eq:beta-gamma-bosonization}
	\beta = e^{\phi}\partial \xi \ , \quad \gamma = e^{-\phi}\eta \ ,
\end{equation}
where
\begin{equation}
      \phi(z) \phi(w)\sim -\ln{(z-w)} \ , \quad \eta(z) \xi(w)\sim\frac{1}{z-w} \ .
\end{equation}
The picture number of a field is defined as the eigenvalue of $P$ where
\begin{equation} \label{eq:picture-number-def}
	P = -(\eta\xi)_0 - (\beta\gamma)_0 \ .
\end{equation}
The picture-raising operator, in our conventions, is
\begin{equation} \label{eq:picture-raising}
      P_+ V = Q \xi_0 V \ .
\end{equation}
In the NS-sector, the physical fields are commonly expressed in the picture number $P=-1$ as
\begin{equation}
      V_{\text{NS}} = c \, \bar{c}\,e^{\phi+\bar{\phi}}\, \Psi_{\text{NS}} \ ,
\end{equation}
while in the R-sector they are commonly expressed in picture $P=-\frac{1}{2}$ as
\begin{equation}
      V_{\text{R}} = c \, \bar{c} \, e^{\frac{\phi}{2}+\frac{\bar{\phi}}{2}} \, \Psi_{\text{R}} \ .
\end{equation}
In this paper, we are particularly interested in computing the $3$-pt function of three fields $V_1$, $V_2$ and $V_3$ in the NS-sector all in picture $P=-1$, and two fields in the R-sector and one in the NS-sector. In the former case, we compute
\begin{subequations} \label{eq:ws-3pt-function-all}
\begin{equation} \label{eq:ws-3pt-function}
      \langle [\xi_0 \bar{\xi}_0 V_1](0,0;0,0) [P_+ \bar{P}_+ V_2](1,1;1,1) V_3(\infty,\infty;\infty,\infty)\rangle \ ,
\end{equation}
where we have conventionally put the picture-raising operator on $V_2$. In the latter case, we compute
\begin{equation} \label{eq:ws-3pt-function-r-r-ns}
      \langle [\xi_0 \bar{\xi}_0 V_1](0,0;0,0) V_2(1,1;1,1) V_3(\infty,\infty;\infty,\infty)\rangle \ ,
\end{equation}
\end{subequations}
where we assume that all fields are in the canonical picture numbers discussed for both NS- and R-sector above. Here we have defined the $x$-basis as follows:
\begin{equation} \label{eq:x-basis}
	V(\ket{\Psi};x,\bar{x};z,\bar{z}) = e^{x J^+_0+\bar{x} \bar{J}^+_0} e^{z L_{-1} + \bar{z} \bar{L}_{-1}} V(\ket{\Psi};0,0;0,0) e^{-z L_{-1}- \bar{z} \bar{L}_{-1}} e^{-x J^+_0-\bar{x} \bar{J}^+_0} \ ,
\end{equation}
where $J^a$ are the coupled currents defined in \eqref{eq:coupled-currents}.

\subsection{Vertex operators} \label{sec:vertex-operators}
Let us now explicitly find the states that we are interested in. First, we write 1/2-BPS states on the world-sheet following \cite{Kutasov:1998zh}. The $\text{SO}(4)$-invariant 1/2-BPS operators found in that paper are given as\footnote{As in this paper, we are interested in large $k$, we often omit the unitary upper bounds on spins \cite{Maldacena:2000hw}.}
\begin{equation} \label{eq:half-bps}
      \mathcal{W}_{p,m^\prime,\bar{m}^\prime}(x,\bar{x};z,\bar{z}) = c \, \bar{c} \, e^{\phi+\bar{\phi}} \, V(\psi^-_{-\frac{1}{2}}\bar{\psi}^-_{-\frac{1}{2}}\ket{\tfrac{p+2}{2},\tfrac{p+2}{2}} \ket{\tfrac{p}{2},m^\prime} \overline{\ket{\tfrac{p+2}{2},\tfrac{p+2}{2}} \ket{\tfrac{p}{2},\bar{m}^\prime}};x,\bar{x};z,\bar{z}) \ ,
\end{equation}
where $p\geq 1$ is a positive integer. There is another family of 1/2-BPS operators in the NS-sector, where its components are given as ($p\geq 2$)
\begin{equation} \label{eq:half-bps-X}
\begin{split}
\mathcal{X}_{p,m^\prime,\bar{m}^\prime}(x,\bar{x};z,\bar{z}) &= c \, \bar{c} \, e^{\phi+\bar{\phi}} \, \frac{(\tfrac{p}{2}+m^\prime)!(\tfrac{p}{2}+\bar{m}^\prime)!}{(p!)^2} \, V\Big((K^-_0)^{\frac{p}{2}-m^\prime} (\bar{K}^-_0)^{\frac{p}{2}-\bar{m}^\prime} \chi^+_{-\frac{1}{2}} \bar{\chi}^+_{-\frac{1}{2}} \\ &\qquad \times \ket{\tfrac{p}{2},\tfrac{p}{2}} \ket{\tfrac{p-2}{2},\tfrac{p-2}{2}} \overline{\ket{\tfrac{p}{2},\tfrac{p}{2}} \ket{\tfrac{p-2}{2},\tfrac{p-2}{2}}};x,\bar{x};z,\bar{z}\Big) \ .
\end{split}
\end{equation}
In particular, one can check that
\begin{equation} \label{eq:half-bps-X-pp}
\begin{split}
\mathcal{X}_{p,-\frac{p}{2},-\frac{p}{2}}(x,\bar{x};z,\bar{z}) &= c \, \bar{c} \, e^{\phi+\bar{\phi}} \, V\Big(\chi^-_{-\frac{1}{2}} \bar{\chi}^-_{-\frac{1}{2}}\ket{\tfrac{p}{2},\tfrac{p}{2}} \ket{\tfrac{p-2}{2},\tfrac{2-p}{2}} \overline{\ket{\tfrac{p}{2},\tfrac{p}{2}} \ket{\tfrac{p-2}{2},\tfrac{2-p}{2}}};x,\bar{x};z,\bar{z}\Big) \ .
\end{split}
\end{equation}
The components of the 1/2-BPS multiplets that transform non-trivially under the $\text{SO}(4)$ flavour symmetry are represented in the R-sector of the world-sheet by ($p\geq 1$)
\begin{align} \label{eq:half-bps-Y}
&\mathcal{Y}^{\alpha,\bar{\alpha}}_{p,m^\prime,\bar{m}^\prime}(x,\bar{x};z,\bar{z}) = c \, \bar{c} \, e^{\frac{\phi}{2}+\frac{\bar{\phi}}{2}} \, \Theta^{\alpha-}(z) \, \bar{\Theta}^{\bar{\alpha}-}(\bar{z}) \, \frac{(\tfrac{p}{2}+m^\prime)!(\tfrac{p}{2}+\bar{m}^\prime)!}{(p!)^2} \\
& V\Big((K^-_0)^{\frac{p}{2}-m^\prime} (\bar{K}^-_0)^{\frac{p}{2}-\bar{m}^\prime} \ket{\tfrac{p+1}{2},\tfrac{p+1}{2},-;\tfrac{p-1}{2},\tfrac{p-1}{2},+;-} \, \overline{\ket{\tfrac{p+1}{2},\tfrac{p+1}{2},-;\tfrac{p-1}{2},\tfrac{p-1}{2},+;-}};x,\bar{x};z,\bar{z}\Big) \ , \nonumber
\end{align}
where $\alpha,\bar{\alpha}\in\{+,-\}$ label the $(\mathbf{2},\mathbf{2})$ of the $\text{SO}(4)$, see eq.~\eqref{eq:t4-spin-fields}. In particular, we have
\begin{align} \label{eq:half-bps-Y-pp}
&\mathcal{Y}^{-,-}_{p,-\frac{p}{2},-\frac{p}{2}}(x,\bar{x};z,\bar{z}) = c \, \bar{c} \, e^{\frac{\phi}{2}+\frac{\bar{\phi}}{2}} \, \Theta^{--}(z) \, \bar{\Theta}^{--}(\bar{z}) \\
&\quad \times V\Big(\ket{\tfrac{p+1}{2},\tfrac{p+1}{2},-;\tfrac{p-1}{2},-\tfrac{p-1}{2},-;-} \, \overline{\ket{\tfrac{p+1}{2},\tfrac{p+1}{2},-;\tfrac{p-1}{2},-\tfrac{p-1}{2},-;-}};x,\bar{x};z,\bar{z}\Big) \ . \nonumber
\end{align}
Indeed, it can be directly checked that they are physical, see \eqref{eq:old-physical}. For later computations, we also need these vertex operators at picture $P=-\frac{3}{2}$:
\begin{align} \label{eq:half-bps-Y-p=-3/2}
&\mathcal{Y}^{\alpha,\bar{\alpha};P=-\frac{3}{2}}_{p,m^\prime,\bar{m}^\prime}(x,\bar{x};z,\bar{z}) = \frac{k^2}{p^2} \, c \, \bar{c} \, e^{\frac{3\phi}{2}+\frac{3\bar{\phi}}{2}} \, \Theta^{\alpha-}(z) \, \bar{\Theta}^{\bar{\alpha}-}(\bar{z}) \, \frac{(\tfrac{p}{2}+m^\prime)!(\tfrac{p}{2}+\bar{m}^\prime)!}{(p!)^2} \\
& V\Big((K^-_0)^{\frac{p}{2}-m^\prime} (\bar{K}^-_0)^{\frac{p}{2}-\bar{m}^\prime} \ket{\tfrac{p+1}{2},\tfrac{p+1}{2},-;\tfrac{p-1}{2},\tfrac{p-1}{2},+;+} \, \overline{\ket{\tfrac{p+1}{2},\tfrac{p+1}{2},-;\tfrac{p-1}{2},\tfrac{p-1}{2},+;+}};x,\bar{x};z,\bar{z}\Big) \ , \nonumber
\end{align}
i.e.\ $P_+ \bar{P}_+ \mathcal{Y}^{\alpha,\bar{\alpha};P=-\frac{3}{2}}_{p,m^\prime,\bar{m}^\prime} = \mathcal{Y}^{\alpha,\bar{\alpha}}_{p,m^\prime,\bar{m}^\prime}$. All these families of states have the following scaling dimension and spin, see eq.~\eqref{eq:ws-scaling-spin}:
\begin{equation}
      \Delta_p = p \ , \quad \ell_p = 0 \ ,
\end{equation}
which confirms that they are 1/2-BPS operators, as the R-symmetry spin is $\tfrac{p}{2}$.\footnote{The spin field index $\gamma$ of $\text{AdS}_3\times \text{S}^3$, see \eqref{eq:spin-fields-rep}, is fixed to be `$\gamma=-$' by the physical state conditions in the canonical picture $P=-\frac{1}{2}$. Then the GSO projection forces `$\beta=-$' in \eqref{eq:t4-spin-fields}, see e.g.\ eq.~(A.28) in \cite{Alday:2026jkn}.}

In the following, we are interested in computing OPE coefficients of two 1/2-BPS operators with an intermediate operator that appears in the decomposition of the $4$-pt functions discussed in the Introduction. In the case that both external operators are the NS-sector 1/2-BPS operators, we focus on the singlet LRT states \cite{Ferreira:2017pgt,Jiang:2025oar,Alday:2026jkn}:
\begin{equation} \label{eq:LRT-state}
	V_3(x_3,\bar{x}_3;z_3,\bar{z}_3) = c \, \bar{c} \, e^{\phi+\bar{\phi}} \, V(\ket{(1,1)_n};x_3,\bar{x}_3;z_3,\bar{z}_3) \ ,
\end{equation}
where\footnote{We note that with respect to \cite{Ferreira:2017pgt,Alday:2026jkn} we have added `$;n$' in the notations of states in order to emphasize the level number $n$ of the states. This will be useful in expressing the other LRT states compactly.}
\begin{equation}\label{eq:singlet-lrt}
      \ket{(1,1)_n} = \ket{j+n+1;n} \overline{\ket{j-n-1;n}} \ ,
\end{equation}
and
\begin{equation} \label{eq:LRT-left}
	\ket{j+n+1;n} = \frac{(\partial_u^{2n+2})|_{u=0}}{(2n+2)!} \left(\sum_{m=0}^{2n+2} u^m e^{u J^+_0} (\mathcal{J}^-_{-1})^n \psi^-_{-1/2} e^{-u J^+_0} \ket{j,j+m} \ket{j^\prime,j^\prime} \right) \ ,
\end{equation}
\begin{equation} \label{eq:LRT-right}
      \ket{j-n-1;n} = (\mathcal{J}^-_{-1})^n \psi^-_{-\frac{1}{2}} \ket{j,j} \ket{j^\prime,j^\prime} \ .
\end{equation}
We note that the singlet LRT state given in \eqref{eq:LRT-state} is the top component of the corresponding supermultiplet in the left-moving part and bottom component with respect to the right-moving sector \cite{Ferreira:2017pgt}. Moreover, they are expressed in terms of a non-negative integer $n$. The scaling dimension and spin of the corresponding \textit{bottom} component are (for $n\geq 1$)
\begin{equation} \label{eq:delta-ell}
      (\Delta_{\text{bot}},\ell_{\text{bot}})_{(1,1)} = (2j-2,2n) \ ,
\end{equation} 
see eq.~\eqref{eq:ws-scaling-spin} where
\begin{equation} \label{eq:j-def}
      j = \frac{1}{2} \left( 1+\sqrt{(1+2j^\prime)^2+4nk} \right)
\end{equation}
is fixed by the mass-shell condition in \eqref{eq:old-physical}, i.e.\ the condition with $m=0$.

For four external R-sector 1/2-BPS states, we consider a generalization of the above LRT states that we refer to as tensor LRT states. These states transform non-trivially under the $\text{SO}(4)$ flavour symmetry as a traceless rank-two tensor. In order to explicitly find these states, we note the appearance of $\Theta^{\alpha-}$ in \eqref{eq:half-bps-Y}: this suggests that one may be able to obtain tensor LRT states using fermions of $\mathbb{T}^4$ in eq.~\eqref{eq:t4-fermions}. In our conventions, see \eqref{eq:t4-fermions}, let us write
\begin{equation} \label{eq:def-lambda-fermions}
	\lambda^\pm = e^{\pm i (H^4-H^5)} \ , \quad \lambda^3 = \frac{i}{2} \partial(H^4-H^5) \ .
\end{equation}
These are fields bilinear in fermions \eqref{eq:t4-fermions} and so they have weight $1$, i.e.\ they are currents. Moreover, they form $\mathfrak{su}(2)_1$, and thus they can be used to form states that transform non-trivially under the $\mathfrak{so}(4)=\mathfrak{su}(2)\oplus\mathfrak{su}(2)$. It turns out that tensor LRT states are simply ($n\geq 1$)
\begin{subequations} \label{eq:GLRT-state}
\begin{equation} \label{eq:3,1-lrt-state}
	\ket{(3,1;a)_n} = \lambda^{a}_{-1} \ket{j+n;n-1} \overline{\ket{j-n-1;n}} \ ,
\end{equation}
\begin{equation} \label{eq:1,3-lrt-state}
	\ket{(1,3;\bar{a})_n} = \bar{\lambda}^{\bar{a}}_{-1} \ket{j+n+1;n} \overline{\ket{j-n;n-1}} \ ,
\end{equation}
\begin{equation} \label{eq:3,3-lrt-state}
	\ket{(3,3;(a,\bar{a}))_n} = \lambda^a_{-1} \bar{\lambda}^{\bar{a}}_{-1} \ket{j+n;n-1} \overline{\ket{j-n;n-1}} \ ,
\end{equation}
\end{subequations}
where $a,\bar{a}\in\{+,-,3\}$, see eqs.~\eqref{eq:LRT-left} and \eqref{eq:LRT-right}. It can be shown that these states are indeed physical, essentially because they are bilinear in fermions of \eqref{eq:t4-fermions}, and since \eqref{eq:LRT-left} and \eqref{eq:LRT-right} are physical where $j$ is fixed to be \eqref{eq:j-def}.\footnote{The GSO projection is also respected, as $\lambda^a$ are bilinear in fermions.} Similar to the usual LRT states, these states are top components on the left while the bottom components on the right in their corresponding supermultiplet. In fact, there are $15$ tensor LRT states and together with the singlet LRT in \eqref{eq:singlet-lrt} they form $4\times 4=16$ states. Labelling the weights and spin as $(\Delta_{\text{bot}},\ell_{\text{bot}})_{(3,1)}$, $(\Delta_{\text{bot}},\ell_{\text{bot}})_{(1,3)}$ and $(\Delta_{\text{bot}},\ell_{\text{bot}})_{(3,3)}$ in each case, the \textit{bottom} component weights and spins are (again for $n\geq 1$)
\begin{equation} \label{eq:GLRT-delta-ell}
\begin{aligned}
(\Delta_{\text{bot}},\ell_{\text{bot}})_{(3,1)} &= (2j-3,\,2n-1) \ , \\ (\Delta_{\text{bot}},\ell_{\text{bot}})_{(1,3)} &= (2j-1,\,2n-1) \ , \\ (\Delta_{\text{bot}},\ell_{\text{bot}})_{(3,3)} &= (2j-2,\,2n-2) \ ,
\end{aligned}
\end{equation}
where $j$ is given in \eqref{eq:j-def}.

Finally, one may have two external R-sector 1/2-BPS states and two NS-sector 1/2-BPS states. In this case, the intermediate operators (with one NS- and one R-sector state), which we refer to as vector LRT states, are in the R-sector. By noting that the fundamental representation of $\mathfrak{so}(4)=\mathfrak{su}(2)\oplus \mathfrak{su}(2)$ is $(\mathbf{2},\mathbf{2})$, it is straightforward to find vector LRT states. In fact, the left- and right-moving parts of these states have been found in \cite{Alday:2026jkn}, see in particular Section~2.4 in that paper. The vector LRT states are (for $n\geq 1$)
\begin{equation} \label{eq:glrt-state-vector}
      \ket{(2,2;(\alpha,\bar{\alpha});\varepsilon_0)_n} = \ket{j+n+\tfrac{1}{2};\varepsilon=\varepsilon_0} \overline{\ket{j-n-\tfrac{1}{2};\varepsilon=\varepsilon_0}} \, \Theta^{\alpha-} \bar{\Theta}^{\bar{\alpha}-} \ ,
\end{equation}
where $(2,2)$ and $(\alpha,\bar{\alpha})$ label the doublet representations of two $\mathfrak{su}(2)$'s, which in turn make up the vector representation of $\mathfrak{so}(4)=\mathfrak{su}(2) \oplus \mathfrak{su}(2)$. Moreover, these physical states have R-symmetry charges $(j^\prime+\frac{\varepsilon_0}{2},j^\prime+\frac{\varepsilon_0}{2})$.\footnote{For $\varepsilon_0=+$, $j^\prime\geq 0$ but for $\varepsilon_0=-$, $j^\prime\geq \frac{1}{2}$.} The states in the left- and right-moving parts of \eqref{eq:glrt-state-vector} are expressed explicitly in eqs.~(2.57), (2.60), (2.62) and (2.63) in our conventions in \cite{Alday:2026jkn}, and we do not repeat them here. The vector LRT states are also top component in the left and bottom component in the right and one has (see eq.~\eqref{eq:j-def})
\begin{equation} \label{eq:vector-lrt-delta-ell}
      (\Delta_{\text{bot}},\ell_{\text{bot}})_{(2,2)} = (2j-2,\,2n-1) \ .
\end{equation}

\section{Scaling dimensions and OPE coefficients}\label{sec:ope}

Given the states discussed in the previous section, we now perform a few exact calculations at or near pure NS-NS point. We first compute the scaling dimensions of the LRT states using string field theory (SFT) \cite{Cho:2018nfn,Alday:2026jkn} in the presence of an R-R field. In fact, we apply the methods developed in \cite{Alday:2026jkn} and propose expressions for the scaling dimensions at arbitrary relative R-R and NS-NS flux for the tensor LRT, and also for the vector LRT with $p=1$. Finally, we compute the OPE coefficients involving the LRT states at the pure NS-NS point exactly.

\subsection{Space-time weights using string field theory} \label{eq:glrt-sft-weights}
As mentioned above, we now apply the methods of \cite{Cho:2018nfn,Alday:2026jkn} to first perturbatively compute the space-time weight of the vector and tensor LRT states in eqs.~\eqref{eq:glrt-state-vector} and \eqref{eq:GLRT-state}, respectively, and then provide an answer for any relative flux for tensor LRT states and vector LRT at $p=1$. The singlet LRT scaling dimensions were computed in \cite{Alday:2026jkn}. Here we briefly review the string field theory (SFT) computations of \cite{Cho:2018nfn,Alday:2026jkn} and quote the final results for tensor and vector LRT states.

The SFT can be used to perturbatively turn on R-R $3$-form as a function of $q$, see the Introduction for the definition, while keeping the NS-NS flux fixed. The dictionary is
\begin{equation} \label{eq:sft-dictionary}
      k = q \sqrt{\lambda} \ , \quad q=1-\frac{\mu^2}{2} + \cdots \ ,
\end{equation}
where $k$ denotes the amount of NS-NS flux, see Section~\ref{sec:ws-review}. The operator that perturbatively turns on R-R $3$-form background is \cite{Kutasov:1998zh,Cho:2018nfn,Alday:2026jkn}\footnote{Here all indices take values in $\{+,-\}$, $\epsilon^{+-}=-\epsilon^{-+}=1$, and the bosonic primaries have spins $j=-\frac{1}{2}$ and $j^\prime=\frac{1}{2}$. Also see eqs.~(A.10) and (A.13) in \cite{Alday:2026jkn}.}
\begin{equation} \label{eq:RR-vertex-operator}
	\mathcal{O}_{\text{RR}} = \frac{1}{4\pi} \epsilon^{\eta\rho} \epsilon^{\alpha m} \epsilon^{\beta m^\prime} \epsilon^{\bar \alpha \bar m} \epsilon^{\bar \beta \bar{m}^\prime} \, c \, \bar{c} \, e^{\frac{\phi}{2}+\frac{\bar{\phi}}{2}} S^{\alpha\beta}_+ \Theta^{\eta+} \bar{S}^{\bar \alpha \bar \beta}_+ \bar{\Theta}^{\rho+} V^{\text{AdS}_3}_{m,\bar{m}} V^{\text{S}^3}_{m^\prime,\bar{m}^\prime} \ .
\end{equation}
Given a physical field $\mathcal{V}$, see \eqref{eq:brst-physical}, for which degenerate perturbation theory is not required up to the order $\mu^2$ at fixed $k$, the space-time anomalous dimension perturbatively in $\mu$ is computed as follows (followed from the string field theory perturbative analysis in \cite{Cho:2018nfn}): one first calculates the world-sheet anomalous dimension using the $4$-pt function\footnote{The measure in this section is $\text{d}^2 z = (\text{d}\Re{z}) (\text{d} \Im{z})$.}
\begin{equation} \label{eq:SFT-deltaDelta-integral}
	\delta \mathcal{E}
	= - \pi \,\mu^2 \, \text{Reg} \int_{\mathbb{C}} \text{d}^2 z \, \mathcal{I}(z,\bar{z}) +\mathcal{O}(\mu^3) \ ,
\end{equation}
where\footnote{If $\mathcal{V}$ is in the R-sector, $\mathcal{V}^\dagger$ is in picture $P=-\frac{3}{2}$, see e.g.\ Appendix~C.2 of \cite{Alday:2026jkn}.}
\begin{equation} \label{eq:SFT-4-pt-function}
	\mathcal{I}(z,\bar{z}) = \frac{\langle [\xi_0 \bar{\xi}_0 \mathcal{V}](0,0) \mathcal{O}_{\text{RR}}(1,1) \mathcal{V}^\dagger(\infty,\infty) [b_{-1}\bar{b}_{-1} P_+ \bar{P}_+ \mathcal{O}_{\text{RR}}](z,\bar z) \rangle}{\langle \mathcal{V}(0,0) [\xi_0 \bar{\xi}_0 c_0 \bar{c}_0 \mathcal{V}^\dagger](\infty,\infty) \rangle} \ .
\end{equation}
The regularization procedure denoted as `$\text{Reg}$' in \eqref{eq:SFT-deltaDelta-integral} is well-motivated by string field theory, see \cite{Sen:2019jpm,Cho:2018nfn}. In this section, we denote the space-time weight and the spin of corresponding \textit{bottom} components as $\Delta$ and $\ell$. The space-time anomalous dimension is then given as
\begin{equation} \label{eq:SFT-deltaE-deltaDelta}
	\delta \Delta = \frac{2k}{(2j-1)} \delta \mathcal{E} \ .
\end{equation}
In the following, we will write
\begin{equation}
      \Delta_{\mathcal{V}} =  \Delta^{\text{NSNS}}_{\mathcal{V}} + \mu^2 \Delta^{\mu^2}_{\mathcal{V}} + \mathcal{O}(\mu^3) \ ,
\end{equation}
for a field $\mathcal{V}$ where $\Delta^{\text{NSNS}}_{\mathcal{V}}$ is the pure NS-NS scaling dimensions, and report $\Delta^{\mu^2}_{\mathcal{V}}$. One can then compute the $4$-pt function \eqref{eq:SFT-4-pt-function} as explained in \cite{Cho:2018nfn,Alday:2026jkn} and expand in $1/\sqrt{k}$. The scaling dimension of the singlet LRT states \eqref{eq:singlet-lrt} is already computed in \cite{Alday:2026jkn}. Applying the same method to other LRT states, one can relatively straightforwardly show that the integrand in \eqref{eq:SFT-4-pt-function} satisfies\footnote{We note that the R-R vertex operator in \eqref{eq:RR-vertex-operator} involves $\Theta^{\eta+}$ which has regular OPE with $\Theta^{\kappa-}$, see \eqref{eq:t4-spin-fields}.}
\begin{subequations}
\begin{equation}
	\mathcal{I}_{(3,1;a)_n}(z,\bar{z}) =  \frac{1}{(4\pi)^2} \, \mathcal{I}^{\ket{j+n;n-1}}_{j^\prime}(z) \, \mathcal{I}^{\ket{j-n-1;n}}_{j^\prime}(\bar{z}) \ ,
\end{equation}
\begin{equation}
	\mathcal{I}_{(1,3;\bar{a})_n}(z,\bar{z}) =  \frac{1}{(4\pi)^2} \, \mathcal{I}^{\ket{j+n+1;n}}_{j^\prime}(z) \, \mathcal{I}^{\ket{j-n;n-1}}_{j^\prime}(\bar{z}) \ ,
\end{equation}
\begin{equation}
	\mathcal{I}_{(3,3;(a,\bar{a}))_n}(z,\bar{z}) =  \frac{1}{(4\pi)^2} \, \mathcal{I}^{\ket{j+n;n-1}}_{j^\prime}(z) \, \mathcal{I}^{\ket{j-n;n-1}}_{j^\prime}(\bar{z})\ ,
\end{equation}
\begin{equation}
      \mathcal{I}_{(2,2;(\alpha,\bar{\alpha});\varepsilon_0)_n}(z,\bar{z}) = \frac{1}{(4\pi)^2} \, \mathcal{I}^{\ket{j+n+\frac{1}{2};\varepsilon_0}}(z) \, \mathcal{I}^{\ket{j-n-\frac{1}{2};\varepsilon_0}}(\bar{z}) \ ,
\end{equation}
\end{subequations}
where $\mathcal{I}^{\ket{j+m+1;m}}_{j^\prime}$, $\mathcal{I}^{\ket{j-m-1;m}}_{j^\prime}$, $\mathcal{I}^{\ket{j+n+\frac{1}{2};\varepsilon_0}}$ and $\mathcal{I}^{\ket{j-n-\frac{1}{2};\varepsilon_0}}$ are expressed in Appendix~C of \cite{Alday:2026jkn}.\footnote{The left- and right-moving factors in these products are paired as explained in Appendix~C.6 of \cite{Alday:2026jkn}.} One can then evaluate the integral \eqref{eq:SFT-deltaDelta-integral} analytically as an expansion over $1/\sqrt{k}$ using the regularization of \cite{Sen:2019jpm} and the method explained in Appendix~C.7 of \cite{Alday:2026jkn}. For the tensor LRT states, we use
\begin{equation} \label{eq:p-jprime-rel}
      p = 1+2j^\prime \ .
\end{equation}
For the $(3,1;a)$ states in \eqref{eq:3,1-lrt-state}, we find\footnote{Having the right-moving part of the states at the bottom, the spin $2n$ occurs on the left at the bottom component for $(1,1)$, in the middle component for both $(3,1)$ and $(1,3)$, and at the top component for $(3,3)$, see eqs.~\eqref{eq:delta-ell} and \eqref{eq:GLRT-delta-ell}.}
\begin{align} \label{eq:sft-3,1}
\Delta^{\mu^2}_{(3,1;a)} ={}& \frac{\sqrt{\ell+1}\sqrt{k}}{2\sqrt{2}}+\frac{1}{2}+\frac{6\ell^2+4\ell+2-p^2}{8\sqrt{2(\ell+1)}\sqrt{k}}+\frac{\ell}{k} \nonumber\\ &+\frac{1}{k^{3/2}}\Biggl[\frac{3p^4}{64\sqrt{2}(\ell+1)^{3/2}}+\frac{(5\ell^2+6\ell-1)p^2}{16\sqrt{2}(\ell+1)^{3/2}}+\frac{5\ell+4}{2\sqrt{2(\ell+1)}} \\ &+\frac{(6\zeta(3)-7)(\ell+1)^{3/2}}{2\sqrt{2}}+\frac{3(\ell+1)^{5/2}}{2\sqrt{2}}\Biggr]+\mathcal{O}(k^{-2}) \ . \nonumber
\end{align}
For the $(1,3;\bar{a})$ states in \eqref{eq:1,3-lrt-state}, we obtain
\begin{align} \label{eq:sft-1,3}
\Delta^{\mu^2}_{(1,3;\bar{a})} ={}& \frac{\sqrt{\ell+1}\sqrt{k}}{2\sqrt{2}}-\frac{1}{2}+\frac{6\ell^2+4\ell+2-p^2}{8\sqrt{2(\ell+1)}\sqrt{k}}-\frac{\ell}{k} \nonumber\\ &+\frac{1}{k^{3/2}}\Biggl[\frac{3p^4}{64\sqrt{2}(\ell+1)^{3/2}}+\frac{(5\ell^2+6\ell-1)p^2}{16\sqrt{2}(\ell+1)^{3/2}}+\frac{5\ell+4}{2\sqrt{2(\ell+1)}} \\ &+\frac{(6\zeta(3)-7)(\ell+1)^{3/2}}{2\sqrt{2}}+\frac{3(\ell+1)^{5/2}}{2\sqrt{2}}\Biggr]+\mathcal{O}(k^{-2}) \ . \nonumber
\end{align}
For the $(3,3;(a,\bar{a}))$ states in \eqref{eq:3,3-lrt-state}, we find
\begin{align} \label{eq:sft-3,3}
\Delta^{\mu^2}_{(3,3;(a,\bar{a}))} ={}& \frac{\sqrt{\ell+2}\sqrt{k}}{2\sqrt{2}}+\frac{6\ell(\ell+2)-p^2}{8\sqrt{2(\ell+2)}\sqrt{k}} \nonumber\\ &+\frac{1}{k^{3/2}}\Biggl[\frac{3p^4}{64\sqrt{2}(\ell+2)^{3/2}}+\frac{5\ell p^2}{16\sqrt{2(\ell+2)}}+\frac{5\ell+12}{2\sqrt{2(\ell+2)}} \\ &+\frac{(6\zeta(3)-9)(\ell+2)^{3/2}}{2\sqrt{2}}+\frac{3(\ell+2)^{5/2}}{2\sqrt{2}}\Biggr]+\mathcal{O}(k^{-2}) \ . \nonumber
\end{align}
For the vector LRT states in \eqref{eq:glrt-state-vector} with $\varepsilon_0=\pm$, we get\footnote{$2n$ is the spin of the middle component on the left and the bottom component on the right, see eq.~\eqref{eq:vector-lrt-delta-ell}.}
\begin{align} \label{eq:sft-vector-plus-minus}
\Delta^{\mu^2}_{(2,2;(\alpha,\bar{\alpha});\varepsilon_0)} ={}& \frac{\sqrt{\ell+1}\sqrt{k}}{2\sqrt{2}}+\frac{6\ell^2+4\ell-2-\frac{(p-\varepsilon_0)^2(p-4\varepsilon_0)}{p}}{8\sqrt{2(\ell+1)}\sqrt{k}} \nonumber\\ &+\frac{1}{k^{3/2}}\Biggl[\frac{(p-\varepsilon_0)^4(3p-8\varepsilon_0)}{64\sqrt{2}(\ell+1)^{3/2}p}+\frac{(5\ell+1)(p-\varepsilon_0)^2}{16\sqrt{2(\ell+1)}} \\ &+\frac{(2+\varepsilon_0 p)\sqrt{\ell+1}}{2\sqrt{2}}+\frac{(6\zeta(3)-7)(\ell+1)^{3/2}}{2\sqrt{2}} \nonumber\\ &+\frac{3(\ell+1)^{5/2}}{2\sqrt{2}}\Biggr]+\mathcal{O}(k^{-2}) \ , \nonumber
\end{align}
where in this case, as opposed to \eqref{eq:p-jprime-rel}, $p$ is defined as
\begin{equation} \label{eq:p-jprime-vector-iv}
      p = 1+2j^\prime+\varepsilon_0 \ .
\end{equation}
Combining these perturbative SFT computations with other observations, in \cite{Alday:2026jkn} a conjectural method was developed for obtaining the scaling dimensions as a function of $q$, not necessarily near $q=1$, in a large $\lambda$ expansion, see \eqref{eq:sft-dictionary}. In this method, one needs to obtain the world-sheet parity image of a state and impose
\begin{equation} \label{eq:ws-parity-eq}
      \Delta(\ket{\Omega(\Psi)},-q) = \Delta(\ket{\Psi},q) \ .
\end{equation}
In fact, upon comparing \eqref{eq:sft-3,1} with \eqref{eq:sft-1,3}, one notices that odd powers of $\sqrt{k}$ are the same while even powers of $\sqrt{k}$ differ by an overall sign. Given this, it is tempting to propose that the world-sheet parity pair of $\ket{(1,3;\bar{a})_n}$ is $\ket{(3,1;a)_n}$ while $\ket{(3,3;(a,\bar{a}))_n}$ is paired with itself. As discussed in detail in Section~4.3 of \cite{Alday:2026jkn}, imposing \eqref{eq:ws-parity-eq}, together with the ansatz that the $q$-dependence of the coefficient of $\lambda^{\frac{1-m}{4}} p^s$ is a polynomial of degree at most $(m-s)$, one can fix the scaling dimensions as a function of $q$. For the tensor LRT states, with $p$ as in eq.~\eqref{eq:p-jprime-rel}, the result is
\begin{align} \label{eq:sft-q-3,1}
\Delta_{(3,1;a)} ={}& \sqrt{2(\ell+1)}\,\lambda^{1/4}-1-q+\frac{2p^2+(3\ell^2+2\ell+1)(1-q^2)}{4\sqrt{2(\ell+1)}\,\lambda^{1/4}} \\ &+\frac{\ell q(1-q^2)}{\sqrt{\lambda}}+\mathcal{O}(\lambda^{-\frac{3}{4}}) \ , \nonumber
\end{align}
\begin{align} \label{eq:sft-q-1,3}
\Delta_{(1,3;\bar{a})} ={}& \sqrt{2(\ell+1)}\,\lambda^{1/4}-1+q+\frac{2p^2+(3\ell^2+2\ell+1)(1-q^2)}{4\sqrt{2(\ell+1)}\,\lambda^{1/4}} \\ &-\frac{\ell q(1-q^2)}{\sqrt{\lambda}}+\mathcal{O}(\lambda^{-\frac{3}{4}}) \ , \nonumber
\end{align}
\begin{equation} \label{eq:sft-q-3,3}
\Delta_{(3,3;(a,\bar{a}))} = \sqrt{2(\ell+2)}\,\lambda^{1/4}-1+\frac{2p^2+3\ell(\ell+2)(1-q^2)}{4\sqrt{2(\ell+2)}\,\lambda^{1/4}}+\mathcal{O}(\lambda^{-\frac{3}{4}}) \ .
\end{equation}
Following \cite{Alday:2026jkn}, see in particular eqs.~(4.19) and (4.20), one expects that the world-sheet parity does not change $\varepsilon_0$. For fixing the scaling dimensions at arbitrary $q$, we restrict ourselves to $p=1$, see eq.~\eqref{eq:p-jprime-vector-iv}. The reason is that for $p\geq 2$, there are two vector LRT states with $\frac{p-1}{2}=j^\prime+\frac{\varepsilon_0}{2}$ fixed, which possibly mix at finite $q$. For $p=1$, only the operator with $j^\prime=\frac{1}{2}$ and $\varepsilon_0=-$ exists. Given the absence of $k^0$ term in eq.~\eqref{eq:sft-vector-plus-minus}, we propose that the vector LRT state $\ket{(2,2;(\alpha,\bar{\alpha});\varepsilon_0)_n}$ is mapped to itself under the world-sheet parity. To fix the $q$-dependence of scaling dimension at $p=1$ up to order $\lambda^{-\frac{1}{2}}$, we assume that at fixed $n$, the coefficient of $\lambda^{(1-m)/4}$ is a polynomial in $q$ of degree at most $m$ where $0\leq m\leq 3$. Imposing the world-sheet parity, the polynomial assumption just mentioned, matching the pure NS-NS dimensions and the SFT corrections in eq.~\eqref{eq:sft-vector-plus-minus}, we find
\begin{align} \label{eq:finite-q-vector-plus-minus}
\Delta_{(2,2;(\alpha,\bar{\alpha});\varepsilon_0=-)}|_{p=1} ={}& \sqrt{2(\ell+1)}\,\lambda^{1/4}-1 \nonumber\\ &+\frac{8q^2+(1-q^2)(\ell+1)(3\ell-1)}{4\sqrt{2(\ell+1)}\,\lambda^{1/4}}+\mathcal{O}(\lambda^{-\frac{3}{4}}) \ .
\end{align}
We provide further evidence for this in Section~\ref{sec:ws-mixed-vector}, see in particular eq.~\eqref{eq:vs-vector-leading} at $p=1$.

\subsection{OPE coefficients at pure NS-NS point} \label{sec:ope-computation}
Given the states written in Section~\ref{sec:vertex-operators}, we now want to compute certain OPE coefficients-squared at pure NS-NS point, discussed in more detail below. Throughout the OPE computations sections, $(\Delta,\ell)=(\Delta_{\text{bot}},\ell_{\text{bot}})$ denote the scaling dimension and spin of the corresponding bottom component. As the insertions can be either in NS-sector or R-sector, we need to consider different correlation functions on the world-sheet. In fact, if all the vertex operators are in the canonical NS-sector picture, we compute
\begin{subequations} \label{eq:ope-squared}
\begin{equation} \label{eq:ope-squared-ns}
      \begin{split}
            \mathcal{C}^2(n,\ell,p) &=\frac{1}{\mathcal{F}(\Delta,\ell,p)}\\& \times \left( \alpha(k) \frac{\langle [\xi_0 \bar{\xi}_0 V_1](0,0;0,0) [P_+\bar{P}_+ V_2](1,1;1,1) V_3(\infty,\infty;\infty,\infty)\rangle}{\sqrt{\prod_{i=1}^{3} \braket{V_i|V_i}_{\text{boundary}}}}\right)^2 \ ,
      \end{split}
\end{equation}
so that the sum of picture numbers is correctly $(-2)$ on sphere. If two of the insertions are in the canonical R-sector picture while the other is in the NS-sector, we compute
\begin{equation} \label{eq:ope-squared-r}
      \begin{split}
            \mathcal{C}^2(n,\ell,p) &=\frac{1}{\mathcal{F}(\Delta,\ell,p)}\\& \times \left( \alpha(k) \frac{\langle [\xi_0 \bar{\xi}_0 V_1](0,0;0,0) V_2(1,1;1,1) V_3(\infty,\infty;\infty,\infty)\rangle}{\sqrt{\prod_{i=1}^{3} \braket{V_i|V_i}_{\text{boundary}}}}\right)^2 \ .
      \end{split}
\end{equation}
\end{subequations}
The elements that enter these formulas will be discussed momentarily. Before doing so, let us mention that in the subsequent subsections, we will calculate the above correlation functions for the following choices of operators:
\begin{enumerate}[label=(\roman*)]
\item In the first case, we set
\begin{equation} \label{eq:v1-v2-i}
      V_1 = \mathcal{W}_{1,\frac{1}{2},\frac{1}{2}} \ , \quad V_2 = \mathcal{W}_{p,-\frac{p}{2},-\frac{p}{2}} \ ,
\end{equation}
see eq.~\eqref{eq:half-bps} where $p$ takes the value defined in \eqref{eq:p-jprime-rel}. $V_3$ is given in \eqref{eq:LRT-state}. We note that the reason for picture-raising $V_2$ is because the sum of the picture numbers for the $3$-pt function must satisfy $\sum_{i=1}^{3} P_i = -2$. The picture-raised vertex operator is written in eqs.~\eqref{eq:picture-raised-W-full}.
\item Similar to the previous case, we consider
\begin{equation} \label{eq:v1-v2-ii}
      V_1 = \mathcal{W}_{1,\frac{1}{2},\frac{1}{2}} \ , \quad V_2 = \mathcal{X}_{p,-\frac{p}{2},-\frac{p}{2}} \ ,
\end{equation}
see eqs.~\eqref{eq:half-bps} and \eqref{eq:half-bps-X}, and eq.~\eqref{eq:p-jprime-rel}. $V_3$ is given in \eqref{eq:LRT-state}. See eqs.~\eqref{eq:picture-raised-X-full} for the vertex operator at picture $P=0$.
\item In the third case, we consider
\begin{equation} \label{eq:v1-v2-iii}
      V_1 = \mathcal{Y}^{+,+}_{1,\frac{1}{2},\frac{1}{2}} \ , \quad V_2 = \mathcal{Y}^{-,-}_{p,-\frac{p}{2},-\frac{p}{2}} \ ,
\end{equation}
see eq.~\eqref{eq:half-bps-Y}. $V_3$ is the NS-sector vertex associated with each of the states $\ket{(3,1;a)_n}$, $\ket{(1,3;\bar{a})_n}$ and $\ket{(3,3;(a,\bar{a}))_n}$ in eqs.~\eqref{eq:GLRT-state}, where $p$ is defined in \eqref{eq:p-jprime-rel} and $n\geq 1$.
\item Finally, for the vector LRT states, we consider
\begin{equation}
      \label{eq:v1-v2-iv} V_1 = \mathcal{W}_{1,\frac{1}{2},\frac{1}{2}} \ , \quad V_2 = \mathcal{Y}^{-,-}_{p,-\frac{p}{2},-\frac{p}{2}} \ , \quad p=1+2j^\prime+\varepsilon_0 \ ,
\end{equation}
see eqs.~\eqref{eq:half-bps} and \eqref{eq:half-bps-Y}, where $\varepsilon_0=\pm$ and $V_3$ is given in \eqref{eq:glrt-state-vector} with $\alpha=\bar{\alpha}=+$ fixed.
\end{enumerate}
Let us now discuss various ingredients entering the quantities in eqs.~\eqref{eq:ope-squared}. First of all, the world-sheet $3$-pt functions have been discussed in eqs.~\eqref{eq:ws-3pt-function-all}. The $2$-pt functions appearing in eq.~\eqref{eq:ope-squared}, following \cite{Maldacena:2001km}, in the NS-sector are the corresponding dual CFT $2$-pt functions computed from the world-sheet:
\begin{subequations} \label{eq:2pt-bdy}
\begin{equation} \label{eq:2pt-bdy-ns}
      \braket{V_i|V_i}_{\text{boundary}} = (2j_i-1) \langle [c_0 \bar{c}_0 \xi_0 \bar{\xi}_0 V_i](0,0;0,0) V_i^\dagger(\infty,\infty;\infty,\infty) \rangle \ .
\end{equation}
Here $V_i^\dagger$ denotes the dual insertion at infinity, and $j_i$ is the spin of the (decoupled) $\text{AdS}_3$ primary in $V_i$, see e.g.\ Appendix~C.2 of \cite{Alday:2026jkn} for more detail.\footnote{In the $x$-basis \eqref{eq:x-basis} and for the extremal states that we have considered, taking $x\to \infty$ already implements the transformation to the dual representations in $\mathfrak{sl}(2,\mathbb{R})^{(1)}_k$ up to an overall normalization. The reason is that $\lim_{x\to \infty} x^{2h} V(\Psi;x,z)$ maps the $\text{AdS}_3$ lowest weight state $\Psi$ with weight $h$ to a highest weight state with weight $-h$. As we are considering extremal states, such states are proportional to the states obtained using `$\dagger$' \cite{Gaberdiel:1997ia,Sen:2016bwe}, see Appendix~C.2 of \cite{Alday:2026jkn} for our conventions. Given this, with a slight abuse of notation, `$\dagger$' here denotes conjugation on the remaining fields.} The factor $(2j_i-1)$ has been derived using the boundary CFT Ward identities, see Appendix~A of \cite{Maldacena:2001km}. In the R-sector, one has
\begin{equation} \label{eq:2pt-bdy-r}
      \braket{V_i|V_i}_{\text{boundary}} = (2j_i-1) \langle [c_0 \bar{c}_0 \xi_0 \bar{\xi}_0 V_i](0,0;0,0) V_i^{\dagger,P=-\frac{3}{2}}(\infty,\infty;\infty,\infty) \rangle \ ,
\end{equation}
\end{subequations}
where the dual vertex has picture $(-\tfrac{3}{2})$ on both left- and right-moving sectors. In other words, these are vertex operators that once acted upon with the picture-raising operator $P_+\bar{P}_+$, see \eqref{eq:picture-raising}, they give the vertex in the canonical picture up to BRST-exact terms.

As mentioned above, the LRT states given in eqs.~\eqref{eq:LRT-state}, \eqref{eq:GLRT-state} and \eqref{eq:glrt-state-vector} are top components on the left and bottom components on the right. However, in order to compare with the results of \cite{Chester:2024wnb} and the results in the next sections, we need to compute the OPE coefficient-squared of the bottom component. In all these cases,
\begin{equation} \label{eq:s-top-component-ope-relation}
\mathcal{F}(\Delta,\ell,p) = \frac{[(2+\ell+\Delta)^2-(p-1)^2]^2}{16(2+\Delta+\ell)^2(1+\ell+\Delta)(3+\ell+\Delta)} \ ,
\end{equation}
relates the OPE coefficients-squared of the bottom component to the top component's. This factor can be computed by writing the long superblock in terms of the full correlator. In the OPE computations, $\Delta$ and $\ell$ denote the scaling dimension and spin of the bottom component, see eqs.~\eqref{eq:delta-ell}, \eqref{eq:GLRT-delta-ell} and \eqref{eq:vector-lrt-delta-ell}. In all four cases considered, the left-moving R-symmetry spin of the bottom component is $\frac{p-1}{2}$, which is equal to $j^\prime$ in the cases (i)--(iii), see eq.~\eqref{eq:p-jprime-rel}. However, in the case (iv), the left-moving R-symmetry spin of the bottom component equals $j^\prime+\frac{\varepsilon_0}{2}$, see \eqref{eq:p-jprime-vector-iv}. Finally, $\alpha(k)$ is a $k$-dependent normalization that comes from the picture-raising operator, the choice $\nu$ in \eqref{eq:little-gamma-x} and our conventions of fermionic OPEs in Section~\ref{sec:ws-review}. As shown in Appendix~\ref{app:ws-half-bps-corr}, this function can be fixed by computing the $3$-pt function of 1/2-BPS operators \eqref{eq:half-bps} following \cite{Gaberdiel:2007vu} and requiring it to agree with the symmetric orbifold computations. The result in our conventions is
\begin{equation} \label{eq:alpha-k}
      \alpha(k) = 2 \pi k \ .
\end{equation}

\subsection{OPE computations results} \label{sec:2and3pt-results}
As explained in the previous section, we want to compute the OPE coefficient-squared given in \eqref{eq:ope-squared} for all cases mentioned there. Here we quote the expression for $2$- and $3$-pt functions that appear in eqs.~\eqref{eq:ope-squared} explicitly. Finally, we apply the method explained in Appendix~\ref{app:ads3-large-k} to find the OPE coefficient-squared at large $k$.

Before we delve into the details of the computations, let us discuss the general method that we use for computing \eqref{eq:ope-squared}: in order to compute the $2$- and $3$-pt functions there, we first use the standard Ward identities to reduce the correlation function involving actions of currents to correlators involving only primaries of $\text{AdS}_3$ and $\text{S}^3$. For example, let us consider
\begin{equation}
    \mathcal{I}^{\text{ex}} = \langle V(\mathcal{J}^3_{-1}\ket{j,j}\ket{j^\prime,j^\prime};x,\bar{x};z,\bar{z}) \cdots \rangle \ ,
\end{equation}
where `$\cdots$' denotes other local field insertions. Using the commutation relations in \eqref{eq:sl2-r-comm-rel} and the definition of the $x$-basis in \eqref{eq:x-basis}, we find\footnote{$C_z$ is a small counter-clockwise contour around $z$. We use the convention that $\oint_{C_z}$ includes the overall $1/(2\pi i)$ factor, i.e.\ $\oint_{C_z} \frac{\text{d}t}{t-z} = 1$.}
\begin{equation} \label{eq:example-ward-x}
    \mathcal{I}^{\text{ex}} = \oint_{C_z} \frac{\text{d}t}{t-z} \, \langle \mathcal{J}^3(x,t) V(\ket{j,j}\ket{j^\prime,j^\prime};x,\bar{x};z,\bar{z}) \cdots \rangle \ ,
\end{equation}
where
\begin{equation}
    \mathcal{J}^3(x,z) = e^{x J^+_0} \mathcal{J}^3(z) e^{-x J^+_0} = \mathcal{J}^3(z)-x \mathcal{J}^+(z) \ .
\end{equation}
Then one can apply the world-sheet Ward identities to rewrite \eqref{eq:example-ward-x} as actions of the currents $\mathcal{J}^a$ on other field insertions `$\cdots$'. Performing this reduction recursively, eventually one is left with correlators of fermions and primaries of $\text{AdS}_3$ and $\text{S}^3$. The correlation functions involving only fermions $\psi^a$ and $\chi^a$ can be computed by straightforward Wick contractions. Correlation functions involving spin fields can be computed e.g.\ using bosonization and tracking cocycle factors. We follow the conventions of Appendix~C.4 of \cite{Alday:2026jkn} for these correlation functions. The $\text{AdS}_3$ and $\text{S}^3$ primary $2$- and $3$-pt functions have been computed in \cite{Zamolodchikov:1986bd,Dotsenko:1990zb,Teschner:1997ft,Teschner:1999ug,Maldacena:2001km,Gaberdiel:2007vu}. We have reviewed and fixed our conventions for these $2$- and $3$-pt functions in Appendix~\ref{app:2-3-pt-functions}. Given these, we have computed the $2$- and $3$-pt functions that appear in \eqref{eq:ope-squared} using \texttt{Mathematica} \cite{Headrick:Virasoro} for various levels exactly, and used these to guess the $2$- and $3$-pt functions for all levels (in simpler cases one can indeed analytically prove them \cite{Maldacena:2001km}). Having these, we have computed the OPE coefficient-squared exactly as a function of $k$. In the following, we quote the final results of the elements that enter \eqref{eq:ope-squared} for each case (i), (ii), (iii) and (iv). Also in each case we discuss the large radius expansion of the corresponding OPE coefficient-squared.

\subsubsection{\texorpdfstring{$\langle \mathcal{W}_{1,\frac{1}{2},\frac{1}{2}} \mathcal{W}_{p,-\frac{p}{2},-\frac{p}{2}} \ket{(1,1)_n} \rangle$}{W1 Wp with the (1,1) LRT}.} \label{sec:ope-i}

In this case, the choice of the two vertex operators is written in \eqref{eq:v1-v2-i}. The $2$-pt function is given in eq.~\eqref{eq:half-bps-2-pt} and we rewrite the result here:
\begin{equation} \label{eq:half-bps-2-pt-1}
      \braket{V_1|V_1}_{\text{boundary}} = 2\, k^2\, B_k(\tfrac{3}{2}) \ ,
\end{equation}
\begin{equation} \label{eq:half-bps-2-pt-2}
      \braket{V_2|V_2}_{\text{boundary}} = 2\, (1+j^\prime) \, k^2\, B_k(\tfrac{3}{2}+j^\prime) \ .
\end{equation}
We note that $j^\prime$ is the R-symmetry spin of $V_3$ in eq.~\eqref{eq:LRT-state} where eq.~\eqref{eq:p-jprime-rel} relates $\frac{p}{2}$, the R-symmetry spin of $\mathcal{W}_{p,-\frac{p}{2},-\frac{p}{2}}$, to $j^\prime$. The $2$-pt function of the LRT state in eq.~\eqref{eq:LRT-state} is given by
\begin{subequations} \label{eq:lrt-2pt}
\begin{equation}
      \braket{V_3|V_3}_{\text{boundary}} = (2j-1) \, \mathcal{I}^{(2)}_{\text{left}} \times \mathcal{I}^{(2)}_{\text{right}} B_k(j) \ , \label{eq:lrt-2pt-right}
\end{equation}
where\footnote{Some of the right-moving correlators that we have written, e.g.\ see eqs.~\eqref{eq:right-ns-ns-2} and \eqref{eq:lrt-3-pt-right}, can be obtained from eqs.~(5.23) and (5.40) in \cite{Maldacena:2001km} by using $k_{\text{there}}=k+2$ and the fact that vertex operators are normalized differently, see eq.~(5.20) therein.}
\begin{equation}
      \mathcal{I}^{(2)}_{\text{left}} = n! k (2j-1) \times \frac{\prod_{i=1}^{n} (2j+k+i-1) }{2n+1+2j} \ ,
\end{equation}
\begin{equation} \label{eq:right-ns-ns-2}
      \mathcal{I}^{(2)}_{\text{right}} = n! k \times \prod_{i=1}^n (k+1+i-2j) \ .
\end{equation}
\end{subequations}
We have obtained these expressions for $n=0,1,2,3,4$ in \texttt{Mathematica} and have guessed the pattern that appears.\footnote{For $n=0$, the $2$-pt function is also given by the above formulas if the product $\prod_{i=1}^n \cdots$ is interpreted as $1$.} For the $3$-pt function, we write
\begin{subequations}
\begin{align} \label{eq:3pt-to-calculate}
      \langle [\xi_0 \bar{\xi}_0 V_1](0,0;0,0) &[P_+ \bar{P}_+ V_2](1,1;1,1) V_3(\infty,\infty;\infty,\infty)\rangle \\ &= \mathcal{I}^{(3)}_{\text{left}} \, \mathcal{I}^{(3)}_{\text{right}}\, D_k(\tfrac{3}{2},\tfrac{3}{2}+j^\prime,j) \, C^\prime_k(\tfrac{1}{2},\tfrac{1}{2}+j^\prime,j^\prime) \nonumber \ ,
\end{align}
where $D_k(\tfrac{3}{2},\tfrac{3}{2}+j^\prime,j)$ is the $3$-pt function of $\text{AdS}_3$ primaries given in \eqref{eq:ads3-primaries}. Similarly, $C^\prime_k(\tfrac{1}{2},\tfrac{1}{2}+j^\prime,j^\prime)$ is the $3$-pt function of $\text{S}^3$ primaries given in \eqref{eq:s3-primaries}. Applying Ward identities to the $3$-pt function in \eqref{eq:3pt-to-calculate}, we obtain (for $n\geq 1$)
\begin{equation} \label{eq:lrt-3-pt-left}
      \mathcal{I}^{(3)}_{\text{left}} = 2(1+j^\prime)\, k \, \frac{\prod_{i=0}^{n} (j-j^\prime+i)(j+j^\prime+i) \prod_{i=2}^{n} (j+j^\prime+i)}{\prod_{i=0}^{2n+1} (2j+i)} \ ,
\end{equation}
\begin{equation} \label{eq:lrt-3-pt-right}
      \mathcal{I}^{(3)}_{\text{right}} = 2(1+j^\prime)\, k \, \prod_{i=2}^{n} (j-j^\prime-i-1) \ .
\end{equation}
\end{subequations}
Similar to above, we have computed these directly in \texttt{Mathematica} for $n=1,2,3,4,5$ and guessed the pattern that appears. Given these, the value of $\alpha(k)$ in \eqref{eq:alpha-k} and substituting \eqref{eq:delta-ell} into \eqref{eq:s-top-component-ope-relation}, we have computed the OPE coefficient-squared \eqref{eq:ope-squared-ns} exactly in $k$. In particular, we now apply the method of Appendix~\ref{app:ads3-large-k} to write an expansion for $\mathcal{C}^2(n,\ell,p)$ in \eqref{eq:ope-squared}. First, as discussed in \eqref{eq:prefactor-ope-coeff}, we write\footnote{The poles of the $1/\sin$ factors appearing in \eqref{eq:prefactor-ope-coeff} are precisely the poles of $D_k$ in \eqref{eq:sl2-d} for the physical states that we have considered, and therefore, $f$ remains finite.}
\begin{equation} \label{eq:ope-squared-formula-rel}
      \mathcal{C}^2(n,\ell,p) = \frac{\pi^3 \left(\delta_{\ell,0}+1\right) \lambda^{\frac{5}{4}+\frac{p-1}{2}}\, \tau^{-2}}{p!\,4^{\ell+\tau}\, \sin^2\!\left(\frac{\pi}{2}\left[\tau-(p-1)\right]\right)}\, f^{\text{(i)}}(n,\ell,p) \ ,
\end{equation}
where
\begin{equation}
      \tau = \Delta-\ell = 2j-2n-2 \ , \quad \ell = 2n \ , \quad \lambda=k^2 \ ,
\end{equation}
see eqs.~\eqref{eq:delta-ell} and \eqref{eq:p-jprime-rel}. We then write the expansion of $f^{(\text{i})}(n,\ell,p)$, i.e.\
\begin{equation} \label{eq:f-expansion}
      f^{\text{(i)}}(n,\ell,p) = \sum_{i=0}^{\infty} \frac{f^{\text{(i)}}_i(n,\ell,p)}{\lambda^{i/4}} \ .
\end{equation}
The expansion of $D_k(\tfrac{3}{2},\tfrac{3}{2}+j^\prime,j)$ with $j$ defined in \eqref{eq:j-def} is given in \eqref{eq:d-expansion}. The other elements, e.g.\ $C^\prime_k(\tfrac{1}{2},\tfrac{1}{2}+j^\prime,j^\prime)$, involve standard functions and can be expanded straightforwardly. Rewriting $f^{(\text{i})}$ in terms of the computed $\mathcal{C}^2(n,\ell,p)$ at finite $k$ and expanding at large $k$, we obtain
\begin{subequations} \label{eq:f-results-i}
\begin{align}
      f^{\text{(i)}}_0(n,\ell,p) &= \frac{(p+1)\,\ell^{\,\ell+p+\frac{3}{2}}}{2^{3\ell+p+\frac{5}{2}}\,\big[(\ell/2)!\big]^2\,(p-1)!} \ , \\
      \frac{f^{\text{(i)}}_1(n,\ell,p)}{f^{\text{(i)}}_0(n,\ell,p)} &= -\frac{5+4\ell-2(p-1)^2}{2\sqrt{2\ell}} \ , \\
      \frac{f^{\text{(i)}}_2(n,\ell,p)}{f^{\text{(i)}}_0(n,\ell,p)} &= \frac{5}{12}+\frac{21}{16\ell}-\ell+\frac{7\ell^2}{12}-\ell^2\zeta(3)
      -\frac{3\ell^2+6\ell-7}{6\ell}\,(p-1)\\&-\frac{3}{2}\,(p-1)^2+\frac{(p-1)^3}{3\ell}+\frac{(p-1)^4}{4\ell} \ , \nonumber \\
      \frac{f^{\text{(i)}}_3(n,\ell,p)}{f^{\text{(i)}}_0(n,\ell,p)} &= \sqrt{\frac{2}{\ell}}\,\Bigg[-\frac{11}{64\ell}+\frac{25}{24}+\frac{65\ell}{24}+\frac{37\ell^2}{48}-\frac{7\ell^3}{12}+\left(\frac{5\ell^2}{4}+\ell^3\right)\zeta(3) \\&
      +\frac{4\ell^3+13\ell^2+\frac{14}{3}\ell-\frac{20}{3}}{8\ell}\,(p-1) +\left(\frac{28\ell^3+24\ell^2-16\ell-77}{96\ell}-\frac{\ell^2}{2}\zeta(3)\right)(p-1)^2\nonumber \\&
      -\frac{3\ell^2+10\ell+1}{12\ell}\,(p-1)^3-\frac{24\ell-11}{48\ell}\,(p-1)^4+\frac{(p-1)^5}{6\ell}+\frac{(p-1)^6}{24\ell}\Bigg] \ , \nonumber
\end{align}
\end{subequations}
see eq.~\eqref{eq:delta-ell}.

\subsubsection{\texorpdfstring{$\langle \mathcal{W}_{1,\frac{1}{2},\frac{1}{2}} \mathcal{X}_{p,-\frac{p}{2},-\frac{p}{2}} \ket{(1,1)_n} \rangle$}{W1 Xp with the (1,1) LRT}.} \label{sec:ope-ii}
This computation is very similar to the computation done in Section~\ref{sec:ope-i}. The choice of $V_1$ and $V_2$ is written in \eqref{eq:v1-v2-ii}. In this case, the $2$-point functions of $V_1$ and $V_3$ are not changed, see eqs.~\eqref{eq:lrt-2pt} and \eqref{eq:half-bps-2-pt-1}, while for $V_2$ we get
\begin{equation} \label{eq:half-bps-2-pt-v2-ii}
      \braket{V_2|V_2}_{\text{boundary}} = 2\, j^\prime \, k^2\, B_k(j^\prime+\tfrac{1}{2}) \ .
\end{equation}
We note that this equation follows directly from \eqref{eq:half-bps-2-pt-2} by sending $p\mapsto p-2$, as then the bosonic primaries coincide. For the $3$-pt function, we write
\begin{subequations}
\begin{align} \label{eq:3pt-to-calculate-ii}
      \langle [\xi_0 \bar{\xi}_0 V_1](0,0;0,0) &[P_+ \bar{P}_+ V_2](1,1;1,1) V_3(\infty,\infty;\infty,\infty)\rangle \\ &= \mathcal{I}^{(3)}_{\text{left}} \, \mathcal{I}^{(3)}_{\text{right}} \, D_k(\tfrac{3}{2},j^\prime+\tfrac{1}{2},j) \, C^\prime_k(\tfrac{1}{2},j^\prime-\tfrac{1}{2},j^\prime) \nonumber \ ,
\end{align}
where $D_k(\tfrac{3}{2},\tfrac{1}{2}+j^\prime,j)$ and $C^\prime_k(\tfrac{1}{2},j^\prime-\tfrac{1}{2},j^\prime)$ are the $3$-pt functions of $\text{AdS}_3$ and $\text{S}^3$ primaries given in \eqref{eq:ads3-primaries} and \eqref{eq:s3-primaries}, respectively. Applying Ward identities discussed above, we obtain
\begin{equation} \label{eq:lrt-3-pt-left-ii}
      \mathcal{I}^{(3)}_{\text{left}} = k \, \frac{\prod_{i=0}^{n+1}(j+j^\prime-1+i) \prod_{i=1}^{n}(j-j^\prime+i)(j+j^\prime+i)}{\prod_{i=0}^{2n+1}(2j+i)} \ ,
\end{equation}
\begin{equation} \label{eq:lrt-3-pt-right-ii}
      \mathcal{I}^{(3)}_{\text{right}} = k \, \prod_{i=1}^{n}(j-j^\prime-i-1) \ .
\end{equation}
\end{subequations}
Given $\alpha(k)$ in \eqref{eq:alpha-k} and eq.~\eqref{eq:delta-ell}, we then have obtained the OPE coefficient-squared \eqref{eq:ope-squared} exactly as a function of $k$. Similar to before, we apply the method of Appendix~\ref{app:ads3-large-k} to write an expansion for $\mathcal{C}^2(n,\ell,p)$, see eq.~\eqref{eq:ope-squared-formula-rel}. More specifically, we first compute $f^{\text{(ii)}}$ similar to \eqref{eq:f-expansion}, and then use the expansion of $D_k(\tfrac{3}{2},\tfrac{1}{2}+j^\prime,j)$ given in \eqref{eq:d-expansion-ii} where $j$ is defined in \eqref{eq:j-def}. Our final result is
\begin{equation} \label{eq:f-results-ii}
      f^{\text{(ii)}}_i(n,\ell,p) = \frac{p-1}{p+1}\,f^{\text{(i)}}_i(n,\ell,p) \ , \quad i \in \{0,1,2,3\} \ ,
\end{equation}
see eqs.~\eqref{eq:f-results-i}, also note that $p=1+2 j^\prime$.

\subsubsection{\texorpdfstring{$\langle \mathcal{Y}^{+,+}_{1,\frac{1}{2},\frac{1}{2}} \mathcal{Y}^{-,-}_{p,-\frac{p}{2},-\frac{p}{2}} \ket{(d_L,d_R)_n} \rangle$}{Y1 Yp with the (dL,dR) LRT states}.} \label{sec:ope-iii}
In this case, the fields $V_1$ and $V_2$ are given in \eqref{eq:v1-v2-iii} and $V_3$ is the vertex operator for one of the states $\ket{(3,1;a)_n}$, $\ket{(1,3;\bar{a})_n}$ and $\ket{(3,3;(a,\bar{a}))_n}$ given in \eqref{eq:GLRT-state} for $n\geq 1$. In order to make the presentation of the OPE computation in this case uniform, let us denote the second labels of the left- and right-moving kets in \eqref{eq:GLRT-state} by $m_L$ and $m_R$, respectively. Thus, $(m_L,m_R)=(n-1,n)$ for $(3,1)$, $(m_L,m_R)=(n,n-1)$ for $(1,3)$ and $(m_L,m_R)=(n-1,n-1)$ for $(3,3)$. In this notation, for the bottom component we have
\begin{equation} \label{eq:delta-ell-tau-iii}
      \Delta=2j-2+m_L-m_R \ , \quad \ell=m_L+m_R \ ,
\end{equation}
see eqs.~\eqref{eq:GLRT-delta-ell} and \eqref{eq:j-def}. We also again emphasize that $p=1+2 j^\prime$. We begin by computing the dual CFT $2$-pt functions in \eqref{eq:2pt-bdy-r}, where one would need the fields $\mathcal{Y}$ at picture $P=-\frac{3}{2}$ expressed in eq.~\eqref{eq:half-bps-Y-p=-3/2}. Similar to the previous computations, we obtain
\begin{equation} \label{eq:y-2pt-iii}
      \braket{V_1|V_1}_{\text{boundary}}=\frac{k^2}{2}\,B_k(1) \ , \qquad \braket{V_2|V_2}_{\text{boundary}}=\frac{k^2}{2p}\,B_k(1+j^\prime) \ .
\end{equation}
Here we have used the normalization of the spin fields of $\mathrm{AdS}_3\times\mathrm{S}^3$ given in Appendix~C.4 of \cite{Alday:2026jkn},
\begin{equation} \label{eq:spin-fields-two-point}
      \langle S^{\alpha_1\beta_1}_{+}(1) S^{\alpha_2\beta_2}_{-}(0) \rangle = \epsilon^{\alpha_1\alpha_2} \epsilon^{\beta_1\beta_2} \ ,
\end{equation}
where $\epsilon^{+-}=-\epsilon^{-+}=1$. We also note that the factor $k^2/p=p \times (k/p)^2$ comes from expressing the vertex operator at picture $P=-\frac{3}{2}$ in both left- and right-moving sectors, see \eqref{eq:half-bps-Y-p=-3/2}. Regarding $V_3$, we first note that given $V_1$ and $V_2$ in \eqref{eq:v1-v2-iii}, by the background charge conservation of $\mathbb{T}^4$ fermions in \eqref{eq:t4-fermions}, only $\lambda^3$ contributes to the $3$-pt function. The $\lambda^3$ contribution in the $2$-pt function of $V_3$ is a factor of $(\frac{1}{2})$, see \eqref{eq:def-lambda-fermions}. Using \eqref{eq:lrt-2pt} and replacing the value of $n$ in the corresponding formulas with $m_L$ and $m_R$, we therefore find
\begin{subequations} \label{eq:glrt-2pt-iii}
\begin{equation}
      \braket{V_3|V_3}_{\text{boundary}} = \frac{(2j-1) B_k(j)}{2^{2n-m_L-m_R}} \, \mathcal{I}^{(2)}_{\text{left}}(m_L) \, \mathcal{I}^{(2)}_{\text{right}}(m_R) \ ,
\end{equation}
where
\begin{align} \label{eq:glrt-2pt-factors-iii}
      \mathcal{I}^{(2)}_{\text{left}}(m_L) &= \frac{m_L!\,k\,(2j-1)}{2j+2m_L+1} \prod_{i=1}^{m_L} (2j+k+i-1) \ , \\ \mathcal{I}^{(2)}_{\text{right}}(m_R) &= m_R!\,k \prod_{i=1}^{m_R} (k+1+i-2j) \ ,
\end{align}
\end{subequations}
are directly obtained from \eqref{eq:lrt-2pt}. Also see above eq.~\eqref{eq:delta-ell-tau-iii} for the definition of $m_L$ and $m_R$ in terms of $n$. $2^{2n-m_L-m_R}$ is the result of the factors of $2$ coming from the $2$-pt function of $\lambda^3$ and $\bar{\lambda}^3$ as discussed. For the $3$-pt function, similar to previous computations, by applying the $\mathrm{AdS}_3$ Ward identities, we find\footnote{Here we have already used that $C^\prime_k(0,j^\prime,j^\prime)=1$, see Appendix~\ref{app:su2}.}
\begin{subequations}
\begin{align} \label{eq:3pt-to-calculate-iii}
      &\langle [\xi_0\bar{\xi}_0 V_1](0,0;0,0)\,V_2(1,1;1,1)\,V_3(\infty,\infty;\infty,\infty)\rangle \nonumber\\ &\qquad=\left(-\frac{1}{2}\right)^{2n-m_L-m_R}\mathcal{I}^{(3)}_{\text{left}}(m_L)\,\mathcal{I}^{(3)}_{\text{right}}(m_R)\,D_k(1,1+j^\prime,j) \ ,
\end{align}
where
\begin{align} \label{eq:glrt-3pt-factors-iii}
      \mathcal{I}^{(3)}_{\text{left}}(m_L) &= -\frac{k}{\sqrt{2}} \, \frac{\prod_{i=1}^{m_L}(j+j^\prime+i) \prod_{i=0}^{m_L}(j+j^\prime+i)(j-j^\prime+i)}{\prod_{i=0}^{2m_L+1}(2j+i)} \ , \\ \mathcal{I}^{(3)}_{\text{right}}(m_R) &= \frac{k}{\sqrt{2}} \prod_{i=1}^{m_R}(j-j^\prime-i-1) \ .
\end{align}
\end{subequations}
We note that in evaluating the $3$-pt function here and in the next subsection, the following spin field correlators have been used (see Appendix~C.4 of \cite{Alday:2026jkn})
\begin{subequations} \label{eq:spin-fields-3pt-functions}
\begin{align}
    \langle \psi^a(z_1) S^{\alpha\beta}_-(z_2) S^{\eta\nu}_-(z_3) \rangle
    &= (t^a_-)^\alpha_{\kappa}\,\epsilon^{\kappa\eta}\epsilon^{\beta\nu}
    \, z_{12}^{-\frac{1}{2}} z_{13}^{-\frac{1}{2}} z_{23}^{-\frac{1}{4}} \ , \label{eq:psiss} \\
    \langle S^{\alpha\beta}_-(z_1) S^{\eta\nu}_-(z_2) \psi^a(z_3) \rangle
    &= -(t^a_-)^\alpha_{\kappa}\,\epsilon^{\kappa\eta}\epsilon^{\beta\nu}
    \, z_{12}^{-\frac{1}{4}} z_{13}^{-\frac{1}{2}} z_{23}^{-\frac{1}{2}} \ , \label{eq:sspsi}\\
    \langle \psi^a(z_1) S^{\alpha\beta}_-(z_2)
    [\psi^b_{-1} S^{\eta\nu}_+](z_3) \rangle
    &= \epsilon^{\beta\nu} \, z_{12}^{-\frac{1}{2}}
    z_{13}^{-\frac{1}{2}} z_{23}^{-\frac{5}{4}} \left[ \frac{z_{12}}{z_{13}} q^{ab}\epsilon^{\alpha\eta}
    - \frac{1}{2}(t^a_-)^\alpha_{\kappa}
    (t^b_+)^\kappa_{\tau}\,\epsilon^{\tau\eta} \right] \ , \label{eq:psispsis}
\end{align}
\end{subequations}
where $z_{ij}=z_i-z_j$, $(t^a_\pm)^{\alpha}_\beta$ are defined in eqs.~\eqref{eq:tmatrices-sl2-su2} and the only non-vanishing components of $q^{ab}$ are
\begin{equation}
    q^{+-}=q^{-+}=k \ , \qquad q^{33}=-\frac{k}{2} \ .
\end{equation}
More specifically, in this subsection we have used eq.~\eqref{eq:sspsi}. We also note that the overall factor $\left(-\frac{1}{2}\right)^{2n-m_L-m_R}$ in \eqref{eq:3pt-to-calculate-iii} comes from computing
\begin{equation} \label{eq:torus-current-3pt-iii}
      \langle \Theta^{+-}(0)\,\Theta^{--}(1)\,\lambda^3(\infty) \rangle = -\tfrac{1}{2} \langle \Theta^{+-}(0)\,\Theta^{--}(1) \rangle \ ,
\end{equation}
see \eqref{eq:t4-spin-fields},
\eqref{eq:def-lambda-fermions} and \eqref{eq:delta-ell-tau-iii}. Substituting the $2$- and $3$-pt function results into \eqref{eq:ope-squared-r} and using \eqref{eq:alpha-k}, we get the OPE coefficient-squared of the bottom component. In order to express this result as a large-$k$ expansion, we use the prefactor in \eqref{eq:ope-squared-formula-rel}, see eq.~\eqref{eq:delta-ell-tau-iii}. In fact, having the expansion of $D_k(1,1+j^\prime,j)$ in \eqref{eq:d-expansion-iii}, we obtain the coefficients of $f^{\text{(iii)}}_i$ for $i\in\{0,1,2,3\}$. Suppressing the arguments $(n,\ell,p)$, we get
\begin{equation} \label{eq:f0-results-iii}
      f^{(3,1)}_0=f^{(1,3)}_0=\frac{1+\delta_{n,1}}{2}\,f^{(3,3)}_0=\frac{p\,n^{2n+p+\frac32}}{2^{4n-1}(n!)^2(p-1)!} \ ,
\end{equation}
see \eqref{eq:ope-squared-formula-rel} regarding the factor $(1+\delta_{n,1})$ for $(3,3)_1$. For the $(3,1)$ states, we find
\begin{subequations} \label{eq:f-results-iii-31}
\begin{align}
      \frac{f^{(3,1)}_1}{f^{(3,1)}_0}&=\frac{2p^2-8p-3-8n}{4\sqrt{n}} \ , \\ \frac{f^{(3,1)}_2}{f^{(3,1)}_0}&=\left(\frac73-4\zeta(3)\right)n^2-(p+1)n-\frac{18p^2-60p+1}{12} \nonumber\\ &\quad+\frac{12p^4-80p^3+216p^2+32p+27}{96n} \ , \\ \frac{f^{(3,1)}_3}{f^{(3,1)}_0}&=\frac{1}{\sqrt{n}}\Bigg[-\frac{14n^3}{3}+\frac{14p^2-32p+27}{12}\,n^2-\frac{6p^3-36p^2+15p-38}{12}\,n \nonumber\\ &\quad-\frac{12p^4-76p^3+184p^2-90p+9}{24}+(8n-2p^2+8p+3)n^2\zeta(3) \nonumber\\ &\quad+\frac{8p^6-64p^5+324p^4-944p^3+454p^2-264p+33}{384n}\Bigg] \ .
\end{align}
\end{subequations}
For the $(1,3)$ states, we obtain
\begin{subequations} \label{eq:f-results-iii-13}
\begin{align}
      \frac{f^{(1,3)}_1}{f^{(1,3)}_0}&=\frac{2p^2+5-8n}{4\sqrt{n}} \ , \\ \frac{f^{(1,3)}_2}{f^{(1,3)}_0}&=\left(\frac73-4\zeta(3)\right)n^2-(p+1)n-\frac{18p^2-12p+25}{12} \nonumber\\ &\quad+\frac{12p^4+16p^3+72p^2-16p+51}{96n} \ , \\ \frac{f^{(1,3)}_3}{f^{(1,3)}_0}&=\frac{1}{\sqrt{n}}\Bigg[-\frac{14n^3}{3}+\frac{14p^2+24p+83}{12}\,n^2-\frac{6p^3-12p^2+39p+10}{12}\,n \nonumber\\ &\quad-\frac{12p^4-4p^3+40p^2-38p+25}{24}+(8n-2p^2-5)n^2\zeta(3) \nonumber\\ &\quad+\frac{8p^6+32p^5+68p^4+48p^3+134p^2-80p+33}{384n}\Bigg] \ .
\end{align}
\end{subequations}
Finally, for the $(3,3)$ states, we find
\begin{subequations} \label{eq:f-results-iii-33}
\begin{align}
      \frac{f^{(3,3)}_1}{f^{(3,3)}_0}&=\frac{2p^2-4p+5-8n}{4\sqrt{n}} \ , \\ \frac{f^{(3,3)}_2}{f^{(3,3)}_0}&=\left(\frac73-4\zeta(3)\right)n^2-(p+1)n-\frac{18p^2-48p+25}{12} \nonumber\\ &\quad+\frac{12p^4-32p^3+168p^2-232p+75}{96n} \ , \\ \frac{f^{(3,3)}_3}{f^{(3,3)}_0}&=\frac{1}{\sqrt{n}}\Bigg[-\frac{14n^3}{3}+\frac{14p^2-4p+83}{12}\,n^2-\frac{6p^3-24p^2+63p+10}{12}\,n \nonumber\\ &\quad-\frac{12p^4-52p^3+160p^2-214p+49}{24}+(8n-2p^2+4p-5)n^2\zeta(3) \nonumber\\ &\quad+\frac{8p^6-16p^5+196p^4-672p^3+1302p^2-1244p+249}{384n}\Bigg] \ .
\end{align}
\end{subequations}

\subsubsection{\texorpdfstring{$\langle \mathcal{W}_{1,\frac{1}{2},\frac{1}{2}} \mathcal{Y}^{-,-}_{p,-\frac{p}{2},-\frac{p}{2}} \ket{(2,2;(\alpha,\bar{\alpha});\varepsilon_0)_n} \rangle$}{W1 Yp with vector LRT}.} \label{sec:ope-iv}
In this case, the choice of vertex operators is written in \eqref{eq:v1-v2-iv}. We note that $\frac{p}{2}$ is the (left-moving) R-symmetry spin of the external operator, and the R-symmetry spin of the vector LRT is related to $p$ via \eqref{eq:p-jprime-vector-iv}, where $\varepsilon_0=\pm$ labels the two possible R-symmetry spins $j^\prime\pm\frac{1}{2}$ of the vector LRT, see \eqref{eq:glrt-state-vector} and below. The OPE computation in this case is very similar to the previous sections: first, the $2$-pt functions are
\begin{equation} \label{eq:external-2pt-iv}
      \braket{V_1|V_1}_{\text{boundary}} = 2\,k^2\,B_k(\tfrac{3}{2}) \ , \qquad \braket{V_2|V_2}_{\text{boundary}} = \frac{k^2}{2p}\,B_k(\tfrac{p+1}{2}) \ .
\end{equation}
For $V_3$, one needs to consider the vertex operator in picture $(-\frac{3}{2})$ and compute the $2$-pt function \eqref{eq:2pt-bdy-r}. The states in picture $(-\frac{3}{2})$ are given in \cite{Alday:2026jkn}, see below (2.64) there. Using these states, the final answer is given by
\begin{subequations} 
\begin{equation} \label{eq:vector-lrt-2pt-iv}
      \braket{V_3|V_3}_{\text{boundary}} = \frac{(2j-1)\,B_k(j)}{2} \, \mathcal{I}^{(2)}_{\text{left}} \, \mathcal{I}^{(2)}_{\text{right}} \ ,
\end{equation}
where
\begin{align}\label{eq:vector-lrt-2pt-factors-iv}
      \mathcal{I}^{(2)}_{\text{left}} &= \frac{2j^\prime+1}{2j^\prime+\frac{1+\varepsilon_0}{2}} \, \frac{n!\,k\,(2j-1)}{(2j+2n)\big(j+n-\frac{1}{2}-\varepsilon_0(j^\prime+\frac{1}{2})\big)} \prod_{i=1}^{n}(2j+k+i-1) \ , \\
      \mathcal{I}^{(2)}_{\text{right}} &= \frac{2j^\prime+1}{2j^\prime+\frac{1+\varepsilon_0}{2}} \, \frac{n!\,k}{j-n-\frac{1}{2}+\varepsilon_0(j^\prime+\frac{1}{2})} \prod_{i=1}^{n}(k+1+i-2j) \ .
\end{align}
\end{subequations}
We note that the overall factor of $(\frac{1}{2})$ in \eqref{eq:vector-lrt-2pt-iv} comes from the torus spin fields $2$-pt functions, see \eqref{eq:t4-spin-fields}. Also, $\left(\frac{2j^\prime+1}{2j^\prime+\frac{1+\varepsilon_0}{2}}\right)$ comes from the $\text{S}^3$ $2$-pt function, where for $\varepsilon_0=+$ is $1$ while for $\varepsilon_0=-$ is $(1+\frac{1}{2j^\prime})$. Moreover, as explained in Section~2.4 of \cite{Alday:2026jkn}, the states at picture $P=-\frac{3}{2}$ do not include $\psi^a_{-1}$ and involve overall normalization factors $\gamma_n^{\pm,\varepsilon_0}$, see eq.~(2.68) in that paper:
\begin{equation}
      \gamma_n^{\pm,\varepsilon_0} = \frac{k}{-n\mp(j-\frac{1}{2})+\varepsilon_0(j^\prime+\frac{1}{2})} \ .
\end{equation}
Having these and using \eqref{eq:spin-fields-two-point}, $\mathcal{I}^{(2)}_{\text{left}}$ and $\mathcal{I}^{(2)}_{\text{right}}$ have been directly computed by applying the $\text{AdS}_3$ Ward identities, similar to the previous sections, and we have obtained the written answers.

For the $3$-pt function in \eqref{eq:ope-squared-r}, the vertex operators $V_i$ in \eqref{eq:v1-v2-iv} are already at the correct picture numbers, i.e.\ their picture numbers saturate the desired background charge. One can then compute the correlation function by applying Ward identities, similar to the previous computations. Regarding the spin fields $3$-pt functions with fermions, we need the correlators in eqs.~\eqref{eq:psiss} and \eqref{eq:psispsis}. Assembling different contributions using \texttt{Mathematica}, our final result is
\begin{subequations}
\begin{align} \label{eq:3pt-to-calculate-iv}
      &\langle [\xi_0\bar{\xi}_0 V_1](0,0;0,0)\,V_2(1,1;1,1)\,V_3(\infty,\infty;\infty,\infty)\rangle \nonumber\\ &\qquad = \mathcal{I}^{(3)}_{\text{left}}\,\mathcal{I}^{(3)}_{\text{right}} \,D_k(\tfrac{3}{2},1+j^\prime+\tfrac{\varepsilon_0}{2},j)\,C^\prime_k(\tfrac{1}{2},j^\prime+\tfrac{\varepsilon_0}{2},j^\prime) \ ,
\end{align}
where
\begin{align} \label{eq:vector-lrt-3pt-factors-iv}
      \mathcal{I}^{(3)}_{\text{left}} &= \frac{k \, \varepsilon_0}{\sqrt{2}} \, \frac{2j^\prime+1}{2j^\prime+\frac{1+\varepsilon_0}{2}} \, \frac{\prod_{i=0}^{n}(j+j^\prime+i+\tfrac{\varepsilon_0-1}{2})}{\prod_{i=0}^{2n}(2j+i)} \\ &\quad \times \prod_{i=1}^{n-1}(j+j^\prime+i+\tfrac{1+\varepsilon_0}{2}) \prod_{i=1}^{n}(j-j^\prime+i-\tfrac{1+\varepsilon_0}{2}) \ , \nonumber \\ \mathcal{I}^{(3)}_{\text{right}} &= \frac{k \, \varepsilon_0}{\sqrt{2}} \, \frac{2j^\prime+1}{2j^\prime+\frac{1+\varepsilon_0}{2}} \prod_{i=1}^{n-1}(j-j^\prime-i-1-\tfrac{1+\varepsilon_0}{2}) \ .
\end{align}
\end{subequations}
As in the $2$-pt function, the factor of $(1/\sqrt{2})$, in both left- and right-moving sectors, comes from the $\mathbb{T}^4$ spin fields, i.e.\
\begin{equation} \label{eq:torus-spin-field-pairing-iv}
      \langle \Theta^{--}(1)\,\Theta^{+-}(\infty)\rangle \, \langle \bar{\Theta}^{--}(1)\,\bar{\Theta}^{+-}(\infty)\rangle = \frac{1}{2} \ .
\end{equation}
Given the $2$- and $3$-pt function results above, the OPE coefficient-squared of the bottom component \eqref{eq:ope-squared-r} is computed exactly as a function of $k$, see eqs.~\eqref{eq:vector-lrt-delta-ell} and \eqref{eq:s-top-component-ope-relation}. Similar to the previous sections, one can then compute the large-radius expansion $f_i^{(\varepsilon_0)}$ defined in eqs.~\eqref{eq:ope-squared-formula-rel} and \eqref{eq:f-expansion}. The expansions of the relevant $D_k$ functions that appear in \eqref{eq:3pt-to-calculate-iv} are given in eqs.~\eqref{eq:d-expansion} and \eqref{eq:d-expansion-ii}. Using these and expanding other standard functions, we obtain (for $n\geq 1$)
\begin{subequations} \label{eq:f-results-iv}
\begin{align}
      f^{(\varepsilon_0)}_0 &= \frac{(p-\varepsilon_0)\,n^{2n+p+\frac{3}{2}}}{2^{4n-1}(n!)^2(p-1)!} \ , \\
      \frac{f^{(\varepsilon_0)}_1}{f^{(\varepsilon_0)}_0} &= \frac{2p^2-4p+1-8n}{4\sqrt{n}} \ ,
\end{align}
\begin{equation}
\begin{split}
      \frac{f^{(\varepsilon_0)}_2}{f^{(\varepsilon_0)}_0} &= \left(\frac{7}{3}-4\zeta(3)\right)n^2-(p+1)n-\frac{18p^2-36p+13}{12} \\
      &\quad+\frac{12p^4-32p^3+48p^2-64p+27}{96n}+\frac{(1-\varepsilon_0)p(2p+1)}{4n} \ ,
\end{split}
\end{equation}
\begin{equation}
\begin{split}
      \frac{f^{(\varepsilon_0)}_3}{f^{(\varepsilon_0)}_0} &= \frac{1}{\sqrt{n}}\Bigg[-\frac{14n^3}{3}+\frac{14p^2-4p+55}{12}\,n^2-\frac{6p^3-24p^2+27p-14}{12}\,n \\
      &\quad-\frac{12p^4-40p^3+64p^2-64p+17}{24}+(8n-2p^2+4p-1)n^2\zeta(3) \\
      &\quad+\frac{8p^6-16p^5+4p^4-64p^3+198p^2-172p+33}{384n} \\
      &\quad+\frac{(1-\varepsilon_0)p^2(2p^2-4p+1-8n)}{8n}\Bigg] \ ,
\end{split}
\end{equation}
\end{subequations}
see \eqref{eq:p-jprime-vector-iv}.

\section{Worldsheet insertions at first curvature order}\label{sec:ansatz}

In this section, we first recall the soft-graviton argument of~\cite{Alday:2023jdk} and then generalize it to include the background $B$-field, using a bosonic toy model. The goal is to motivate the space of functions entering our worldsheet ansatz for the curvature corrections. We suppress the $\text{SO}(4)$ flavour indices.

\subsection{Soft graviton insertion}\label{sec:soft-insertions}

In flat target space with metric $\eta_{\mu\nu}$, the Polyakov action takes the form\footnote{The measure is conventionally defined as $\rmd^2z=\rmd z\,\rmd\bar z/(-2\pi\ii)$.}
\beq
 S_0=\int\rmd^2z\,\partial X\cdot\bar\partial X\, ,
\eeq
where $\partial=\partial_z$ and $\bar\partial=\partial_{\bar z}$. The four-point function of vertex operators $V_i=e^{\ii k_i\cdot X}$ gives the Koba--Nielsen factor in \eqref{flatVS}. In curved space, we replace $\eta_{\mu\nu}$ by $G_{\mu\nu}(\sqrt{\alpha'}X)$ and expand around flat space. We keep track of the powers of $\alpha'=\ell_s^2$ and $R_{\rm AdS}$ and suppress overall numerical factors. To quadratic order in Riemann normal coordinates, we have
\beq
 G_{\mu\nu}(\sqrt{\alpha'}X) - \eta_{\mu\nu}
 \propto \alpha' R_{\rho\mu\nu\sigma}X^\rho X^\sigma\, .
\eeq
For $\text{AdS}_3$ of radius $R_{\rm AdS}$, $R_{\rho\mu\nu\sigma}\propto
(\eta_{\nu\rho}\eta_{\mu\sigma}-\eta_{\rho\sigma}\eta_{\mu\nu})/R_{\rm AdS}^2$.
Writing $S=S_0+S_R+\cdots$ where `$\cdots$' refers to higher curvature corrections, we thus have
$S_R\sim\alpha'/R_{\rm AdS}^2=\lambda^{-1/2}$.
Expanding $e^{-S}$ to first order in $S_R$, we obtain
\beq
 \int\mathcal D X\,e^{-S} V_1 V_2 V_3 V_4
 =\int\mathcal D X\,e^{-S_0}(1-S_R+\cdots) V_1 V_2 V_3 V_4\, .
\eeq
The term $(-S_R)$ gives a contribution proportional to the five-point integral, i.e.\
\beq
 \frac{\alpha'}{R_{\rm AdS}^2}\int\rmd^2z\,\rmd^2u\,
 \langle V_1(0)V_2(z)V_3(1)V_4(\infty)\mathcal V_R(u)\rangle_0\, ,
\eeq
where
\beq
\mathcal V_R=(X\cdot\partial X)(X\cdot\bar\partial X)-X^2\partial X\cdot\bar\partial X\, .
\eeq
The subscript `$0$' shows that the computation is performed using the flat string action $S_0$. Because of the terms proportional to $X$, $\mathcal V_R$ is not itself a physical vertex operator. Instead, we obtain it by differentiating the graviton vertex twice with respect to its momentum $\xi$ and taking the soft limit $\xi\to0$, i.e.\
\beq\label{eq:soft-graviton}
 \mathcal V_R
 \mathrel{\propto}\left[(\partial_{\xi^\mu}\partial_{\xi^\nu}
       -\eta_{\mu\nu}\Box_\xi)\mathcal V_{\xi,+}^{\mu\nu}\right]_{\xi=0}\, , \quad
 \mathcal V_{\xi,+}^{\mu\nu}
 =e^{\ii\xi\cdot X}\bigl(\partial X^\mu\bar\partial X^\nu
       +\partial X^\nu\bar\partial X^\mu\bigr)\, .
\eeq
After stripping off the four-point Koba--Nielsen factor, the finite part of the regulated $u$ integral at fixed $z$ gives a linear combination of weight-three SVMPLs and $\zeta(3)$, see \cite{Alday:2023jdk}.

\subsection{Generalization to $B$-field insertion}

In the presence of a background $B$-field, the Polyakov action acquires the additional term
\beq
 S_B=\int\rmd^2z\,B_{\mu\nu}(\sqrt{\alpha'}X)\,\partial X^\mu\bar\partial X^\nu\, . \label{eq:s-b-polyakov}
\eeq
For the mixed-flux background, the field strength $H=\rmd B$ is proportional to the sum of the volume forms on $\text{AdS}_3$ and $\text{S}^3$. In an orthonormal frame on $\text{AdS}_3$, we have (the indices are restricted to $\text{AdS}_3$ indices)
\beq
 H_{\mu\nu\rho}\mathrel{\propto}\frac{q}{R_{\rm AdS}}\epsilon_{\mu\nu\rho}\, ,
 \qquad \nabla_\sigma H_{\mu\nu\rho}=0\, .
\eeq
In Fock--Schwinger gauge the leading term in the expansion of $B_{\mu\nu}$ is linear in $X$:
\beq
 B_{\mu\nu}(\sqrt{\alpha'}X)\propto \sqrt{\alpha'}\,X^\rho H_{\rho\mu\nu}\, .
\eeq
Since $\nabla H=0$, the quadratic term vanishes.

\paragraph{One $B$-field insertion.}

The linear term discussed above gives $S_H\propto\sqrt{\alpha'}\int\rmd^2u\,\mathcal V_H(u)$, where we have written $S_B=S_H+\cdots$ and `$\cdots$' refers to higher-order expansions. Since $B$ is linear in $X$ at this order, we follow the same reasoning as the previous section and obtain $\mathcal V_H$ by differentiating the antisymmetric vertex once with respect to its momentum~$\xi$ and taking the soft limit $\xi\to0$, i.e.\
\beq\label{eq:soft-H}
\begin{aligned}
 \mathcal V_H&\mathrel{\propto} H_{\rho\mu\nu}X^\rho\partial X^\mu\bar\partial X^\nu
 \mathrel{\propto}\left.H_{\rho\mu\nu}
 \frac{\partial}{\partial\xi_\rho}\mathcal V_{\xi,-}^{\mu\nu}\right|_{\xi=0}\, ,\\
 \mathcal V_{\xi,-}^{\mu\nu}
 &=e^{\ii\xi\cdot X}\bigl(\partial X^\mu\bar\partial X^\nu
       -\partial X^\nu\bar\partial X^\mu\bigr)\, .
\end{aligned}
\eeq
As in Section~\ref{sec:soft-insertions}, the term $(-S_H)$ in the expansion
of $e^{-S}$ gives a five-point worldsheet integral. Integrating over $u$ gives the weight-two SVMPL
\beq\label{eq:soft-P2}
 \int\rmd^2u\log|u-z|^2
 \left[\frac{1}{u(\bar u-1)}-\frac{1}{(u-1)\bar u}\right]
 =P_2(z,\bar z)=\cL_{01}-\cL_{10}\, .
 \eeq
Since $P_2$ is odd under $z\leftrightarrow\bar z$, its integral against
the four-point Koba--Nielsen factor vanishes. For four $\text{SO}(4)$ vectors at the NS--NS point, however, the spin-field and superghost
contractions in \eqref{eq:half-bps-Y} give an odd contribution\footnote{The even terms vanish upon integration against $P_2$.} proportional to
\beq\label{eq:soft-spin-numerator}
 \epsilon^{IJKL}\frac{z-\bar z}{|z(1-z)|^2}\, .
\eeq
Using $S_H\sim q\sqrt{\alpha'}/R_{\rm AdS}=q\lambda^{-1/4}$ and stripping off $\epsilon^{IJKL}$ and the momentum dependence of the contraction with $H$, we obtain
\beq \label{eqn-Ahalf}
 \cA_\epsilon^{(1/2)}(S,T)
 \ \propto\ q\int_{\mathbb C}\rmd^2z\,
 \frac{(z-\bar z)P_2(z,\bar z)}{|z|^{2S+2}|1-z|^{2T+2}}\, .
\eeq

\paragraph{Two $B$-field insertions.}
At order $\lambda^{-1/2}$ the expansion of $e^{-S}$ gives
terms proportional to $S_R$ and $S_H^2$.
Each $\mathcal V_H$ supplies one power of $q/R_{\rm AdS}$, so
$S_H^2\sim q^2\alpha'/R_{\rm AdS}^2=q^2\lambda^{-1/2}$.
At fixed $z$ this term gives the six-point integral
\beq
 \langle V_1V_2V_3V_4 S_H^2\rangle_0
 \propto\alpha'\int\rmd^2u\,\rmd^2v\,
 \langle V_1(0)V_2(z)V_3(1)V_4(\infty)
 \mathcal V_H(u)\mathcal V_H(v)\rangle_0\, .
\eeq
Each of the three fields in $\mathcal V_H(u)$ can contract with an
external vertex $V_i=e^{\ii k_i\cdot X}$ or with a field in
$\mathcal V_H(v)$. The relevant Wick contractions are
\beq
\begin{aligned}
 X^\mu(u)V_i(z_i)&\propto k_i^\mu\log|u-z_i|^2\,V_i(z_i)\, ,
 &\langle X^\mu(u)X^\nu(v)\rangle_0&\propto\eta^{\mu\nu}\log|u-v|^2\, ,\\
 \partial X^\mu(u)V_i(z_i)&\propto\frac{k_i^\mu}{u-z_i}\,V_i(z_i)\, ,
 &\langle\partial X^\mu(u)\partial X^\nu(v)\rangle_0
 &\propto\frac{\eta^{\mu\nu}}{(u-v)^2}\, .
\end{aligned}
\eeq
Each contraction with $V_i$ brings down $k_i^\mu$ from the exponential.
The worldsheet derivatives $\partial$ and $\bar\partial$ act on the propagator. With $r$ denoting the number of contractions between the two insertions $\mathcal{V}_H(u)$ and $\mathcal{V}_H(v)$ (so $r=0,1,2$ for connected contributions), the remaining $6-2r$ fields contract with the external vertices. Since $H\propto\epsilon$, the two epsilon tensors pair the momenta into $3-r$ scalar products, giving degree $3-r$ in $S,T$ variables. 

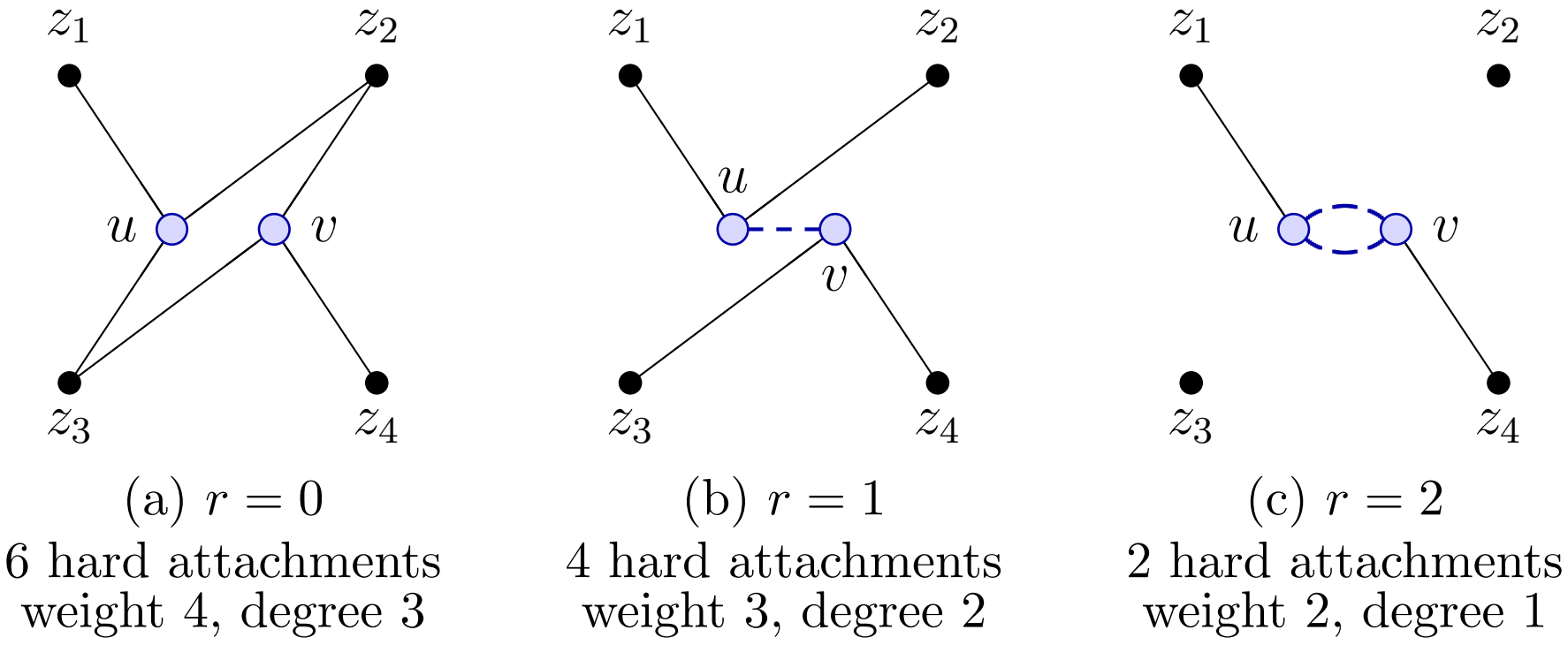
\begin{figure}[ht]
\centering
\setlength{\unitlength}{1.15cm}
\begin{picture}(9.3,4.3)(0,-2.75)
\multiput(0,0)(3.65,0){3}{
  \put(0,1){\line(2,-3){.667}}\put(2,-1){\line(-2,3){.667}}}
\multiput(0,0)(3.65,0){2}{
  \put(2,1){\line(-4,-3){1.333}}\put(0,-1){\line(4,3){1.333}}}
\put(0,-1){\line(2,3){.667}}\put(2,1){\line(-2,-3){.667}}
{\color{blue!65!black}\linethickness{.8pt}
 \multiput(4.415,0)(.185,0){3}{\line(1,0){.10}}
 \put(7.30,0){
  \qbezier(.72,.04)(.78,.10)(.84,.12)
  \qbezier(.93,.145)(1,.16)(1.07,.145)
  \qbezier(1.16,.12)(1.22,.10)(1.28,.04)
  \qbezier(.72,-.04)(.78,-.10)(.84,-.12)
  \qbezier(.93,-.145)(1,-.16)(1.07,-.145)
  \qbezier(1.16,-.12)(1.22,-.10)(1.28,-.04)}}
\multiput(0,0)(3.65,0){3}{
 \multiput(0,1)(2,0){2}{\circle*{.14}}
 \multiput(0,-1)(2,0){2}{\circle*{.14}}
 \put(0,1.32){\makebox(0,0){$z_1$}}\put(2,1.32){\makebox(0,0){$z_2$}}
 \put(0,-1.28){\makebox(0,0){$z_3$}}\put(2,-1.28){\makebox(0,0){$z_4$}}
 \multiput(.667,0)(.666,0){2}{
   \put(0,0){\color{blue!65!black}\circle*{.22}}
   \put(0,0){\color{blue!15}\circle*{.18}}}}
\multiput(.34,0)(7.30,0){2}{\makebox(0,0){$u$}}
\multiput(1.66,0)(7.30,0){2}{\makebox(0,0){$v$}}
\put(4.317,.32){\makebox(0,0){$u$}}\put(4.983,-.32){\makebox(0,0){$v$}}
\small
\put(1,-2.13){\makebox(0,0){\shortstack{(a) $r=0$\\6 hard attachments\\weight $4$, degree $3$}}}
\put(4.65,-2.13){\makebox(0,0){\shortstack{(b) $r=1$\\4 hard attachments\\weight $3$, degree $2$}}}
\put(8.30,-2.13){\makebox(0,0){\shortstack{(c) $r=2$\\2 hard attachments\\weight $2$, degree $1$}}}
\end{picture}
\caption{Two-$H$ contractions. Solid lines attach to external vertices and bring down external momenta. Dashed lines denote contractions between the two soft vertices.}
\label{fig:two-H-wick}
\end{figure}

We count the weights in Figure~\ref{fig:two-H-wick} at fixed $z$.
\begin{enumerate}[label=(\alph*)]
\item All six fields contract with external vertices, giving six powers of external momenta (degree three). The integrals factorize and each gives $P_2$ by \eqref{eq:soft-P2}, so their product $P_2^2$ is even and has weight four.
\item Contracting $X(u)$ with $X(v)$ leaves four powers of external momenta (degree two). The logarithm $\log|u-v|^2$ and the two simple-pole integrations give weight $1+2=3$.
\item The two remaining external contractions give degree one in $S,T$. The finite part of the integral, regulated at $u=v$, contains $\log^2$ terms of weight two.
\end{enumerate}

This computation motivates the following weights and polynomial degrees:
\beq\label{eq:ws-counting}
\begin{array}{c|c|c|c} \hline
\text{Insertion}&\text{Order}&\text{Weight}&\text{Degree}\\ \hline
 S_R&\lambda^{-1/2}&3&2\\
 S_H&q\lambda^{-1/4}&2&0\\
 S_H^2&q^2\lambda^{-1/2}&4,3,2&3,2,1 \\ \hline
\end{array}
\eeq
For a single $B$-field insertion, the weight-two entry denotes
$(z-\bar z)$ times a weight-two SVMPL, as in~\eqref{eqn-Ahalf}.
Since only the part odd under $z\leftrightarrow\bar z$ survives integration,
the SVMPL is uniquely fixed to be $P_2$ up to normalization.
The remaining entries denote SVMPLs of the indicated weights.

\paragraph{Higher orders.}

The next odd contribution, at order $(\sqrt{\alpha'}/R_{\rm AdS})^3=\lambda^{-3/4}$,
includes terms proportional to $S_H S_R$ and $S_H^3$.
The same counting and integration by parts give the following weights and degrees.
A weight-$w$ entry denotes $(z-\bar z)$ times a weight-$w$ SVMPL.
\beq\label{eq:ws-odd-counting}
\begin{array}{c|c|c|c} \hline
\text{Insertion}&\text{Order}&\text{Weight}&\text{Degree}\\ \hline
 S_H S_R&q\lambda^{-3/4}&5,4,3&2,1,0\\
 S_H^3&q^3\lambda^{-3/4}&6,5,4,3&3,2,1,0 \\ \hline
\end{array}
\eeq
In practice, after imposing the pole constraints, we find that the two highest  weights in each row suffice to reproduce the solution up to integration by parts.

\subsection{Worldsheet ansatz}\label{sec:ws-crossing}

The first curvature correction $\cA^{(1)}$ is crossing symmetric. To make this manifest, we introduce a function $\cB$ and sum over its crossing images:
\beq\label{eq:ws-ansatz}
 \cA^{(1)}(S,T;m_s,m_t)=\cB(S,T;m_s,m_t)+\cB(S,U;m_s,m_u)+\cB(U,T;m_u,m_t)\, ,
\eeq
where $U=-S-T$ and
\beq\label{eq:ws-insertion}
 \cB(S,T;m_s,m_t)=2\sqrt{p_1p_2p_3p_4}\int_{\mathbb C}\rmd^2z\,
 |z|^{-2S-2}|1-z|^{-2T-2}\,\cG(S,T,z;m_s,m_t)\, .
\eeq
For convenience, we have stripped off the overall normalization
$2\sqrt{p_1p_2p_3p_4}$ from the worldsheet insertion $\cG$.
Here $\cB$ is invariant under exchanging $(S,m_s)$ and $(T,m_t)$. We suppress the $\text{SO}(4)$ indices and the dependence on $\Sigma$ and $q$.

\paragraph{Function space.}
Motivated by \eqref{eq:ws-counting}, we expand $\cG$ in SVMPLs of
weight $b$ multiplied by homogeneous polynomials of degree $b-1$ in
$S,T$. The allowed weights are
\beq\label{eq:ws-flux-split}
 b=3\quad\text{at order }q^0\, ,\qquad
 b=2,3,4\quad\text{at order }q^2\, .
\eeq
We write $\cL_W(z)\equiv\cL_W(z,\bar z)$ for the SVMPL associated with a word
$W$ in the alphabet $\{0,1\}$~\cite{Brown:2004ugm}. Its weight is the length of $W$.
We use the conventions of \texttt{PolyLogTools}~\cite{Duhr:2019tlz},
\beq
 \cL_0(z)=\log|z|^2\, ,\qquad \cL_1(z)=\log|1-z|^2\, ,\qquad
 \partial_z\cL_{aW}(z)=\frac{\cL_W(z)}{z-a}\, ,\quad a\in\{0,1\}\, .
\eeq
It is convenient to split the SVMPLs into symmetric and antisymmetric combinations under $z \leftrightarrow 1-z$, which corresponds to $S\leftrightarrow T$:
\beq\label{eq:ws-parity}
 \cL_W^{s,a}(z)=\cL_W(z)+\cL_W(\bar z)
 \ \pm\big[\cL_W(1-z)+\cL_W(1-\bar z)\big]\, .
\eeq
Both are even under complex conjugation, with the upper and lower signs giving the symmetric and antisymmetric parts under $z\to1-z$, respectively.

We collect the basis SVMPLs into row vectors $\bm{\cL}_b=(\bm{\cL}_b^s\mid\bm{\cL}_b^a)$, with the symmetric and antisymmetric parts separated by a vertical bar:
\begin{align}\label{eq:ws-words}
 \bm{\cL}_2&=(\cL_{00}^s,\cL_{01}^s\mid\cL_{00}^a)\, ,\nonumber\\
 \bm{\cL}_3&=(\cL_{000}^s,\cL_{001}^s,\cL_{010}^s,\zeta(3)
 \mid\cL_{000}^a,\cL_{001}^a,\cL_{010}^a)\, ,\\
 \bm{\cL}_4&=(\cL_{0000}^s,\cL_{0001}^s,\cL_{0010}^s,\cL_{0011}^s,
 \cL_{0101}^s,\cL_{0110}^s,\zeta(3)\cL_0^s
\mid\cL_{0000}^a,\cL_{0001}^a,\cL_{0010}^a,\cL_{0110}^a,\zeta(3)\cL_0^a)\, . \nonumber
\end{align}
Similarly, we collect the homogeneous polynomials in $S,T$ by their symmetry under $S\leftrightarrow T$:
\beq
\begin{aligned}
 \bm p_1^{\mathsf T}&=(S+T\mid S-T)\, ,\\
 \bm p_2^{\mathsf T}&=(S^2+T^2,ST\mid S^2-T^2)\, ,\\
 \bm p_3^{\mathsf T}&=(S^3+T^3,ST(S+T)\mid S^3-T^3,ST(S-T))\, .
\end{aligned}
\eeq
Each flavour component of $\cG$ then takes the form\footnote{Each entry of $\bm{\cR}_b$ is a linear combination of the KK structures in \eqref{eqn-KKbasis} with rational coefficients. All transcendental constants are already included in the SVMPL basis. We adopt the same convention for the odd contribution.}
\beq\label{eq:ws-svmpl}
 \cG(S,T,z;m_s,m_t)=\sum_{b=2}^4
 \bm{\cL}_b(z)\,\bm{\cR}_b(m_s,m_t)\,\bm p_{b-1}(S,T)\, .
\eeq
The coefficient matrices $\bm{\cR}_2$, $\bm{\cR}_3$ and $\bm{\cR}_4$
have dimensions $3\times 2$, $7\times 3$ and $12\times 4$, respectively. The supergravity result \eqref{eq:ads-s-sugra-poles} suggests that each entry of $\bm{\cR}_b$ is at most quadratic in the KK charges and at most linear in $m_s,m_t,m_u$ at fixed $\Sigma$. Using $m_s+m_t+m_u=\Sigma-2$, we can write each
entry as a linear combination of
\beq \label{eqn-KKbasis}
 \{\Sigma m_s,\Sigma m_t,\Sigma m_u,\Sigma,m_s,m_t,m_u\}\, .
\eeq
We assume the same KK dependence for the odd contribution at
order $\lambda^{-3/4}$ in \eqref{eq:ws-odd-counting}.

At order $q^2$, integration by parts allows us to express
the weight-two and weight-three integrals in terms of weight-four integrals.
The initial count includes all three weights in Section~\ref{sec:solving-strategy}
and only weight four in Sections~\ref{sec:ws-four-vectors} and~\ref{sec:ws-mixed}.

\paragraph{Crossing.}

We combine the three terms in \eqref{eq:ws-ansatz} into a single integral
with insertion $\cG_{\rm tot}$. To bring the crossed terms to the original Koba--Nielsen measure of \eqref{eq:ws-insertion}, we change variables as $z\to z/(z-1)$ in $\cB(S,U)$ and $z\to1/z$ in  $\cB(U,T)$, giving factors of $|1-z|^2$ and $|z|^2$, respectively~\cite{Alday:2023mvu}.  The suppressed variables $m_s,m_t,m_u$ follow $S,T,U$ under crossing, while the KK charges and flavour indices follow the external operators. Using the SVMPL crossing relations, we can convert all SVMPLs with arguments $1/z$ and $z/(z-1)$ into linear combinations of those with argument $z$.

\paragraph{Four singlets.}

For $\langle\cO_{p_1}\cO_{p_2}\cO_{p_3}\cO_{p_4}\rangle$, there is only one function $\cG$ in $\cB$, and we find
\beq\label{eq:ws-tot-singlet}
 \cG_{\rm tot}(S,T,z)=\cG(S,T,z)
 +|1-z|^2\cG\Big(S,U,\frac{z}{z-1}\Big)+|z|^2\cG(U,T,1/z)\, .
\eeq

\paragraph{Two singlets and two vectors.}

By cyclicity of the four-point function, we may fix the position of one
vector, leaving three possible flavour orderings in \eqref{eq:ws-insertion}:
\beq
\begin{array}{c|c} \hline
 \text{Ordering} & \text{Insertion} \\ \hline
 \cO_{p_1}\cO_{p_2}\cO^I_{p_3}\cO^J_{p_4} & \cG_1^{\rm mix} \\
 \cO^I_{p_3}\cO_{p_2}\cO_{p_1}\cO^J_{p_4} & \cG_2^{\rm mix} \\
 \cO_{p_1}\cO^I_{p_3}\cO_{p_2}\cO^J_{p_4} & \cG_3^{\rm mix} \\ \hline
\end{array}
\eeq
Since the exchange $1\leftrightarrow3$ swaps the first two rows and leaves the third invariant, we can take $\cG_1^{\rm mix}$ and $\cG_3^{\rm mix}$ as independent functions, with
\beq
 \cG_2^{\rm mix}(S,T,z)=\cG_1^{\rm mix}(T,S,1-z)\, ,\qquad
 \cG_3^{\rm mix}(S,T,z)=\cG_3^{\rm mix}(T,S,1-z)\, .
\eeq
Taking the full crossing sum then gives,
\beq\label{eq:ws-tot-mixed}
 \cG_{\rm mix,tot}(S,T,z)=\cG_1^{\rm mix}(S,T,z)+|1-z|^2\cG_1^{\rm mix}\Big(S,U,\frac{z}{z-1}\Big)+|z|^2\cG_3^{\rm mix}(U,T,1/z)\, .
\eeq

\paragraph{Four vectors.}

We follow the strategy similar to that used for the ABJM amplitude~\cite{Chester:2024esn}. We decompose the insertion in \eqref{eq:ws-insertion} as in \eqref{eq:ads-s-flavour},
\beq
 \cG^{IJKL}=\delta^{IJ}\delta^{KL}\cG_s
 +\delta^{IL}\delta^{JK}\cG_t+\delta^{IK}\delta^{JL}\cG_u\, .
\eeq
The exchange $1\leftrightarrow3$ swaps the $s$ and $t$ terms
and leaves the $u$ term invariant. Thus, we can choose
\beq\label{eq:ws-crossing}
 \cG_t(S,T,z)=\cG_s(T,S,1-z)\, ,\qquad
 \cG_u(S,T,z)=\cG_u(T,S,1-z)\, .
\eeq
Hence only two of the three functions, $\cG_s$ and $\cG_u$, are independent. Summing the three terms in
\eqref{eq:ws-ansatz} gives
\beq\label{eq:ws-tot-vectors}
\begin{aligned}
 \cG_{\rm tot}^{IJKL}&=\delta^{IJ}\delta^{KL}\cG_{s,\rm tot}
 +\delta^{IL}\delta^{JK}\cG_{t,\rm tot}+\delta^{IK}\delta^{JL}\cG_{u,\rm tot}\, ,\\
 \cG_{s,\rm tot}(S,T,z)&=\cG_s(S,T,z)+|1-z|^2\cG_s\Big(S,U,\frac{z}{z-1}\Big)
 +|z|^2\cG_u(U,T,1/z)\, ,\\
 \cG_{t,\rm tot}(S,T,z)&=\cG_{s,\rm tot}(T,S,1-z)\, ,\qquad
 \cG_{u,\rm tot}(S,T,z)=|z|^2\cG_{s,\rm tot}(U,T,1/z)\, .
\end{aligned}
\eeq

\paragraph{The odd contribution.}

At order $\lambda^{-1/4}$, we have
\beq\label{eq:ws-epsilon}
 \cG_\epsilon(z)=(z-\bar z)P_2(z,\bar z)\, ,\qquad
 \cG_\epsilon(1-z)=\cG_\epsilon(z)=|z|^2\cG_\epsilon(1/z)\, .
\eeq
Since $P_2$ changes sign under $z\to1-z$ and $z\to1/z$, a single integral is already crossing symmetric.

At order $\lambda^{-3/4}$ we keep the factor $z-\bar z$ and replace $P_2$ by a linear combination of SVMPLs odd under $z\leftrightarrow\bar z$, with the weights and polynomial degrees in \eqref{eq:ws-odd-counting}. We impose the same crossing relations, permuting $S,T,U$ and the external charges as well.

\subsection{$\langle\cO_{p_1}\cO_{p_2}\cO_{p_3}\cO_{p_4}\rangle$}\label{sec:solving-strategy}

At $S=n$, the flat-space residue of \eqref{eq:ads-s-flat} allows only even spins $\ell=0,2,\ldots,2n$, with $\ell=2n$ on the LRT. Matching the $S$-channel poles of the worldsheet ansatz with the block expansion fixes many degrees of freedom. The procedure is almost the same as in previous works, so we briefly recall the steps and emphasize the differences.

\paragraph{Pole matching.}

The $S$-channel poles of the worldsheet integral with insertion \eqref{eq:ws-tot-singlet} arise from the region $z\to0$. Setting $r=|z|^2$, we use the radial integral~\cite{Alday:2023mvu}
\beq
 \int_0^{r_0}\rmd r\,r^{n-S-1}\log^{m} r
 =-\frac{m!}{(S-n)^{m+1}}+\mathcal O(1)\, ,
\eeq
where the cutoff $r_0$ enters only the regular terms.

At order $\cO(\lambda^{-1/4})$ the worldsheet contribution vanishes. The poles in \eqref{eq:ads-s-borel-blocks} must therefore cancel, giving
\beq\label{eq:ws-scalar-quarter}
\langle f_0\tau_1\rangle=-(\ell+1)\langle f_0\rangle\, .
\eeq
Here $\langle\cdots\rangle$ denotes the unnormalized weighted sum over degenerate operators at fixed level, spin, R-charges and flavour representation.
At $q=0$, we impose $\tau_1=-\ell-1$ on each contributing state~\cite{Alday:2023mvu,Chester:2024esn,Chester:2024wnb}. At mixed flux, we do \textit{not} impose this stronger condition, since the $\cO(1)$ term can differ from `$-1$' at the NS--NS point.

At order $\cO(\lambda^{-1/2})$ we match the massive poles at $S=n=1,2,\ldots$ to \eqref{eq:ads-s-borel-blocks} and the $q$-independent supergravity pole at $S=0$ to \eqref{eq:ads-s-sugra-poles}. Motivated by the transcendental weight counting in \cite{Alday:2022uxp}, we assume that $\sqrt{n}\tau_2$ is rational, while $f_2/f_0$ contains a rational term and a transcendental term proportional to $\zeta(3)$. The table shows how many coefficients remain at each step.
\begin{center}
\begin{tabular}{c|cccc} \hline
 & Ansatz & After integration by parts & Massive poles & Supergravity pole\\ \hline
 $\mathcal O(q^0)$ & 75 & 63 & 5 & 0\\
 $\mathcal O(q^2)$ & 264 & 147 & 23 & 18\\ \hline
\end{tabular}
\end{center}

\paragraph{Unmixing.}

At fixed R-charges $\mathbf{j}^\prime,\bar{\mathbf{j}}^\prime$, the $S$-channel LRT contains a single operator of spin $\ell=2n$. Thus \eqref{eq:ws-scalar-quarter} gives $\tau_1=-\ell-1$ for this operator even at mixed flux. Using this value in the first curvature correction fixes nine of the 18 remaining coefficients at order $q^2$.

Several states can mix on the first subleading trajectory, $\ell=2n-2$. For the R-symmetry singlet $(\mathbf{j}^\prime,\bar{\mathbf{j}}^\prime)=(0,0)$, the flat-space residues give
\beq\label{eq:ws-scalar-gram}
 \langle f_0^{1122}\rangle=2n\langle f_0^{1111}\rangle\, ,
 \qquad
 \langle f_0^{2222}\rangle=6n^2\langle f_0^{1111}\rangle\, ,
\eeq
where the superscripts denote the external charges. Here we extract the R-symmetry singlet contribution using~\eqref{eq:ads-s-r-projection}.

Equation~\eqref{eq:ws-scalar-gram} implies the non-trivial relation
$C_{22I}^{(0)}=n C_{11I}^{(0)}$ between the leading OPE coefficients of each exchanged operator $I$.
For $aabb$, all normalization factors in~\eqref{eq:prefactor-ope-coeff} except
$\Gamma(\Sigma)=\Gamma(a+b)$ can be absorbed into the definitions of $C_{aaI}$ and $C_{bbI}$. Thus
\beq
 \frac{\langle f_0^{aabb}\rangle}{\Gamma(a+b)}
 =\sum_I C_{aaI}^{(0)}C_{bbI}^{(0)}\, ,
 \qquad C_{aaI}=C_{aaI}^{(0)}+\lambda^{-1/4}C_{aaI}^{(1)}+\lambda^{-1/2}C_{aaI}^{(2)}+\cdots\, ,
\eeq
where $I$ labels the singlet operators degenerate at leading order for fixed $n,\ell$, and $C_{aaI}$ is the rescaled OPE coefficient of $I$ in $\cO_a\times\cO_a$. Substituting~\eqref{eq:ws-scalar-gram} gives
\beq
 \sum_I\left(C_{22I}^{(0)}-n C_{11I}^{(0)}\right)^2
 =\frac{\langle f_0^{2222}\rangle}{6}
 -n\langle f_0^{1122}\rangle
 +n^2\langle f_0^{1111}\rangle=0\, .
\eeq
The three correlators thus have the same relative OPE weights, giving
\beq
 \left.\frac{\langle f_0\tau_1^2\rangle}{\langle f_0\rangle}\right|_{1111}
 =\left.\frac{\langle f_0\tau_1^2\rangle}{\langle f_0\rangle}\right|_{1122}
 =\left.\frac{\langle f_0\tau_1^2\rangle}{\langle f_0\rangle}\right|_{2222}\, .
\eeq
Imposing these equalities on the cubic poles at $n=1,2,3$ fixes six of the remaining nine coefficients.

\paragraph{SFT and NS--NS input.}

We are left with three parameters $v_0,v_1,v_2$, each proportional to $q^2$. All three already appear on the $S$-channel LRT of $1111$. For $\ell=2n$ we find
\beq
\begin{aligned}
 \tau_2&=\frac{2+3\ell^2(1-v_1)-2\ell(1-v_2)}{4\sqrt{2\ell}}\, ,\\
 \frac{f_2}{f_0}&=\frac{21}{16\ell}-\frac56+\frac54 v_2
 +\ell\left(\frac{17}{8}-\frac{4}{21}v_0-\frac{171}{56}v_1+\frac12 v_2\right)\\
 &\quad+\ell^2\left(-\frac7{24}+\frac{1}{42}v_0+\frac{45}{56}v_1\right)
 +\frac{\ell^2}{2}(1-v_0)\zeta(3)\, .
\end{aligned}
\eeq
Matching the $\ell^{3/2}$ and $\ell^{1/2}$ terms in $\tau_2$ to the SFT result~\cite{Alday:2026jkn} fixes $v_1=v_2=q^2$. We use only the $\zeta(3)$ term of $f_2/f_0$ in \eqref{eq:f-results-i} at $p=1$ to fix $v_0(1)=3$, hence $v_0=3q^2$. It is a highly non-trivial check that all other terms in $f_2/f_0$ then agree at $q=1$ for every spin.

The insertion in \eqref{eq:ws-tot-singlet} is
\beq\label{eq:ws-scalar-seed}
\begin{aligned}
 \cG={}&\frac1{192}\Big[S^2 F(z;m_t)+ST\,H(z;m_s,m_t)+T^2 F(1-z;m_s)\Big]\\
 &+\frac{q^2(S+T)}{16}\Big[
 3\hat\sigma_2\cL_{0010}^s+ST\cL_{0011}^s-\hat\sigma_2\cL_{0101}^s
 -(2\hat\sigma_2+ST)\cL_{0110}^s\Big]\\
 &+\frac{3q^2}{16}\hat\sigma_2(S-T)\big(\cL_{0010}^a-\cL_{0110}^a\big)\, ,
\end{aligned}
\eeq
where $\hat\sigma_2=S^2+T^2+U^2$ and
\begin{align}
 F(z;m_t)={}&3\big[(\Sigma-1)(\Sigma-2-2m_t)+3\big](\cL_{000}^s+\cL_{000}^a)\nonumber\\
 &-12(\Sigma-1)m_t(\cL_{001}^s-\cL_{001}^a)\nonumber\\
 &+12\big[(\Sigma-1)m_t-2\big](\cL_{010}^s-8\zeta(3))\nonumber\\
 &+4(2\Sigma+1)(2\cL_{001}^a+\cL_{010}^a)\, ,\label{eq:ws-scalar-F}\\
 H(z;m_s,m_t)={}&\big[18(\Sigma-1)(m_s+m_t)-8\Sigma^2+40\Sigma+4\big]\cL_{000}^s\nonumber\\
 &-4(\Sigma^2+\Sigma+7)\cL_{001}^s-2(\Sigma^2+\Sigma+19)\cL_{010}^s\nonumber\\
 &+6(\Sigma-1)(m_s-m_t)(3\cL_{000}^a-4\cL_{001}^a-2\cL_{010}^a)\, .
 \label{eq:ws-scalar-rr}
\end{align}

\subsection{$\langle\cO_{p_1}^I\cO_{p_2}^J\cO_{p_3}^K\cO_{p_4}^L\rangle$}\label{sec:ws-four-vectors}

At $S=n$, the residue of the four-vector amplitude contains the following spins in each $\text{SO}(4)$ irrep.
\begin{center}
\begin{tabular}{c|c|c} \hline
 $\text{SO}(4)$ irrep & Spins $\ell$ & Spin on the LRT \\ \hline
 $(\mathbf1,\mathbf1)$ & $0,2,\ldots,2n$ & $2n$ \\
 $(\mathbf3,\mathbf1)$ & $1,3,\ldots,2n-1$ & $2n-1$ \\
 $(\mathbf1,\mathbf3)$ & $1,3,\ldots,2n-1$ & $2n-1$ \\
 $(\mathbf3,\mathbf3)$ & $0,2,\ldots,2n-2$ & $2n-2$ \\ \hline
\end{tabular}
\end{center}
At fixed level and R-charges, the flat-space
spectrum contains a single operator on each of the four $S$-channel LRTs
(see Section~\ref{sec:lrt-states}). The spin $\ell=2n-2$ is leading in
$(\mathbf3,\mathbf3)$ and first subleading in $(\mathbf1,\mathbf1)$, where
operators can mix.

In the antisymmetric channel, the Kronecker deltas in \eqref{eq:ads-s-flavour}
determine the sum of the $(\mathbf3,\mathbf1)$ and $(\mathbf1,\mathbf3)$
contributions, while $\epsilon^{IJKL}$ determines their difference.
The sum first receives a curvature correction at order $\lambda^{-1/2}$,
whereas the difference starts at order $q\lambda^{-1/4}$.

\paragraph{Order $\lambda^{-1/4}$.}

The single $B$-field insertion \eqref{eq:ws-epsilon} is fixed up to an overall constant $c_\epsilon$. With the normalization of \eqref{eq:ws-insertion}, we write
\beq\label{eq:ws-odd-result}
 \cA_\epsilon^{(1/2)}
 =2\sqrt{p_1p_2p_3p_4}\,c_\epsilon q\int_{\mathbb C}\rmd^2z\,
 \frac{(z-\bar z)P_2(z,\bar z)}{|z|^{2S+2}|1-z|^{2T+2}}\, .
\eeq
Matching the poles at $S=n$ to \eqref{eq:ads-s-borel-blocks} and \eqref{eq:ads-s-leading-block} gives,
for $1111$ at $\ell=2n-1$,
\beq\label{eq:ws-vector-quarter}
\begin{aligned}
 \tau_1^{(3,1)}&=-\ell-1+8c_\epsilon q\, , &
 \frac{f_1^{(3,1)}}{f_0^{(3,1)}}&=\frac{-4\ell-5+64c_\epsilon q}{2\sqrt{2(\ell+1)}}\, ,\\
 \tau_1^{(1,3)}&=-\ell-1-8c_\epsilon q\, , &
 \frac{f_1^{(1,3)}}{f_0^{(1,3)}}&=\frac{-4\ell-5-64c_\epsilon q}{2\sqrt{2(\ell+1)}}\, .
\end{aligned}
\eeq
For $1p1p$ the shifts $\pm 8c_\epsilon q$ in $\tau_1$ are independent of $p$. We leave $c_\epsilon$ unfixed at this stage.

\paragraph{Order $\lambda^{-1/2}$.}

The $\epsilon^{IJKL}$ term in \eqref{eq:ads-s-flavour}
does not contribute at this order. For the three Kronecker-delta structures
we use the SVMPL ansatz \eqref{eq:ws-svmpl} and match the massive and
supergravity poles for general KK charges as in Section~\ref{sec:solving-strategy}.
\begin{center}
\begin{tabular}{l|cc} \hline
 Coefficients remaining & $\mathcal O(q^0)$ & $\mathcal O(q^2)$\\ \hline
 Crossing-symmetric ansatz \eqref{eq:ws-tot-vectors} & 222 & 504\\
 After integration by parts & 187 & 439\\
 Massive poles & 26 & 32\\
 Supergravity pole & 21 & 27\\ \hline
 All states at $q=0$ and all four LRTs at mixed flux & 3 & 7\\
 Equal $\tau_2^{(3,3)}$ in $1111$, $1122$ and $2222$ & 1 & 3\\ \hline
\end{tabular}
\end{center}

\paragraph{Unmixing.}

At $q=0$ we impose $\tau_1=-\ell-1$ on every operator.
At mixed flux we fix $\tau_1$ separately on each of the four $S$-channel LRTs. In $(\mathbf1,\mathbf1)$ and $(\mathbf3,\mathbf3)$ the single $H$ insertion vanishes, so $\tau_1=-\ell-1$. In $(\mathbf3,\mathbf1)$ and $(\mathbf1,\mathbf3)$
we impose the shifts in $\tau_1$ from \eqref{eq:ws-vector-quarter} for every $p$ in $1p1p$. The last two rows of the table count $c_\epsilon^2$ once in the $q^2$ column.

For $\mathbf{j}^\prime=\bar{\mathbf{j}}^\prime=0$, both $\cO_1^I\times\cO_1^J$ and $\cO_2^I\times\cO_2^J$ contain the same $(\mathbf3,\mathbf3)$ LRT operator. Although its three-point functions with the two external operators can differ, the twist $\tau_2$ is a property of the exchanged operator and is common to all three correlators. Extracting $\tau_2$ independently from each $S$ channel, we therefore require
\beq
 \left.\tau_2^{(3,3)}\right|_{1111}
 =\left.\tau_2^{(3,3)}\right|_{1122}
 =\left.\tau_2^{(3,3)}\right|_{2222}\, .
\eeq
At $n=1,2$ these equalities fix two coefficients at order $q^0$ and
four at order $q^2$.

\paragraph{LRT data.}

For the $S$ channel of $1111$, the four remaining parameters
$u_0,u_1,u_2$ and $c_\epsilon$ give
\beq\label{eq:ws-vector-input}
\begin{aligned}
 \tau_2^{(3,3)}={}&\frac1{\sqrt{n}}\bigg[
 u_0+q^2u_2+\frac{3n(n-1)}2(1-q^2u_1)
 +2(n-1)q^2(64c_\epsilon^2-u_1)\bigg]\, ,\\
 \tau_2^{(3,1)}=\tau_2^{(1,3)}={}&\frac1{\sqrt{n}}\bigg[
 \frac12-u_0-q^2u_2+\frac{6n^2-4n+1}{4}(1-q^2u_1)\\
 &\qquad+\frac{3(2n+1)}4q^2(64c_\epsilon^2-u_1)\bigg]\, ,\\
 \tau_2^{(1,1)}={}&\frac1{\sqrt{n}}\bigg[
 \frac14+\frac{n(3n-1)}2(1-q^2u_1)
 +n q^2(64c_\epsilon^2-u_1)\bigg]\, .
\end{aligned}
\eeq
The spins are $2n-2$, $2n-1$ and $2n$, respectively.

\paragraph{NS--NS and SFT input.}

Matching \eqref{eq:ws-vector-quarter} to the NS--NS result in \eqref{eq:GLRT-delta-ell} fixes $c_\epsilon=-1/8$.  At $q=1$, this value reproduces the difference in $f_1/f_0$ between (\ref{eq:f-results-iii-31}a) and (\ref{eq:f-results-iii-13}a) for every $p$. For $(\mathbf3,\mathbf3)$, we match \eqref{eq:ws-vector-input} to the NS--NS dimensions at spins zero and two and to the SFT correction to the scalar in \eqref{eq:sft-3,3} at $\ell=0$ (or equivalently, $n=1$) and $p=1$. This fixes
\beq
 u_0=\frac14\, ,\qquad u_1=1\, ,\qquad u_2=0\, .
\eeq
At $p=1$ we recover the $\mu^2/\sqrt{k}$ terms in
\eqref{eq:sft-3,1}--\eqref{eq:sft-3,3} for every spin. At $p=q=1$ we also recover
$f_1/f_0$ and $f_2/f_0$ in \eqref{eq:f-results-iii-31}--\eqref{eq:f-results-iii-33}.
On the $(\mathbf1,\mathbf1)$ LRT both $\tau_2$ and $f_2/f_0$ agree
with Section~\ref{sec:solving-strategy} for all spins and general KK charges.

\paragraph{The worldsheet insertion.}
In the notation of \eqref{eq:ws-svmpl}, the functions in
\eqref{eq:ws-tot-vectors} are
\beq\label{eq:ws-vector-result}
 \cG_i=\frac1{192}\bm{\cL}_3\bm M_i\bm p_2
 +\frac{q^2}{16}\bm{\cL}_4\bm N_i\bm p_3\, ,\qquad i=s,u\, .
\eeq
With $b_i=(\Sigma-1)(\Sigma-2-3m_i)$ for $i=s,t,u$, we find
\beq\label{eq:ws-vector-rr}
\begin{aligned}
 \bm M_s&=\left(\begin{array}{cc|c}
 11-2\Sigma & 4b_t+12 & 2(b_s-\Sigma-2)\\
 4(b_u+2\Sigma-2) & -4b_u-12 & 4(b_s-b_t-2\Sigma-4)\\
 -2(b_u+3\Sigma+6) & -4b_t-30 & 2(b_t-3b_s+5\Sigma+10)\\
 128(b_u+\Sigma+2) & -32b_u & 0\\ \hline
 2(b_s-\Sigma-2) & -4b_t & 11-2\Sigma\\
 4(b_t-b_s) & 4b_u & -4b_u\\
 2(b_u-\Sigma-2) & 4b_u & 2(b_u+3\Sigma)
 \end{array}\right)\, ,\\
 \bm M_u&=\left(\begin{array}{cc|c}
 -9 & 12-4b_u & 2(b_s-b_t)\\
 4b_u & 4b_u-12 & 4(b_s-b_t)\\
 16-2b_u-4\Sigma & 18 & 6(b_t-b_s)\\
 64(2b_u-2\Sigma-7) & 32(b_u-12) & 0\\ \hline
 2(b_s-b_t) & 4(b_s-b_t) & -9\\
 4(b_t-b_s) & 12(b_t-b_s) & 24-4b_u\\
 2(b_t-b_s) & 4(b_t-b_s) & 2b_u-4\Sigma+4
 \end{array}\right)\, .
\end{aligned}
\eeq
The weight-four matrices are
\beq\label{eq:ws-vector-flux}
 \bm N_s=\left(\begin{array}{rr|rr}
 3 & 3 & -3 & -3\\
 0 & -6 & 0 & -2\\
 6 & 12 & 0 & 2\\
 -2 & -3 & -2 & -4\\
 -1 & -2 & 1 & 2\\
 -3 & -7 & 1 & 2\\
 0 & 2 & 0 & 2\\ \hline
 -3 & -3 & 3 & 3\\
 0 & 6 & 0 & 2\\
 0 & 0 & 6 & -2\\
 0 & 0 & -6 & 0\\
 0 & 0 & 0 & 0
 \end{array}\right)\, ,\qquad
 \bm N_u=\left(\begin{array}{rr|rr}
 0 & 6 & 0 & 0\\
 0 & -12 & 0 & 0\\
 6 & 0 & 0 & 0\\
 -4 & 3 & 0 & 0\\
 0 & 0 & 0 & 0\\
 -2 & 3 & 0 & 0\\
 12 & -10 & 0 & 0\\ \hline
 0 & 0 & 0 & 6\\
 0 & 0 & 0 & 4\\
 0 & 0 & 6 & -16\\
 0 & 0 & -6 & 10\\
 0 & 0 & 12 & -6
 \end{array}\right)\, .
\eeq

\paragraph{Order $\lambda^{-3/4}$.}

Matching the $1p1p$ and $11pp$ amplitudes to the block expansion~\eqref{eq:ads-s-borel-blocks} fixes all coefficients of the $\epsilon^{IJKL}$ ansatz~\eqref{eq:ws-odd-counting} up to integration by parts, without further NS--NS or SFT input.

\subsection{$\langle\cO_{p_1}\cO_{p_2}\cO_{p_3}^I\cO_{p_4}^J\rangle$}\label{sec:ws-mixed}

The correlator has only one tensor structure $\delta^{IJ}$, so we suppress it in this section. The $S$-channel residue of \eqref{eq:ads-s-flat} contains only even spins $\ell=0,2,\ldots,2n$ singlet $(\mathbf1,\mathbf1)$. At fixed level and R-charges the singlet LRT contains a unique operator of spin $2n$.

In $T$ and $U$, the $(\mathbf2,\mathbf2)$ vector admits even and odd
spins $\ell=0,1,\ldots,2n-1$. The vector LRT
has spin $2n-1$. At $\mathbf{j}^\prime=\bar{\mathbf{j}}^\prime=0$ it contains a single operator.
For $\mathbf{j}^\prime=\bar{\mathbf{j}}^\prime=(p-1)/2$ with $p>1$, it contains two operators where at $q=1$, they are labelled by
$\varepsilon_0=\pm$ in \eqref{eq:glrt-state-vector} and
\eqref{eq:p-jprime-vector-iv}. Their twists first differ in $\tau_2$.

\paragraph{Pole matching and unmixing.}
The single $H$ insertion vanishes.
At order $\lambda^{-1/2}$ we match the massive poles of the worldsheet
integral with insertion \eqref{eq:ws-tot-mixed} to \eqref{eq:ads-s-borel-blocks}
for general KK charges. Only the $S$ channel has a supergravity pole
\eqref{eq:ads-s-sugra-poles}.

\begin{center}
\begin{tabular}{l|cc} \hline
 Coefficients remaining & $\mathcal O(q^0)$ & $\mathcal O(q^2)$\\ \hline
 Crossing-symmetric ansatz & 222 & 504\\
 After integration by parts & 187 & 439\\
  Massive poles & 32 & 37\\
 Supergravity pole & 27 & 32\\ \hline
 All states at $q=0$ and both LRTs at mixed flux & 7 & 17\\
 Equal second moments as in Section~\ref{sec:solving-strategy} & 7 & 9\\
 Relation between $1p$ and $p1$ couplings in the $T$ channel of $1p1p$ & 3 & 5\\
 Equal $\tau_2^{(2,2)}$ in the $U$ channel of $1p1p$ and $1111$ at $\ell=1$ & 1 & 3\\ \hline
\end{tabular}
\end{center}
At $q=0$ we impose $\tau_1=-\ell-1$ on every
contributing operator. At mixed flux we impose this condition on the
singlet and vector LRTs. For each exchanged operator, let $C_{ab}$ denote its rescaled coupling to $\cO_a\times\cO_b^I$.
\beq
\begin{array}{c|c|ccc}\hline
\text{Channel} & \mathbf{j}^\prime=\bar{\mathbf{j}}^\prime & \multicolumn{3}{c}{\text{Correlator}\ \mapsto\ \text{OPE coefficients}}\\ \hline
U & 0 & 1111\mapsto C_{11}^2 & 1p1p\mapsto C_{11}C_{pp} & pppp\mapsto C_{pp}^2\\
T & (p-1)/2 & 11pp\mapsto C_{1p}^2 & 1p1p\mapsto C_{1p}C_{p1} & pp11\mapsto C_{p1}^2\\ \hline
\end{array}
\eeq
As in Section~\ref{sec:solving-strategy}, the flat-space residues give proportional
leading couplings in each row.
Thus $\langle f_0\tau_1^2\rangle/\langle f_0\rangle$ agrees across each row.
The sign $(-1)^\ell$ from reversing a pair cancels.

In the $T$ channel, expanding $C_{1p}C_{p1}$ for each operator with $f_0\ne0$ gives
\beq
 \left.\frac{f_1}{f_0}\right|_{1p1p}
 =\frac{C_{1p}^{(1)}}{C_{1p}^{(0)}}+\frac{C_{p1}^{(1)}}{C_{p1}^{(0)}}
 =\frac12\left(\left.\frac{f_1}{f_0}\right|_{11pp}
 +\left.\frac{f_1}{f_0}\right|_{pp11}\right)\, .
\eeq
The relative $f_0$ weights agree, so the same relation holds for
$\langle f_0\tau_2+f_1(\tau_1+\ell+1)\rangle/\langle f_0\rangle$.
This leaves three coefficients at $q^0$ and five at $q^2$. Four already appear in $1111$.

\paragraph{The $U$-channel vector LRT.}
The $U$ channel of
$\langle\cO_1\cO_p\cO_1^I\cO_p^J\rangle$ pairs $\cO_1\times\cO_1^I$
with $\cO_p\times\cO_p^J$. The first pair selects
$\mathbf{j}^\prime=\bar{\mathbf{j}}^\prime=0$, so the same operator on the vector LRT is exchanged for
every $p$. In particular, at $n=1$ and $\ell=1$ we require
\beq\label{eq:ws-mixed-vector-kk}
 \left.\tau_2^{(2,2)}\right|_{U,\,1p1p}
 =\left.\tau_2^{(2,2)}\right|_{U,\,1111}\, .
\eeq
For $1p1p$ we have $m_u=\Sigma-2=p-1$ and $m_s=m_t=0$.
At fixed $1111$ data the difference between the two sides of
\eqref{eq:ws-mixed-vector-kk} is a linear combination of $p-1$ and $(p-1)^2$
at each of orders $q^0$ and $q^2$. Requiring all four independent
coefficients to vanish fixes the KK dependence.

\paragraph{LRT data.}
For $1111$, the four $q$-independent coefficients $w_0,w_1,w_2,w_3$ give
\beq\label{eq:ws-mixed-data}
\begin{aligned}
 \tau_2^{(2,2)}&=\frac{1}{\sqrt{n}}\bigg[
 w_0+q^2w_3+(n-1)\bigg(\frac{3n+1}{2}(1-q^2w_1)
 +\frac34 q^2w_2\bigg)\bigg]\, ,\\
 \tau_2^{(1,1)}&=\frac{1}{\sqrt{n}}\bigg[
 \frac14+\frac{n(3n-1)}{2}(1-q^2w_1)+\frac{n}{2}q^2w_2\bigg]\, .
\end{aligned}
\eeq

\paragraph{NS--NS and SFT input.}

We fix all four parameters using the $(\mathbf2,\mathbf2)$ vector LRT alone. At $p=1$ only $\varepsilon_0=-$ contributes. Matching \eqref{eq:ws-mixed-data} to the NS--NS dimensions \eqref{eq:vector-lrt-delta-ell} at spins $1,3,5$ and to the spin-one SFT correction \eqref{eq:sft-vector-plus-minus} gives
\beq
 w_0=w_3=\frac12\, ,\qquad w_1=1\, ,\qquad w_2=0\, .
\eeq
As a check, the singlet $\tau_2$ and $f_2/f_0$ agree with Section~\ref{sec:solving-strategy}. At $q=1$ the vector ratios $f_1/f_0$
and $f_2/f_0$ agree with \eqref{eq:f-results-iv} at $p=1$.
For $p>1$ we recover the $f_0$-weighted means of $\tau_2$ and $f_2/f_0$
for $\cO_1\times\cO_p^I$ (Section~\ref{sec:ws-mixed-vector}).

For the singlet scalar at $n=1$ and $\ell=\mathbf{j}^\prime=\bar{\mathbf{j}}^\prime=0$ we predict
\beq\label{eq:ws-mixed-scalar}
 \left.\frac{\langle f_0\tau_2+f_1(\tau_1+1)\rangle}
 {\langle f_0\rangle}\right|_{11pp}
 =\frac94+4(p-1)q^2\, .
\eeq
The shift from $1111$ agrees with the four-vector singlet result.

\paragraph{The worldsheet insertion.}
In terms of $\cG_s$ and $\cG_u$ in \eqref{eq:ws-vector-result}, we find
\begin{gather}
 D=\cL_{0011}^s-5\cL_{0101}^s+4\cL_{0110}^s-20\zeta(3)\cL_0^s\, ,\\
\begin{aligned}
 \cG_1^{\rm mix}&=\cG_s
 +\frac{S^2(\cL_{010}^s+\cL_{010}^a)-T^2(\cL_{000}^s-\cL_{000}^a)}{32}
 +\frac{q^2 S^2T}{16}D\, ,\\
 \cG_3^{\rm mix}&=\cG_u
 +\frac{(S^2+T^2)(\cL_{000}^s-\cL_{010}^s)
    +(S^2-T^2)(\cL_{000}^a-\cL_{010}^a)}{32}
 -\frac{q^2 ST(S+T)}{16}D\, .
\end{aligned}\label{eq:ws-mixed-result}
\end{gather}

\section{CFT data}\label{sec:ope-vs}

We now collect the OPE data on the leading Regge trajectories through
$f_3$ and $\tau_3$, using the conventions of \eqref{eq:prefactor-ope-coeff}
and \eqref{eq:ads-s-cft-expansion}. When several operators contribute, we specify the weighted sums of their CFT data determined by the worldsheet bootstrap.

\subsection{\texorpdfstring{$\langle\cO_{p_1}\cO_{p_2}\cO_{p_3}\cO_{p_4}\rangle$}{Four singlets}}\label{sec:ws-singlet-ope}

At fixed R-charges, the $S$-channel LRT contains a unique operator of
spin $\ell=2n$ at each level $n=1,2,\ldots$. For both $pp11$ and $p1p1$ we find
\beq\label{eq:vs-leading-weights}
 \tau_1=-\ell-1\, ,\qquad \tau_3=0\, ,\qquad
 f_0=\frac{2p\,\ell^{\,\ell+p+3/2}}
 {2^{3\ell+p+5/2}[(\ell/2)!]^2(p-1)!}\, .
\eeq

\paragraph{\texorpdfstring{\boldmath$pp11$.}{pp11.}}
The exchanged operator has $\mathbf{j}^\prime=\bar{\mathbf{j}}^\prime=0$.
\begin{align}
 \tau_2&=\frac{(1-q^2)(3\ell^2-2\ell)+2}{4\sqrt{2\ell}}\, ,
 \qquad \frac{f_1}{f_0}=-\frac{4\ell+5}{2\sqrt{2\ell}}\, ,\nonumber\\
 \frac{f_2}{f_0}
 &=-\frac{7(1-3q^2)}{24}\ell^2+\frac{2p+15-(6p+19)q^2}{8}\ell
 -\frac{12p^2+6p-8-3(2p+3)q^2}{12}\nonumber\\
 &\quad+\frac{63+32p-32p^3}{48\ell}
 +\zeta(3)\,\frac{1-3q^2}{2}\ell^2\, ,
 \label{eq:vs-direct-ratio}\\
 \frac{f_3}{f_0}
 &=\sqrt{\frac{2}{\ell}}\Bigg[
 \frac{7(1-3q^2)}{24}\ell^3
 -\frac{24p+61-3(24p+29)q^2}{96}\ell^2\nonumber\\
 &\qquad+\frac{48p^2+9p-44+3(7p+32)q^2}{48}\ell
 +\frac{16p^3+30p^2-p+10-15(p+1)q^2}{24}\nonumber\\
 &\qquad+\frac{160p^3-160p-33}{192\ell}
 -\zeta(3)(1-3q^2)\bigg(\frac{\ell^3}{2}+\frac{5\ell^2}{8}\bigg)\Bigg]\, .\nonumber
\end{align}

\paragraph{\texorpdfstring{\boldmath$p1p1$.}{p1p1.}}
The exchanged operator has $\mathbf{j}^\prime=\bar{\mathbf{j}}^\prime=(p-1)/2$.
\begin{align}
 \tau_2&=\frac{(1-q^2)(3\ell^2-2\ell)+2p^2}{4\sqrt{2\ell}}\, ,
 \qquad \frac{f_1}{f_0}=\frac{-4\ell+2(p-1)^2-5}{2\sqrt{2\ell}}\, ,
 \label{eq:vs-first-ratio}\\
 \frac{f_2}{f_0}
 &=-\frac{7(1-3q^2)}{24}\ell^2+\frac{2p+15-(6p+19)q^2}{8}\ell
 -\frac{18p^2-18p+10-3(2p+3)q^2}{12}\nonumber\\
 &\quad+\frac{12p^4-32p^3+24p^2+56p+3}{48\ell}
 +\zeta(3)\,\frac{1-3q^2}{2}\ell^2\, ,
 \label{eq:vs-singlet-ratio}\\
 \frac{f_3}{f_0}
 &=\sqrt{\frac{2}{\ell}}\Bigg[
 \frac{7(1-3q^2)}{24}\ell^3
 -\frac{14p^2-4p+75-3(14p^2-4p+43)q^2}{96}\ell^2\nonumber\\
 &\qquad+\frac{6p^3+60p^2-81p+28-3(6p^3+4p^2-33p-16)q^2}{48}\ell\nonumber\\
 &\qquad+\frac{-12p^4+22p^3-10p^2+31p+24+3(p+1)(2p^2-4p-3)q^2}{24}\nonumber\\
 &\qquad+\frac{8p^6-16p^5+4p^4-32p^3-42p^2+36p+9}{192\ell}\nonumber\\
 &\qquad-\zeta(3)(1-3q^2)\bigg(\frac{\ell^3}{2}
 +\frac{5-2(p-1)^2}{8}\ell^2\bigg)\Bigg]\, .\nonumber
\end{align}

\paragraph{NS--NS and SFT comparison.}

At the NS--NS point, the tensor multiplet operators are linear
combinations of $\mathcal W_p$ and $\mathcal X_p$~\cite{Taylor:2007hs},
\beq
 \cO_1=\mathcal W_1\, ,\qquad
 \cO_p=\frac{\sqrt{p+1}\,\mathcal W_p-\sqrt{p-1}\,\mathcal X_p}{\sqrt{2p}}\, ,
 \qquad p>1\, .
\eeq
For $p1p1$, we combine the normalized three-point functions in
\eqref{eq:3pt-to-calculate} and \eqref{eq:3pt-to-calculate-ii} with these
coefficients before squaring. Using \eqref{eq:ope-squared-ns} and
\eqref{eq:ope-squared-formula-rel}, we recover $f_0$ in
\eqref{eq:vs-leading-weights} exactly. The ratios $f_i/f_0$ for $i=1,2,3$
agree with \eqref{eq:f-results-i} and, for $p>1$, \eqref{eq:f-results-ii}.
For both orderings, the dimensions $\Delta=\tau+\ell$ agree
with \eqref{eq:delta-ell}--\eqref{eq:j-def} at $q=1$. 
The results for $\tau_2$ in $pp11$ and $p1p1$ agree with the SFT result in~\cite{Alday:2026jkn} for $J=1$ and $J=p$, respectively.

\subsection{\texorpdfstring{$\langle\cO_{p_1}\cO_{p_2}\cO_{p_3}^I\cO_{p_4}^J\rangle$}{Two singlets and two vectors}}\label{sec:ws-vector-ope}

\subsubsection{Singlet exchange \texorpdfstring{$(\mathbf1,\mathbf1)$}{(1,1)}}\label{sec:ws-mixed-singlet}

We suppress $\delta^{IJ}$. The $11pp$ and $1p1p$ orderings reproduce
the $pp11$ and $p1p1$ data of Section~\ref{sec:ws-singlet-ope},
respectively. For $\ell=2,4,\ldots$ we find
\beq
 \tau_1=-\ell-1\, ,\qquad \tau_3=0\, ,\qquad
 f_0=\frac{2p\,\ell^{\,\ell+p+3/2}}
 {2^{3\ell+p+5/2}[(\ell/2)!]^2(p-1)!}\, .
\eeq

\paragraph{\texorpdfstring{\boldmath$11pp$.}{11pp.}}
For $\langle\cO_1\cO_1\cO_p^I\cO_p^J\rangle$ the exchanged operator has
$\mathbf{j}^\prime=\bar{\mathbf{j}}^\prime=0$. We find
\begin{align}
 \tau_2&=\frac{(1-q^2)(3\ell^2-2\ell)+2}{4\sqrt{2\ell}}\, ,
 \qquad \frac{f_1}{f_0}=-\frac{4\ell+5}{2\sqrt{2\ell}}\, ,\nonumber\\
 \frac{f_2}{f_0}
 &=-\frac{7(1-3q^2)}{24}\ell^2+\frac{2p+15-(6p+19)q^2}{8}\ell
 -\frac{12p^2+6p-8-3(2p+3)q^2}{12}\nonumber\\
 &\quad+\frac{63+32p-32p^3}{48\ell}
 +\zeta(3)\,\frac{1-3q^2}{2}\ell^2\, ,\nonumber\\
 \frac{f_3}{f_0}
 &=\sqrt{\frac{2}{\ell}}\Bigg[
 \frac{7(1-3q^2)}{24}\ell^3
 -\frac{24p+61-3(24p+29)q^2}{96}\ell^2\nonumber\\
 &\quad+\frac{48p^2+9p-44+3(7p+32)q^2}{48}\ell
 +\frac{16p^3+30p^2-p+10-15(p+1)q^2}{24}\nonumber\\
 &\quad+\frac{160p^3-160p-33}{192\ell}
 -\zeta(3)(1-3q^2)\bigg(\frac{\ell^3}{2}+\frac{5\ell^2}{8}\bigg)\Bigg]\, .
 \label{eq:vs-mixed-singlet-11pp}
\end{align}

\paragraph{\texorpdfstring{\boldmath$1p1p$.}{1p1p.}}
For $\langle\cO_1\cO_p\cO_1^I\cO_p^J\rangle$ we have
$\mathbf{j}^\prime=\bar{\mathbf{j}}^\prime=(p-1)/2$ and
\begin{align}
 \tau_2&=\frac{(1-q^2)(3\ell^2-2\ell)+2p^2}{4\sqrt{2\ell}}\, ,
 \qquad \frac{f_1}{f_0}=\frac{-4\ell+2(p-1)^2-5}{2\sqrt{2\ell}}\, ,
 \nonumber\\
 \frac{f_2}{f_0}
 &=-\frac{7(1-3q^2)}{24}\ell^2+\frac{2p+15-(6p+19)q^2}{8}\ell
 -\frac{18p^2-18p+10-3(2p+3)q^2}{12}\nonumber\\
 &\quad+\frac{12p^4-32p^3+24p^2+56p+3}{48\ell}
 +\zeta(3)\,\frac{1-3q^2}{2}\ell^2\, ,\nonumber\\
 \frac{f_3}{f_0}
 &=\sqrt{\frac{2}{\ell}}\Bigg[
 \frac{7(1-3q^2)}{24}\ell^3
 -\frac{14p^2-4p+75-3(14p^2-4p+43)q^2}{96}\ell^2\nonumber\\
 &\quad+\frac{6p^3+60p^2-81p+28-3(6p^3+4p^2-33p-16)q^2}{48}\ell\nonumber\\
 &\quad+\frac{-12p^4+22p^3-10p^2+31p+24+3(p+1)(2p^2-4p-3)q^2}{24}\nonumber\\
 &\quad+\frac{8p^6-16p^5+4p^4-32p^3-42p^2+36p+9}{192\ell}\nonumber\\
 &\quad-\zeta(3)(1-3q^2)\bigg(\frac{\ell^3}{2}
 +\frac{5-2(p-1)^2}{8}\ell^2\bigg)\Bigg]\, .
 \label{eq:vs-mixed-singlet-1p1p}
\end{align}

\subsubsection{Vector exchange \texorpdfstring{$(\mathbf2,\mathbf2)$}{(2,2)}}\label{sec:ws-mixed-vector}

In the $S$ channel of $\langle\cO_1\cO_p^I\cO_1\cO_p^J\rangle$, the vector
LRT has spin $\ell=1,3,\ldots$ and $\mathbf{j}^\prime=\bar{\mathbf{j}}^\prime=(p-1)/2$.
For $p>1$ the two operators labelled by $\varepsilon_0=\pm$ in
\eqref{eq:p-jprime-vector-iv} first split in $\tau_2$.
The bootstrap fixes only their weighted averages at this order.
Brackets denote a sum over the exchanged operators. For $p=1$ only
$\varepsilon_0=-$ contributes. We find
\begin{align}
 \tau_1&=-\ell-1\, ,\qquad
 \frac{\langle f_0\tau_2\rangle}{\langle f_0\rangle}
 =\frac{2(p^2-1)+(\ell+1)(3\ell-1)(1-q^2)+8q^2}
 {4\sqrt{2(\ell+1)}}\, ,\nonumber\\
 \langle f_0\rangle &=
 \frac{2p\,[(\ell+1)/2]^{\ell+p+1/2}}
 {2^{2\ell+1}\Gamma((\ell+1)/2)^2\Gamma(p)}\, ,
 \label{eq:vs-vector-leading}\\
 \frac{\langle f_1\rangle}{\langle f_0\rangle}
 &=\frac{2(p-1)^2-4\ell-5}{2\sqrt{2(\ell+1)}}\, ,
 \label{eq:vs-vector-first}\\
 \frac{\langle f_2\rangle}{\langle f_0\rangle}
 &=\frac{(\ell+1)^2}{24}(12\zeta(3)-7)(1-3q^2)
 +\frac{\ell+1}{8}\big[2p+15-(6p+19)q^2\big]\nonumber\\
 &\quad-\frac{18p^2-24p+25}{12}+(p+1)q^2
 \label{eq:vs-vector-ratio}\\
 &\quad+\frac{12p^4-32p^3+96p^2-88p+3+48(2p+1)q^2}{48(\ell+1)}\, .\nonumber
\end{align}
At order $\lambda^{-3/4}$ we obtain
\beq\label{eq:vs-vector-third-ratio}
\begin{aligned}
 \frac{\langle f_3\rangle}{\langle f_0\rangle}
 ={}&\sqrt{\frac{2}{\ell+1}}\Bigg[
 \frac{7(1-3q^2)}{24}(\ell+1)^3\\
 &-\frac{14p^2-4p+103-3(14p^2-4p+71)q^2}{96}(\ell+1)^2\\
 &+\frac{6p^3+60p^2-93p+76-3(6p^3+4p^2-13p+16)q^2}{48}(\ell+1)\\
 &+\frac{-12p^4+28p^3-70p^2+94p-20+3(4p^3-6p^2-18p+1)q^2}{24}\\
 &+\frac{8p^6-16p^5+100p^4-352p^3+438p^2-220p+33}{192(\ell+1)}\\
 &+\frac{p(2p^2-4p+1)q^2}{2(\ell+1)}
 -\frac{\zeta(3)}{8}(1-3q^2)(\ell+1)^2\big[4\ell+5-2(p-1)^2\big]\Bigg]\, .
\end{aligned}
\eeq
For $p=1$ we find $\tau_3=0$. For $p>1$ the two values of $\tau_3$
enter only through the combination
\beq\label{eq:vs-vector-third}
 \frac{\langle f_0\tau_3+f_1\tau_2\rangle}{\langle f_0\rangle}
 =\frac{[2(p-1)^2-4\ell-5]\,[2(p^2-1)+(\ell+1)(3\ell-1)(1-q^2)+8q^2]}
 {16(\ell+1)}\, .
\eeq

\paragraph{NS--NS and SFT comparison.}

At $q=1$, \eqref{eq:vector-lrt-delta-ell} and \eqref{eq:f-results-iv} give
\beq\label{eq:vs-vector-nsns}
 \tau_2^{(\varepsilon_0)}=\frac{(p-\varepsilon_0)^2}{2\sqrt{2(\ell+1)}}\, ,
 \qquad \frac{f_0^{(\varepsilon_0)}}{\langle f_0\rangle}
 =\frac{p-\varepsilon_0}{2p}\, .
\eeq
Summing over the allowed signs reproduces $\langle f_0\rangle$ and the $f_0$-weighted averages of $\tau_2$ and $f_i/f_0$ for $i=1,2,3$. For $p=1$, our result for $\tau_2$ in \eqref{eq:vs-vector-leading}
agrees with the SFT dimension \eqref{eq:finite-q-vector-plus-minus} for $\varepsilon_0=-$. For $p>1$, our bootstrap determines only the weighted sums in \eqref{eq:vs-vector-leading}--\eqref{eq:vs-vector-third} at general $q$.

\subsection{$\langle\cO_{p_1}^I\cO_{p_2}^J\cO_{p_3}^K\cO_{p_4}^L\rangle$}\label{sec:ws-four-vector-ope}

We decompose the $S$ channel of $\langle\cO_1^I\cO_p^J\cO_1^K\cO_p^L\rangle$
using the four projectors in \eqref{eqn-SO4projector}.
To compare with the NS--NS results, we convert from the vector to the
bispinor basis via
\beq
\begin{pmatrix}
 \cO_p^{+,+} & \cO_p^{+,-} \\
 \cO_p^{-,+} & \cO_p^{-,-}
\end{pmatrix}
=\frac{1}{\sqrt{2}}
\begin{pmatrix}
 \cO_p^1-\ii\cO_p^3 & \cO_p^4-\ii\cO_p^2 \\
 -\cO_p^4-\ii\cO_p^2 & \cO_p^1+\ii\cO_p^3
\end{pmatrix}\, .
\eeq
As in \eqref{eq:v1-v2-iii}, we evaluate the three-point functions
with external operators $\cO_1^{+,+}$ and $\cO_p^{-,-}$. Contracting each projector with these external polarizations and their complex conjugates gives a factor of $1/4$, which is included in $f_0$ below. All four LRTs have $\mathbf{j}^\prime=\bar{\mathbf{j}}^\prime=(p-1)/2$.

\subsubsection{Singlet \texorpdfstring{$(\mathbf1,\mathbf1)$}{(1,1)}}\label{sec:ws-four-singlet-lrt} 

For $\ell=2,4,\ldots$ we recover the $p1p1$ data of Section~\ref{sec:ws-singlet-ope},
\begin{align}
 \tau_1&=-\ell-1\, ,\qquad \tau_3=0\, ,\qquad
 f_0=\frac{2p\,\ell^{\,\ell+p+3/2}}
 {2^{3\ell+p+5/2}[(\ell/2)!]^2(p-1)!}\, ,\nonumber\\
 \tau_2&=\frac{(1-q^2)(3\ell^2-2\ell)+2p^2}{4\sqrt{2\ell}}\, ,
 \qquad \frac{f_1}{f_0}=\frac{-4\ell+2(p-1)^2-5}{2\sqrt{2\ell}}\, ,
 \nonumber\\
 \frac{f_2}{f_0}
 &=-\frac{7(1-3q^2)}{24}\ell^2+\frac{2p+15-(6p+19)q^2}{8}\ell
 -\frac{18p^2-18p+10-3(2p+3)q^2}{12}\nonumber\\
 &\quad+\frac{12p^4-32p^3+24p^2+56p+3}{48\ell}
 +\zeta(3)\,\frac{1-3q^2}{2}\ell^2\, ,\nonumber\\
 \frac{f_3}{f_0}
 &=\sqrt{\frac{2}{\ell}}\Bigg[
 \frac{7(1-3q^2)}{24}\ell^3
 -\frac{14p^2-4p+75-3(14p^2-4p+43)q^2}{96}\ell^2\nonumber\\
 &\quad+\frac{6p^3+60p^2-81p+28-3(6p^3+4p^2-33p-16)q^2}{48}\ell\nonumber\\
 &\quad+\frac{-12p^4+22p^3-10p^2+31p+24+3(p+1)(2p^2-4p-3)q^2}{24}\nonumber\\
 &\quad+\frac{8p^6-16p^5+4p^4-32p^3-42p^2+36p+9}{192\ell}\nonumber\\
 &\quad-\zeta(3)(1-3q^2)\bigg(\frac{\ell^3}{2}
 +\frac{5-2(p-1)^2}{8}\ell^2\bigg)\Bigg]\, .
 \label{eq:vs-four-singlet-third}
\end{align}

\subsubsection{Antisymmetric tensors \texorpdfstring{$(\mathbf3,\mathbf1)$ and $(\mathbf1,\mathbf3)$}{(3,1) and (1,3)}}\label{sec:ws-four-triplet-lrt}
   
For $\ell=1,3,\ldots$ we find the following data, with the upper sign for $(\mathbf3,\mathbf1)$ and the lower sign for $(\mathbf1,\mathbf3)$.
\begin{align}
 \tau_1&=-\ell-1\mp q\, ,\qquad
 \tau_2=\frac{2p^2+(3\ell^2+2\ell+1)(1-q^2)}{4\sqrt{2(\ell+1)}}\, ,\qquad
 \tau_3=\pm\ell q(1-q^2)\, ,\nonumber\\
 f_0&=\frac{p\,[(\ell+1)/2]^{\ell+p+1/2}}
 {2^{2\ell+1}\Gamma((\ell+1)/2)^2\Gamma(p)}\, ,
 \label{eq:vs-four-leading}\\
 \frac{f_1}{f_0}&=\frac{2(p-1)^2-4\ell-5\mp4(p+1)q}{2\sqrt{2(\ell+1)}}\, ,
 \label{eq:vs-odd-shifts}\\
 \frac{f_2}{f_0}&=
 \frac{(\ell+1)^2}{24}(12\zeta(3)-7)(1-3q^2)
 +\frac{\ell+1}{8}\big[2p+15-(6p+19)q^2\big]\nonumber\\
 &\quad-\frac{18p^2-24p+25}{12}+(p+1)q^2
 +\frac{12p^4-32p^3+96p^2-40p+27}{48(\ell+1)}\nonumber\\
 &\quad+\frac{(2p+1)^2q^2}{4(\ell+1)}
 \pm\frac{(2p+1)q}{4(\ell+1)}\big[4\ell+5-2(p-1)^2\big]\, .
 \label{eq:vs-odd-ratio}
\end{align}
The $\epsilon^{IJKL}$ term fixes the difference of the two ratios at order $\lambda^{-3/4}$. We obtain
\beq\label{eq:vs-triplet-individual}
\begin{aligned}
 \frac{f_3}{f_0}={}&\sqrt{\frac{2}{\ell+1}}\Bigg[
 \frac{7(1-3q^2)}{24}(\ell+1)^3\\
 &-\frac{14p^2-4p+103-3(14p^2-4p+71)q^2}{96}(\ell+1)^2\\
 &+\frac{6p^3+60p^2-93p+76-3(6p^3+4p^2-13p+16)q^2}{48}(\ell+1)\\
 &-\frac{6p^4-14p^3+35p^2-35p+10}{12}
 +\frac{4p^3-14p^2-2p+1}{8}q^2\\
 &+\frac{8p^6-16p^5+100p^4-256p^3+246p^2-172p+33}{192(\ell+1)}\\
 &+\frac{p^2(2p^2-4p+1)q^2}{4(\ell+1)}
 -\frac{\zeta(3)}{8}(1-3q^2)(\ell+1)^2\big[4\ell+5-2(p-1)^2\big]\\
 &\pm q\bigg\{
 \frac{7-12\zeta(3)}{24}\big[p-3-(3p-1)q^2\big](\ell+1)^2\\
 &\qquad+\frac{(3p^2+7p-2)q^2-(p-1)(p+6)}{4}(\ell+1)\\
 &\qquad+\frac{18p^3-24p^2+19p+6-2(6p^2+3p+1)q^2}{12}\\
 &\qquad-\frac{p[12p^4-32p^3+108p^2-40p+39+16(p^2-1)q^2]}
 {48(\ell+1)}\bigg\}\Bigg]\, .
\end{aligned}
\eeq

\subsubsection{Symmetric traceless tensor \texorpdfstring{$(\mathbf3,\mathbf3)$}{(3,3)}}\label{sec:ws-four-tensor-lrt}

For $\ell=0,2,\ldots$ we find
\begin{align}
 \tau_1&=-\ell-1\, ,\qquad
 \tau_2=\frac{2p^2+3\ell(\ell+2)(1-q^2)}{4\sqrt{2(\ell+2)}}\, ,\qquad \tau_3=0\, ,\nonumber\\
 f_0 &=\frac{p\,[(\ell+2)/2]^{\ell+p+3/2}}
 {(1+\delta_{\ell,0})\,2^{2\ell+2}\Gamma((\ell+2)/2)^2\Gamma(p)}\, ,
 \label{eq:vs-tensor-leading}\\
 \frac{f_1}{f_0} &=\frac{2(p-1)^2-4\ell-5}{2\sqrt{2(\ell+2)}}\, ,
 \label{eq:vs-tensor-first}\\
 \frac{f_2}{f_0} &=\frac{(\ell+2)^2}{24}(12\zeta(3)-7)(1-3q^2)
 +\frac{\ell+2}{8}\big[2p+15-(6p+19)q^2\big]\nonumber\\
 &\quad-\frac{9p^2-15p+20}{6}+\frac{6p+5}{4}q^2\nonumber\\
 &\quad+\frac{12p^4-32p^3+168p^2-232p+75}{48(\ell+2)}\, ,
 \label{eq:vs-tensor}
\end{align}
\beq\label{eq:vs-tensor-third}
\begin{aligned}
 \frac{f_3}{f_0}={}&\sqrt{\frac{2}{\ell+2}}\Bigg[
 \frac{7(1-3q^2)}{24}(\ell+2)^3\\
 &-\frac{14p^2-4p+131-3(14p^2-4p+99)q^2}{96}(\ell+2)^2\\
 &+\frac{6p^3+60p^2-105p+124-3(6p^3+4p^2+7p+48)q^2}{48}(\ell+2)\\
 &+\frac{-12p^4+34p^3-130p^2+181p-64+3(3p+1)(2p^2-4p+5)q^2}{24}\\
 &+\frac{8p^6-16p^5+196p^4-672p^3+1302p^2-1244p+249}{192(\ell+2)}\\
 &-\frac{\zeta(3)}{8}(1-3q^2)(\ell+2)^2\big[4\ell+5-2(p-1)^2\big]\Bigg]\, .
\end{aligned}
\eeq

\paragraph{NS--NS and SFT comparison.}
At $q=1$ the three non-singlet channels reproduce the dimensions in
\eqref{eq:GLRT-delta-ell}, the values of $f_0$ in \eqref{eq:f0-results-iii}
and all three ratios $f_i/f_0$, $i=1,2,3$, in
\eqref{eq:f-results-iii-31}--\eqref{eq:f-results-iii-33}.
For general $q$, the dimensions $\Delta=\tau+\ell$ obtained above agree with the SFT dimensions \eqref{eq:sft-q-3,1}--\eqref{eq:sft-q-3,3} for $(\mathbf3,\mathbf1)$, $(\mathbf1,\mathbf3)$ and $(\mathbf3,\mathbf3)$, respectively.

\subsection{Low-energy expansion}\label{sec:low}

For arbitrary KK charges, we first consider the terms in \eqref{eq:ads-s-flavour} independent of $\epsilon^{IJKL}$. At large $\lambda$ and fixed $s,t$ we write
\beq
 \cM=\cM_{\rm SG}
 +\sum_{d=0}^\infty\frac{1}{\lambda^{(d+1)/2}}
 \left[P_d^{(0)}+\frac{P_d^{(1)}}{\sqrt{\lambda}}+\cdots\right]\, ,
\eeq
where $P_d^{(k)}$ is a homogeneous polynomial of degree $d$ in
$s-c_+,t-c_+,\tilde u_+-c_+$ with coefficients depending on $m_s,m_t$,
the KK charges and $q$. Applying the Borel transform \eqref{eq:ads-s-borel}
gives
\beq\label{eq:low-wilson}
 \cA^{(1)}(S,T;m_s,m_t)=\cA_{\rm SG}^{(1)}
 +\sum_{d=0}^\infty\frac{2^d\Gamma(\Sigma)}{\Gamma(\Sigma+d+1)}
 P_d^{(1)}(S,T;m_s,m_t)\, .
\eeq
We can thus read off the first curvature correction to the Wilson coefficients
by expanding $\cA^{(1)}$ for $|S|,|T|,|U|\ll1$. We give the results through
degree three, using
\beq
\hat\sigma_2=S^2+T^2+U^2\, , \qquad 
 \hat\sigma_3=STU\, .
\eeq

\paragraph{\texorpdfstring{$\langle\cO_{p_1}\cO_{p_2}\cO_{p_3}\cO_{p_4}\rangle$}{Four singlets}.}
Expanding the worldsheet integral gives
\beq\label{eq:low-singlets}
\begin{aligned}
 \cA^{(1)}={}&\cA_{\rm SG}^{(1)}
 +2\sqrt{p_1p_2p_3p_4}\,\bigg\{
 \frac{\Sigma-1}{2}(m_s S+m_t T+m_u U)\zeta(3)\\
 &\qquad+\Big[(\Sigma-1)(m_s S^3+m_t T^3+m_u U^3)
 -\frac{4\Sigma^2+41-15q^2}{4}\,\hat\sigma_3\Big]\zeta(5)+\cdots\bigg\}\, ,
\end{aligned}
\eeq
where $\cA_{\rm SG}^{(1)}$ is given in \eqref{eq:ads-s-sugra-poles}.
At $q=0$ this is $2\sqrt{p_1p_2p_3p_4}$ times the result of~\cite{Jiang:2025oar}.

For $1111$, $\Sigma=2$ and $m_s=m_t=m_u=0$. Thus \eqref{eq:low-wilson}
gives the $D^4R^4$ Wilson coefficient
\beq\label{eq:low-coefficients}
 P_3^{(1)}=\alpha_{0,1}^{(1)}(s-c_+)(t-c_+)(\tilde u_+-c_+) \, ,\qquad
 \alpha_{0,1}^{(1)}=-\frac{855-225q^2}{2}\,\zeta(5)\, .
\eeq
At $q=0$ this is twice the result of~\cite{Chester:2024wnb}, as expected from our normalization.

\paragraph{\texorpdfstring{$\langle\cO_{p_1}\cO_{p_2}\cO_{p_3}^I\cO_{p_4}^J\rangle$}{Two singlets and two vectors}.}
With $b_i=(\Sigma-1)(\Sigma-2-3m_i)$, the coefficient of $\delta^{IJ}$ is
\beq\label{eq:low-mixed}
\begin{aligned}
 \cA_{\rm mix}^{(1)}={}&\cA_{\rm mix,SG}^{(1)}+2\sqrt{p_1p_2p_3p_4}\,\bigg[
 \frac16\big[(2\Sigma+7-27q^2)S+b_t U+b_u T\big]\zeta(3)\\
 &\qquad+\Big\{\frac S4\big[(24-40q^2)S^2-(43-45q^2)TU\big]\\
 &\qquad\qquad+\Big((\Sigma-2)S+\frac{b_t U+b_u T}{6}\Big)(T^2+U^2)
 +\frac{b_s}{3}\hat\sigma_3\Big\}\zeta(5)+\cdots\bigg]\, .
\end{aligned}
\eeq

\paragraph{\texorpdfstring{$\langle\cO_{p_1}^I\cO_{p_2}^J\cO_{p_3}^K\cO_{p_4}^L\rangle$}{Four vectors}.}
For the coefficient of $\delta^{IJ}\delta^{KL}$ we find
\beq\label{eq:low-vectors}
 \cA_s^{(1)}-\cA_{\rm mix}^{(1)}
 =2\sqrt{p_1p_2p_3p_4}\,\Big[
 -\frac32(1-5q^2)S\zeta(3)
 -\frac54(1-7q^2)S\hat\sigma_2\zeta(5)+\cdots\Big]\, .
\eeq
Through degree three,
$\cA^{(1)}=\sum_{\rm cyc}\cA_{\rm mix}^{(1)}
=\cA_s^{(1)}+\cA_t^{(1)}+\cA_u^{(1)}$,
where the sum cycles $(S,m_s)$, $(T,m_t)$ and $(U,m_u)$ together.

\paragraph{Odd contribution.}
Let $P_{\epsilon,d}^{(k)}$ be the degree-$d$ term at order
$\lambda^{-(d+3+k)/2}$ in $\cM^-$, with $c_+$ replaced by $c_-$.
The Borel transform \eqref{eq:ads-s-borel} gives
\beq
 \cA_\epsilon^{(k+1/2)}
 =\sum_{d=0}^\infty\frac{2^d\Gamma(\Sigma)}{\Gamma(\Sigma+d+2)}
 P_{\epsilon,d}^{(k)}(S,T;m_s,m_t)\, ,\qquad k=0,1\, .
\eeq
For $1p1p$ and its crossings we assume the single $H$ insertion
\eqref{eq:ws-odd-result} for all $p$. Stripping off $\epsilon^{IJKL}\cE$
with $\epsilon^{1234}=1$, $\cE=-\ii S^{3/2}\sin\theta$ and $\cos\theta=1+2U/S$, we find
\beq\label{eq:low-odd}
\begin{aligned}
 \cA_\epsilon^{(1/2)}
 &=-\frac{pq}{2}\,\big(6\zeta(3)+5\hat\sigma_2\zeta(5)
 +12\hat\sigma_3\zeta(3)^2\big)+\cdots\, ,\\
 \cA_\epsilon^{(3/2)}
 &=-\frac{5q}{2}p^2(p-1)U\zeta(5)\\
 &\quad+\frac{pq}{2}\big[(32+5p-p^2-12q^2)\hat\sigma_2
 -6p(p-1)ST\big]\zeta(3)^2\\
 &\quad+\frac{7pq}{4}\,U\big[(99+12p-30q^2)ST
 -2p(p-1)\hat\sigma_2\big]\zeta(7)+\cdots\, .
\end{aligned}
\eeq

\subsection{High-energy limit}\label{sec:high}

The high-energy limit is the limit where $|S|,|T|\to\infty$
at fixed $S/T$. In AdS we also take $\lambda\to\infty$ at fixed $S^2/\sqrt\lambda$, $q$ and KK charges. For real $S,T$, \eqref{eq:ws-insertion} is dominated by the saddle~\cite{Alday:2023pzu}
\beq
 \frac{S}{z_0}-\frac{T}{1-z_0}=0\, ,\qquad
 z=\bar z=z_0=\frac{S}{S+T}\, .
\eeq
We write $L_0=\log|z_0|^2$, $L_1=\log|1-z_0|^2$ and
$\cL_W=\cL_W(z_0)$. The flat-space action at the saddle is
$\cS^{(0)}=SL_0+TL_1$.

For four singlets, the weight-three and weight-four terms in
\eqref{eq:ws-scalar-seed} scale as $S^2$ and $S^3$, respectively.
The latter cancel at the saddle in \eqref{eq:ws-tot-singlet}.
Their quadratic fluctuations thus contribute at order $S^2$,
since $z-z_0=O(|S|^{-1/2})$. Using \eqref{eq:ads-s-flat}, we find
\beq
 \frac{\cA^{(1)}}{\cA^{(0)}}\simeq
 \frac{4U^2}{\hat\sigma_2}
 \left[\cG_{\rm tot}+\frac{ST}{2U^3}
 (\partial_z^2+\partial_{\bar z}^2)\cG_{\rm tot}\right]_{z=\bar z=z_0}\, .
\eeq
All three correlators give the same relative correction for arbitrary KK charges,
\beq\label{eq:high-even}
\begin{gathered}
 \frac{\cA^{(1)}}{\cA^{(0)}}
 \simeq\frac{\cA_{\rm mix}^{(1)}}{\cA_{\rm mix}^{(0)}}
 \simeq\frac{\cA_s^{(1)}}{\cA_s^{(0)}}
 \simeq W_q\, ,\\
 W_q=(1-3q^2)W_0
 +q^2\cS^{(0)}\Big[\tfrac12(SL_0^2+2UL_0L_1+TL_1^2)-\cS^{(0)}\Big]\, .
\end{gathered}
\eeq
At the pure RR point,
\beq\label{eq:high-rr}
\begin{aligned}
 W_0={}&2S^2\zeta(3)+S^2\cL_{000}+T^2\cL_{111}
 +U(S\cL_{010}+T\cL_{101})\\
 &-\tfrac12\big[S^2(\cL_{001}+\cL_{100})+T^2(\cL_{011}+\cL_{110})\big]\, .
\end{aligned}
\eeq
The ratio $W_0/S^2$ agrees with $W_3(z_0)$ in~\cite{Alday:2023pzu,Chester:2024wnb}.

For the $\epsilon^{IJKL}$ term, both $z-\bar z$ and $P_2$ in \eqref{eq:ws-odd-result} vanish at the saddle. Expanding each term around the saddle point to its first nonvanishing order, we find for $1p1p$ and its crossings
\beq\label{eq:high-odd}
\begin{gathered}
 \cA_\epsilon^{(1/2)}
 \simeq\frac{pq\cS^{(0)}}{2STU}\,\Phi(S,T)\, ,\qquad
 \cA_\epsilon^{(3/2)}\simeq W_q\,\cA_\epsilon^{(1/2)}\, ,\\
 \Phi(S,T)=\frac{\Gamma(1-S)\Gamma(1-T)\Gamma(1-U)}
 {\Gamma(1+S)\Gamma(1+T)\Gamma(1+U)}\, .
\end{gathered}
\eeq
Including $\lambda^{-1/4}\cE$, the leading $\epsilon^{IJKL}$ contribution
is suppressed by $|S|^{-1/2}$ relative to $\cA_s^{(0)}$, but receives
the same relative correction $W_q/\sqrt\lambda$.

In Appendix~\ref{apd:high-classical}, we generalize the pure spinor worldsheet computation of~\cite{Alday:2026pij} to mixed flux and reproduce~\eqref{eq:high-even} for all three correlators at arbitrary $q$ and KK charges. In particular, the $q^2$ correction receives contributions from both the weight-three term evaluated at the saddle point and the quadratic fluctuations of the weight-four term around it.

\section{Conclusion}\label{sec:conclusion}

In this paper, we considered tree level correlators of closed string modes in type IIB string theory on $\text{AdS}_3\times \text{S}^3\times \text{M}_4$ in an expansion around flat space at mixed NSNS-RR flux $q$. In particular, we considered the correlators of the multiplet $\cO$ dual to the dilaton (and their higher KK modes), which at tree level is universal to $\text{M}_4=\text{K3},\mathbb{T}^4$, and also correlators of the other four half-BPS multiplets $\cO^I$ (and their higher KK modes) that transform as a vector under the approximate $\text{SO}(4)$ symmetry in the $\mathbb{T}^4$ theory. In all cases, we fixed the first AdS correction by requiring consistency between the block expansion and a new worldsheet ansatz, which was motivated by inserting both the metric $G$ and $B\propto q$ in an expansion around flat space, and by imposing the known CFT data in the pure NSNS case. We then extracted CFT data in a large $\lambda$ expansion. We compared the scaling dimensions in \eqref{introDelta} with the predictions from string field theory and the OPE coefficients with those computed in the WZW model. Finally, we used the pure spinor formalism to motivate the form of our ansatz.

For the pure NSNS case $q=1$, our result is, to the best of our knowledge, the first determination of the leading curvature corrections to these four-point amplitudes. Previous WZW calculations of unflowed external states at $k>1$ include the analysis of factorization \cite{Maldacena:2001km}, the study of chiral primaries at small space-time cross-ratios \cite{Cardona:2010qf,Barone:2025vww}, and the computation of residues at special values of external spins \cite{Eberhardt:2019ywk,Dei:2021yom,Dei:2022pkr,Iguri:2026lxp}. We intend to discuss this in a forthcoming paper.

Our paper extracted the large $\lambda$ expansion of several distinct families of states, as summarized in \eqref{introDelta}. It would be nice to verify these results using the quantum spectral curve. So far, the quantum spectral curve has only been able to extract strong coupling scaling dimensions for one family of states in $\text{AdS}_3\times \text{S}^3\times \mathbb{T}^4$, and only for pure RR flux \cite{Ekhammar:2026ykk}. It has also not yet been able to compute OPE coefficients, which have recently become tractable in the $\text{AdS}_5\times \text{S}^5$ case \cite{Ekhammar:2026sli,Ekhammar:2026deo}. It would be particularly interesting to see how the approximate $\text{SO}(4)$ symmetry is manifest in the quantum spectral curve.

It would be also interesting to use string field theory to perturbatively verify the OPE coefficients that we have obtained around NSNS point. This requires computations of five-point functions and higher. Moreover, as discussed in Section~\ref{eq:glrt-sft-weights}, vector LRT perturbative expansion around NSNS point indicates that the polynomial ansatz may need to be generalized, especially because these states possibly mix away from $q=1$ for $p\geq 2$. One may be able to compute scaling dimensions perturbatively to higher orders and find a pattern in their $q$-dependence for $p\geq 2$. We hope to study this in future.

We have so far only been able to compute up to the $\lambda^{-1/2}$ correction for general mixed flux (or even for pure RR flux). This is in contrast to higher dimensions, where the second $\lambda^{-1}$ correction has been computed for $\text{AdS}_4\times\mathbb{CP}^3$ \cite{Chester:2024esn}, and recently the $\lambda^{-3/2}$ \cite{Alday:2026ukh,Ekhammar:2026deo} and $\lambda^{-2}$ corrections \cite{Ekhammar:2026pxr} were computed for $\text{AdS}_5\times \text{S}^5$. Naively, the $\text{AdS}_3\times \text{S}^3\times \text{M}_4$ case seems more challenging, as there are more unfixed coefficients at higher orders, the quantum spectral curve is less developed, and there are no localization constraints. On the other hand, the fact that the pure NSNS case is completely solvable in principle should give an advantage, as has been recently developed for the string field theory method in \cite{Alday:2026jkn}. We hope to use this solvable limit in upcoming works to fix the $\text{AdS}_3\times \text{S}^3\times \text{M}_4$ correlator to higher orders.

\section*{Acknowledgments} 

We thank Lorenz Eberhardt and Bogdan Stefa\'{n}ski for useful discussions. SMC is supported by the Royal Society under the grant URF\textbackslash R1\textbackslash 221310 and the UK Engineering and Physical Sciences Research Council grant number EP/Z000106/1. KN is supported by EP/Z000106/1. LFA is supported by the STFC grant ST/T000864/1.

\paragraph{Statement of AI usage.} We acknowledge the use of ChatGPT and Claude for assistance in coding, reviewing the draft and verifying our results. In particular, we used AI to extend the \texttt{Mathematica} codes written by the authors for Section~\ref{sec:ope-i} to the other three OPE computations. All codes and computations have been independently checked by the authors and we take full responsibility for them.

\appendix

\section{Two and three point functions} \label{app:2-3-pt-functions}
In this appendix, we spell out our conventions for the $2$- and $3$-pt functions of AdS$_3$ and S$^3$ primaries in the conventions of Section~\ref{sec:ws-review}. This Appendix is almost completely based on \cite{Zamolodchikov:1986bd,Dotsenko:1990zb,Teschner:1997ft,Teschner:1999ug,Maldacena:2001km,Gaberdiel:2007vu,Dei:2021xgh}.

\subsection{Correlation functions of $\mathfrak{sl}(2,\mathbb{R})_{k+2}$ primaries} \label{app:sl2}
The definition of $x$-basis is given in \eqref{eq:x-basis}. In the following, we are interested in the $2$- and $3$-pt functions in $\mathfrak{sl}(2,\mathbb{R})_{k+2}$ WZW model:
\begin{subequations}
      \begin{equation}
            \langle V(\ket{j_1,j_1}\overline{\ket{j_1,j_1}};x_1,\bar{x}_1;z_1,\bar{z}_1) V(\ket{j_2,j_2}\overline{\ket{j_2,j_2}};x_2,\bar{x}_2;z_2,\bar{z}_2) \rangle \ ,
      \end{equation}
      \begin{align}
            \langle V(\ket{j_1,j_1}\overline{\ket{j_1,j_1}};x_1,\bar{x}_1;z_1,\bar{z}_1) V(\ket{j_2,j_2}\overline{\ket{j_2,j_2}}&;x_2,\bar{x}_2;z_2,\bar{z}_2) \\ &V(\ket{j_3,j_3}\overline{\ket{j_3,j_3}};x_3,\bar{x}_3;z_3,\bar{z}_3) \rangle \ , \nonumber
      \end{align}
\end{subequations}
restricted to discrete representations. These correlators have been computed in \cite{Teschner:1997ft,Teschner:1999ug,Maldacena:2001km,Dei:2021xgh}:
\begin{align} \label{eq:sl2-2pt}
      \langle &V(\ket{j_1,j_1}\overline{\ket{j_1,j_1}};x_1,\bar{x}_1;z_1,\bar{z}_1) V(\ket{j_2,j_2}\overline{\ket{j_2,j_2}};x_2,\bar{x}_2;z_2,\bar{z}_2) \rangle \\&= |z_1-z_2|^{\frac{4j_1(j_1-1)}{k}} \left[ \delta^{(2)}(x_1-x_2) \delta(j_1+j_2-1)+ \delta(j_1-j_2) |x_1-x_2|^{-4j_1} B_k(j_1) \right] \ , \nonumber
\end{align}
where
\begin{equation}
      B_k(j) = \frac{k}{\pi} \frac{\nu^{1-2j}}{\gamma(\frac{2j-1}{k})} \ ,
\end{equation}
and
\begin{equation} \label{eq:little-gamma-x}
      \gamma(x) = \frac{\Gamma(x)}{\Gamma(1-x)} \ , \quad \nu = \pi \frac{\Gamma(1-\frac{1}{k})}{\Gamma(1+\frac{1}{k})} \ .
\end{equation}
We note that for discrete representations that we consider, all $j_i> \frac{1}{2}$ and therefore the first term in \eqref{eq:sl2-2pt} can be dropped. The $3$-pt function is given as \cite{Teschner:1997ft,Teschner:1999ug,Maldacena:2001km,Dei:2021xgh}
\begin{align} \label{eq:ads3-primaries}
      \langle V(\ket{j_1,j_1}\overline{\ket{j_1,j_1}};x_1,\bar{x}_1;z_1,\bar{z}_1) &V(\ket{j_2,j_2}\overline{\ket{j_2,j_2}};x_2,\bar{x}_2;z_2,\bar{z}_2) \nonumber\\
      &V(\ket{j_3,j_3}\overline{\ket{j_3,j_3}};x_3,\bar{x}_3;z_3,\bar{z}_3) \rangle \\
      &= f_{\text{WS}}(\{z_i\}_{i=1}^3) f_{\text{ST}}(\{x_i\}_{i=1}^3) D_k(j_1,j_2,j_3) \ , \nonumber
\end{align}
where
\begin{equation} \label{eq:sl2-d}
D_k(j_1,j_2,j_3) = -\frac{G_k(1-j_1-j_2-j_3) G_k(j_3-j_1-j_2) G_k(j_2-j_1-j_3) G_k(j_1-j_2-j_3)}{2\pi^2 \nu^{j_1+j_2+j_3-1} \gamma(1+\frac{1}{k}) G_k(-1) \prod_{i=1}^3 G_k(1-2j_i)} \ .
\end{equation}
We have defined
\begin{subequations} \label{eq:def-f-ws-st}
\begin{equation}
      f_{\text{WS}}(\{z_i\}_{i=1}^3) = |z_{12}|^{-2(\Delta^{\text{WS}}_1+\Delta^{\text{WS}}_2-\Delta^{\text{WS}}_3)} |z_{13}|^{-2(\Delta^{\text{WS}}_1+\Delta^{\text{WS}}_3-\Delta^{\text{WS}}_2)} |z_{23}|^{-2(\Delta^{\text{WS}}_2+\Delta^{\text{WS}}_3-\Delta^{\text{WS}}_1)} \ ,
\end{equation}
\begin{equation}
      f_{\text{ST}}(\{x_i\}_{i=1}^3) = |x_{12}|^{-2(h_1+h_2-h_3)} |x_{13}|^{-2(h_1+h_3-h_2)} |x_{23}|^{-2(h_2+h_3-h_1)} \ ,
\end{equation}
\end{subequations}
where\footnote{We use the superscript $\text{WS}$ to avoid confusion with the space-time scaling dimension $\Delta$ in eq.~\eqref{eq:ws-scaling-spin}.}
\begin{equation} \label{eq:sl2-delta-h}
	\Delta^{\text{WS}}_i = -\frac{j_i(j_i-1)}{k} \ , \quad h_i = j_i \ .
\end{equation}
$G_k$ can be written in terms of double Gamma function $\Gamma_2$ as \cite{Alexanian:2023,Dei:2021xgh}
\begin{equation}
      G_k(j) = k^{\frac{j}{k}(k+1+j)} \Gamma_2(-j|1,k) \Gamma_2(k+1+j|1,k) \ .
\end{equation}
Finally, the double Gamma function can be related to Barnes double Gamma function $G(z|w)$ as follows
\begin{equation}
      \Gamma_2(z|1,w) = \frac{(2\pi)^{\frac{z}{2}}w^{-\frac{z^2}{2w}+\frac{z(w+1)}{2w}-1}}{G(z|w)} \ .
\end{equation}

\subsection{Large-$k$ expansion of $\text{AdS}_3$ correlation functions} \label{app:ads3-large-k}
As discussed in the previous section, the $3$-pt functions in $\mathfrak{sl}(2,\mathbb{R})_{k+2}$ WZW model can be expressed in terms of Barnes double Gamma function $G(z|w)$. This function satisfies \cite{Alexanian:2023}
\begin{subequations} \label{eq:properties-gzw}
\begin{equation}
	G(1|w)=1 \ ,
\end{equation}
\begin{equation}
	G(z+1|w)=\Gamma(z/w) G(z|w) \ , \quad G(z+w|w) = (2\pi)^{\frac{w-1}{2}} w^{-z+1/2} \Gamma(z) G(z|w) \ .
\end{equation}
\end{subequations}
In particular, one can represent it as an integral  \cite{Billingham:1997,Alexanian:2023} ($\Re{z}>0$ and $\Re{w}>0$)
\begin{align} \label{eq:barnes-integral}
	&\log G(z|w) \\&= \int_0^\infty \frac{dx}{x} \left( \frac{e^{-w x}-e^{-z x}}{(1-e^{-x})(1-e^{-w x})} - z \frac{e^{-w x}}{1-e^{-w x}} + (z-1) \left(\frac{z}{2w}-1\right) e^{-w x} + \frac{e^{-x}}{1-e^{-x}} \right) \ . \nonumber
\end{align}
Our discussion on the asymptotic expansion of the Barnes double Gamma function is largely based on \cite{Billingham:1997,Matsumoto:2002,Collier:2018exn,Alexanian:2023,Benjamin:2024cvv}. For completeness, we give a formal derivation of it below. First, there is a strict large-$w$ expansion \cite{Billingham:1997} for $G(z|w)$: we use eq.~(5.2) in that paper to write
\begin{align} \label{eq:barnes-expanion}
	\log G(z|w) = w \Big[ \int_0^{z/w} dt \log \Gamma(t)\Big] -\frac{1}{2}\log w &- \frac{1}{2} \log \Gamma(z/w) - \log \Gamma(z)\\&+z \log z -z -\frac{1}{2}\log z + \mathcal{O}(1/w) \ . \nonumber
\end{align}
Our aim is to compute certain asymptotic expansions of the Barnes double Gamma function systematically. In fact, the large-$w$ asymptotic expansion is given in Theorem~1 of \cite{Matsumoto:2002}. First, taking logarithm of \eqref{eq:properties-gzw} and introducing the following notation $L(z,w) = \log G(z|w)$, we have
\begin{equation} \label{eq:barnes-relations}
L(z+1,w) - L(z,w) = \log \Gamma(z/w),~~~ L(1,w)=0 \ .
\end{equation}
Furthermore, using eqs.~\eqref{eq:barnes-expanion} and \eqref{eq:barnes-relations}, we obtain the first order of the expansion at large $w$ but finite $z$:
\begin{equation}
L(z,w) = z \log (w)-\log (w \Gamma (z)) +\frac{1}{2} \gamma_{\mathrm{E}}  \frac{(1-z) z}{w} + \cdots \ ,
\end{equation}
with $\gamma_{\mathrm{E}}$ being the Euler gamma number. We can then compute higher order terms as follows: we propose an expansion
\begin{equation}
L(z,w) = z \log (w)-\log (w \Gamma (z)) +\frac{1}{2} \gamma_{\mathrm{E}}  \frac{(1-z) z}{w} +\sum_{m=2}^\infty \frac{f^{(m)}(z)}{w^m} \ .
\end{equation}
Plugging this into \eqref{eq:barnes-relations} we get a series of  recursion relations for $f^{(m)}(z)$ with a boundary condition. More precisely, we have
\begin{equation}
f^{(m)}(z)-f^{(m)}(z+1) = -(-1)^m \frac{z^m}{m} \zeta(m),~~~f^{(m)}(1)=0 \ .
\end{equation}
This equation can be solved in terms of special functions:
\begin{equation} \label{eq:f-rel-barnes}
f^{(m)}(z)=-(-1)^m \frac{\zeta (m) [\zeta (-m,z)-\zeta (-m)]}{m} \ ,
\end{equation}
where $\zeta(m,t)$ is the Hurwitz zeta function (this is $\mathtt{HurwitzZeta}[m,t]$ in \texttt{Mathematica}). In fact, one can numerically confirm this solution with the integral representation \eqref{eq:barnes-integral}.

Now consider that we are interested in another asymptotic expansion. In order to formulate this, write $z=y w$. Let us first consider the case where $w$ is large but with finite $y$, i.e.\ the ratio between $z/w$ is kept fixed at large $w$. We will compute the expansion in $1/w$ exactly in $y$. In order to do this, we need the expansion of $f^{(m)}(z)$ at large $z$:
\begin{equation}
\zeta (-m,z)-\zeta (-m) =- \frac{z^{m+1}}{m+1}+\frac{z^m}{2} - \frac{z^{m-1} m}{12} + \cdots \ .
\end{equation}
It is straightforward to compute higher order terms as well. Plugging this into \eqref{eq:f-rel-barnes} and resumming term by term we obtain (also see eqs.~(3.23)--(3.25) in \cite{Benjamin:2024cvv}, and \cite{Collier:2018exn})
\begin{align}
L(z,w) &=  w \log (w) y -\log (w \Gamma (w y )) \nonumber \\&+ w \left(\zeta ^{(1,0)}(-1,y+1)+\log (A)+\frac{1}{2} y (-y-1+\log (2)+\log (\pi ))-\frac{1}{12}\right) \\
&-\frac{1}{2} \log (\Gamma (y+1))+\frac{H(y)}{12 w}-\frac{H_3(y)}{360 w^3}+\cdots \ , \nonumber
\end{align} 
where $A$ is Glaisher constant ($\mathtt{Glaisher}$ in \texttt{Mathematica}), and $H(y)$ and $H_3(y)$ are (generalized) harmonic numbers ($\mathtt{HarmonicNumber[y]}$ and $\mathtt{HarmonicNumber[y,3]}$ in \texttt{Mathematica}). The other regimes of expansions work similarly.

In the computations of Section~\ref{sec:2and3pt-results}, we need the large $k$ expansion of $D_k(\frac{3}{2},\frac{3}{2}+j^\prime,j)$, $D_k(\frac{3}{2},\frac{1}{2}+j^\prime,j)$ and $D_k(1,1+j^\prime,j)$. Applying the method described above, we obtain
\begin{align} \label{eq:d-expansion}
&D_k\left(\frac{3}{2},\frac{3}{2}+j^\prime,j\right) = \frac{(n k)^{\frac94+j^\prime}\,(4\pi)^{-\sqrt{nk}}}{\pi^{3+j^\prime}\,(2j^\prime+1)!\,\sin\!\big(\pi(j-j^\prime)\big)}\Bigg\{
1 - \frac{(1+2j^\prime)^2\log(4\pi)+1-8j^{\prime 2}}{8\sqrt{nk}} \nonumber\\
&+\frac{1}{k}\left[\frac{3\big((1+2j^\prime)^2\log(4\pi)+1-8j^{\prime 2}\big)^2-8\big(93+68j^\prime-60j^{\prime 2}-32j^{\prime 3}\big)}{384\,n}-2n^2\zeta(3)\right] \nonumber\\
&+\frac{1}{k^{3/2}}\Bigg[\frac{3(1+2j^\prime)^4\log(4\pi)+8\big(1+3j^\prime-7j^{\prime 2}-24j^{\prime 3}-16j^{\prime 4}\big)}{384\,n^{3/2}} \\
&+\frac{\splitfrac
  {8\big((1+2j^\prime)^2\log(4\pi)+1-8j^{\prime 2}\big)\big(93+68j^\prime-60j^{\prime 2}-32j^{\prime 3}\big)}
  {-\big((1+2j^\prime)^2\log(4\pi)+1-8j^{\prime 2}\big)^3}}{3072\,n^{3/2}} \nonumber\\
&+\frac{32+3\big((1+2j^\prime)^2\log(4\pi)+1-8j^{\prime 2}\big)}{12}\,n^{3/2}\zeta(3)\Bigg]+\mathcal{O}\!\left(k^{-2}\right)\Bigg\} \ , \nonumber
\end{align}
\begin{align} \label{eq:d-expansion-ii}
&D_k\left(\tfrac{3}{2},\tfrac{1}{2}+j^\prime,j\right) = -\frac{(nk)^{\frac54+j^\prime}\,(4\pi)^{-\sqrt{nk}}}{\pi^{2+j^\prime}\,(2j^\prime-1)!\,\sin\!\big(\pi(j-j^\prime)\big)} \nonumber\\ &\quad\times\Bigg\{1-\frac{(1+2j^\prime)^2\log(4\pi)-7+16j^\prime-8j^{\prime 2}}{8\sqrt{nk}} \nonumber\\ &\qquad+\frac{1}{k}\Bigg[\frac{3\big((1+2j^\prime)^2\log(4\pi)-7+16j^\prime-8j^{\prime 2}\big)^2+8\big(3+28j^\prime+60j^{\prime 2}+32j^{\prime 3}\big)}{384\,n}-2n^2\zeta(3)\Bigg] \nonumber\\ &\qquad+\frac{1}{k^{3/2}}\Bigg[\frac{3(1+2j^\prime)^4\log(4\pi)-8\big(1+33j^\prime-65j^{\prime 2}+8j^{\prime 3}+16j^{\prime 4}\big)}{384\,n^{3/2}} \\ &\qquad\qquad-\frac{\big((1+2j^\prime)^2\log(4\pi)-7+16j^\prime-8j^{\prime 2}\big)\big(3+28j^\prime+60j^{\prime 2}+32j^{\prime 3}\big)}{384\,n^{3/2}} \nonumber\\ &\qquad\qquad-\frac{\big((1+2j^\prime)^2\log(4\pi)-7+16j^\prime-8j^{\prime 2}\big)^3}{3072\,n^{3/2}} \nonumber\\ &\qquad\qquad+\frac{32+3\big((1+2j^\prime)^2\log(4\pi)-7+16j^\prime-8j^{\prime 2}\big)}{12}\,n^{3/2}\zeta(3)\Bigg]+\mathcal{O}\!\left(k^{-2}\right)\Bigg\} \ , \nonumber
\end{align}
and
\begin{align} \label{eq:d-expansion-iii}
&D_k\left(1,1+j^\prime,j\right) = -\frac{(nk)^{\frac54+j^\prime}\,(4\pi)^{-\sqrt{nk}}}{\pi^{2+j^\prime}\,(2j^\prime)!\,\sin\!\big(\pi(j-j^\prime)\big)}\Bigg\{1-\frac{(1+2j^\prime)^2\log(4\pi)+1-8j^{\prime 2}}{8\sqrt{nk}} \nonumber\\
&+\frac{1}{k}\left[\frac{3\big((1+2j^\prime)^2\log(4\pi)+1-8j^{\prime 2}\big)^2+8\big(3+28j^\prime+60j^{\prime 2}+32j^{\prime 3}\big)}{384\,n}-2n^2\zeta(3)\right] \nonumber\\
&+\frac{1}{k^{3/2}}\Bigg[\frac{3(1+2j^\prime)^4\log(4\pi)+8\big(1+3j^\prime-7j^{\prime 2}-24j^{\prime 3}-16j^{\prime 4}\big)}{384\,n^{3/2}} \\
&-\frac{\splitfrac
  {8\big((1+2j^\prime)^2\log(4\pi)+1-8j^{\prime 2}\big)\big(3+28j^\prime+60j^{\prime 2}+32j^{\prime 3}\big)}
  {+\big((1+2j^\prime)^2\log(4\pi)+1-8j^{\prime 2}\big)^3}}{3072\,n^{3/2}} \nonumber\\
&+\frac{32+3\big((1+2j^\prime)^2\log(4\pi)+1-8j^{\prime 2}\big)}{12}\,n^{3/2}\zeta(3)\Bigg]+\mathcal{O}\!\left(k^{-2}\right)\Bigg\} \ , \nonumber
\end{align}
where
\begin{equation}
      j=\frac{1}{2} \left(1+\sqrt{(1+2j^\prime)^2+4nk}\right) \ .
\end{equation}
Here we have kept $n\geq 1$ and $j^\prime$ fixed while $k\to \infty$ and in \eqref{eq:d-expansion-ii} we additionally assume that $j^\prime\geq \frac{1}{2}$.

\subsection{Correlation functions of $\mathfrak{su}(2)_{k-2}$ primaries} \label{app:su2}
In our computations, the following $2$ and $3$-pt functions in $\mathfrak{su}(2)_{k-2}$ WZW model appear:
\begin{subequations}
      \begin{equation}
            \langle V(\ket{j^\prime_1,j^\prime_1}\overline{\ket{j_1^\prime,j^\prime_1}};y_1,\bar{y}_1;z_1,\bar{z}_1) V(\ket{j^\prime_2,j^\prime_2}\overline{\ket{j^\prime_2,j^\prime_2}};y_2,\bar{y}_2;z_2,\bar{z}_2) \rangle \ ,
      \end{equation}
      \begin{align}
            \langle V(\ket{j^\prime_1,j^\prime_1}\overline{\ket{j^\prime_1,j_1^\prime}};y_1,\bar{y}_1;z_1,\bar{z}_1) V(\ket{j^\prime_2,j^\prime_2}\overline{\ket{j^\prime_2,j^\prime_2}}&;y_2,\bar{y}_2;z_2,\bar{z}_2) \\ &V(\ket{j^\prime_3,j^\prime_3}\overline{\ket{j^\prime_3,j^\prime_3}};y_3,\bar{y}_3;z_3,\bar{z}_3) \rangle \ .\nonumber
      \end{align}
\end{subequations}
The $y$-basis here is defined similar to \eqref{eq:x-basis} as follows:
\begin{equation} \label{eq:y-basis}
	V(\ket{\Psi};y,\bar{y};z,\bar{z}) = e^{y K^-_0+\bar{y} \bar{K}^-_0} e^{z L_{-1} + \bar{z} \bar{L}_{-1}} V(\ket{\Psi};0,0;0,0) e^{-z L_{-1}- \bar{z} \bar{L}_{-1}} e^{-y K^-_0-\bar{y} \bar{K}^-_0} \ ,
\end{equation}
where $K^a$ are given in \eqref{eq:coupled-currents}. These correlators have been computed in \cite{Zamolodchikov:1986bd,Dotsenko:1990zb} (also see eq.~(83) of \cite{Gaberdiel:2007vu}). The $2$-pt function is normalized as
\begin{align} \label{eq:su-2-pt}
      \langle V(\ket{j^\prime_1,j^\prime_1}\overline{\ket{j_1^\prime,j^\prime_1}};y_1,\bar{y}_1;z_1,\bar{z}_1) & V(\ket{j^\prime_2,j^\prime_2}\overline{\ket{j^\prime_2,j^\prime_2}};y_2,\bar{y}_2;z_2,\bar{z}_2) \rangle \\&= \delta_{j^\prime_1,j^\prime_2} |y_1-y_2|^{4j^\prime_1} |z_1-z_2|^{-\frac{4j^\prime_1(j^\prime_1+1)}{k}} \ . \nonumber
\end{align}
For the $3$-pt function we have
\begin{align} \label{eq:s3-primaries}
      \langle V(\ket{j^\prime_1,j^\prime_1}\overline{\ket{j^\prime_1,j_1^\prime}};y_1,\bar{y}_1;z_1,\bar{z}_1) &V(\ket{j^\prime_2,j^\prime_2}\overline{\ket{j^\prime_2,j^\prime_2}};y_2,\bar{y}_2;z_2,\bar{z}_2) \nonumber \\
      &V(\ket{j^\prime_3,j^\prime_3}\overline{\ket{j^\prime_3,j^\prime_3}};y_3,\bar{y}_3;z_3,\bar{z}_3) \rangle \\
      &= f_{\text{WS}}(\{z_i\}_{i=1}^3) f_{\text{ST}}(\{y_i\}_{i=1}^3) C^\prime_k(j^\prime_1,j^\prime_2,j^\prime_3) \nonumber \ ,
\end{align}
where $f_{\text{WS}}$ and $f_{\text{ST}}$ are defined in \eqref{eq:def-f-ws-st} via
\begin{equation} \label{eq:su2-delta-h}
	\Delta^{\text{WS}}_i = \frac{j^\prime_i(j^\prime_i+1)}{k} \ , \quad h_i = -j^\prime_i \ .
\end{equation}
Moreover, we have\footnote{In this formula, it is assumed that $j^\prime_i$ lie inside the allowed spins arising from tensor products of the other two spins.}
\begin{align} \label{eq:su2-structure-constant}
      C^\prime_k(j^\prime_1,j^\prime_2,j^\prime_3) &= \sqrt{\frac{\gamma(\frac{1}{k})}{\gamma(\frac{2j^\prime_1+1}{k})\,\gamma(\frac{2j^\prime_2+1}{k})\,\gamma(\frac{2j^\prime_3+1}{k})}} \\ &
      \times \frac{P_k(j^\prime_1+j^\prime_2+j^\prime_3+1)\,P_k(j^\prime_1+j^\prime_2-j^\prime_3)\,P_k(j^\prime_2+j^\prime_3-j^\prime_1)\,P_k(j^\prime_3+j^\prime_1-j^\prime_2)}{P_k(2j^\prime_1)\,P_k(2j^\prime_2)\,P_k(2j^\prime_3)} \ , \nonumber
\end{align}
where $\gamma(x)$ is defined in eq.~\eqref{eq:little-gamma-x} and
\begin{equation}
      P_k(m) = \prod_{i=1}^{m}\gamma \left(\frac{i}{k}\right) \ , \quad P_k(0) = 1 \ .
\end{equation}
We note that in particular, $C^\prime_k(j^\prime,j^\prime,0)=1$, which is consistent with the normalization of the $2$-pt function in \eqref{eq:su-2-pt}. As we have the $2$- and $3$-pt function in the $y$-basis defined in \eqref{eq:y-basis}, we can read the correlation functions of states in a given representation directly. More specifically, the $y$-basis is a finite sum over the variable $y$ and gives
\begin{equation} \label{eq:y-to-m}
	V(\ket{j^\prime,j^\prime};y;z) = \sum_{i=0}^{2j^\prime} \binom{2j^\prime}{i}\, y^{i}\, V(\ket{j^\prime,j^\prime-i};z) \ ,
\end{equation}
and similarly for the right-moving sector. We will refer to this as the $m^\prime$-basis for $\text{S}^3$ where the corresponding correlators can be read off from eqs.~\eqref{eq:su-2-pt} and \eqref{eq:s3-primaries}. For the $2$-pt function, we get
\begin{align} \label{eq:su-2-pt-m}
	\langle V(\ket{j^\prime_1,m^\prime_1}\overline{\ket{j^\prime_1,\bar{m}^\prime_1}};z_1,\bar{z}_1) &V(\ket{j^\prime_2,m^\prime_2}\overline{\ket{j^\prime_2,\bar{m}^\prime_2}};z_2,\bar{z}_2) \rangle
	\\&= \delta_{j^\prime_1,j^\prime_2}\,\delta_{m^\prime_1+m^\prime_2,0}\,\delta_{\bar{m}^\prime_1+\bar{m}^\prime_2,0}
	\frac{(-1)^{j^\prime_1+m^\prime_1}}{\binom{2j^\prime_1}{j^\prime_1+m^\prime_1}}\,\frac{(-1)^{j^\prime_1+\bar{m}^\prime_1}}{\binom{2j^\prime_1}{j^\prime_1+\bar{m}^\prime_1}}\; |z_1-z_2|^{-\frac{4j^\prime_1(j^\prime_1+1)}{k}} \ . \nonumber
\end{align}
For the $3$-pt function, we find\footnote{We have normalized our vertex operators in the $y$-basis, see eqs.~\eqref{eq:su-2-pt}, \eqref{eq:s3-primaries} and \eqref{eq:y-to-m}, and consequently, the $m^\prime$-basis $2$-pt function is normalized as in \eqref{eq:su-2-pt-m}. The normalized OPE coefficients are not sensitive to such conventions.}
\begin{align} \label{eq:su-3-pt-m}
	\Big\langle \prod_{i=1}^{3} V(\ket{j^\prime_i,m^\prime_i}\overline{\ket{j^\prime_i,\bar{m}^\prime_i}};z_i,\bar{z}_i) \Big\rangle
	&= \delta_{\sum_i m^\prime_i,0}\,\delta_{\sum_i \bar{m}^\prime_i,0}
	f_{\text{WS}}(\{z_i\}_{i=1}^3) \\& \times C^\prime_k(j^\prime_1,j^\prime_2,j^\prime_3)\,
	\mathcal{W}_{\mathrm{S}^3}(j^\prime_i;m^\prime_i)\,\mathcal{W}_{\mathrm{S}^3}(j^\prime_i;\bar{m}^\prime_i) \ , \nonumber
\end{align}
where
\begin{equation} \label{eq:su2-W}
	\mathcal{W}_{\mathrm{S}^3}(j^\prime_i;m^\prime_i) = 
	\sum_{a}\frac{(-1)^{j^\prime_1+j^\prime_2-m^\prime_3-a}}{\binom{2j^\prime_1}{j^\prime_1-m^\prime_1}\binom{2j^\prime_2}{j^\prime_2-m^\prime_2}\binom{2j^\prime_3}{j^\prime_3-m^\prime_3}} \,
	\binom{j^\prime_{12}}{a}\binom{j^\prime_{13}}{j^\prime_1-m^\prime_1-a}\binom{j^\prime_{23}}{j^\prime_3-j^\prime_1-m^\prime_2+a} \ ,
\end{equation}
and
\begin{equation} \label{eq:su2-W-range}
	\max(0,\; j^\prime_2-j^\prime_3-m^\prime_1,\; j^\prime_1-j^\prime_3+m^\prime_2)
	\leq a \leq
	\min(j^\prime_1+j^\prime_2-j^\prime_3, j^\prime_1-m^\prime_1,j^\prime_2+m^\prime_2) \ ,
\end{equation}
together with $j^\prime_{12}=j^\prime_1+j^\prime_2-j^\prime_3$, $j^\prime_{13}=j^\prime_1+j^\prime_3-j^\prime_2$ and $j^\prime_{23}=j^\prime_2+j^\prime_3-j^\prime_1$.

\subsection{Half-BPS correlation functions from the world-sheet} \label{app:ws-half-bps-corr}
In this section, we briefly review the computation performed in \cite{Gaberdiel:2007vu} in order to fix $\alpha(k)$ in \eqref{eq:alpha-k}. In particular, we consider
\begin{equation} \label{eq:half-bps-3-pt-form}
      C_{j^\prime_1,j^\prime_2,j^\prime_3} = \alpha(k) \times \frac{\langle [\xi_0 \bar{\xi}_0 V_1](0,0;0,0) [P_+ \bar{P}_+ V_2](1,1;1,1) V_3(\infty,\infty;\infty,\infty)\rangle}{\sqrt{\prod_{i=1}^{3} \braket{V_i|V_i}_{\text{boundary}}}} \ ,
\end{equation}
where
\begin{subequations}
\begin{equation}
      V_i = \mathcal{W}_{2j^\prime_i,m^\prime_i,\bar{m}^\prime_i} \ ,
\end{equation}
and
\begin{equation} \label{eq:1/2-bps-choice-mprime_i}
      m^\prime_1=\bar{m}^\prime_1=j^\prime_3-j^\prime_2 \ , \quad m^\prime_2=\bar{m}^\prime_2=j^\prime_2 \ , \quad m^\prime_3=\bar{m}^\prime_3=-j^\prime_3 \ ,
\end{equation}
\end{subequations}
see eq.~\eqref{eq:half-bps}. First, the $2$-pt function calculation, see eq.~\eqref{eq:2pt-bdy}, gives
\begin{equation} \label{eq:half-bps-2-pt}
      \braket{V_i|V_i}_{\text{boundary}} = \frac{(1+2j^\prime_i)\, k^2\, B_k(1+j^\prime_i)}{\binom{2j^\prime_i}{j^\prime_i+m^\prime_i}\binom{2j^\prime_i}{j^\prime_i+\bar{m}^\prime_i}} \ .
\end{equation}
The $3$-pt function computation needs
\begin{equation} \label{eq:w-w-p=0}
      P_+ \bar{P}_+ \mathcal{W}_{2j^\prime_2,j^\prime_2,j^\prime_2}(x,\bar{x};z,\bar{z}) = c \, \bar{c} \, V(\ket{\mathcal{W}^+_{2j^\prime_2,j^\prime_2,j^\prime_2}} \overline{\ket{\mathcal{W}^+_{2j^\prime_2,j^\prime_2,j^\prime_2}}};x,\bar{x};z,\bar{z}) + (\cdots) \ ,
\end{equation}
where
\begin{align}
      \ket{\mathcal{W}^+_{2j^\prime_2,j^\prime_2,j^\prime_2}}  &= G^{\text{tot}}_{-\frac12}\, \psi^-_{-\frac12} \ket{j^\prime_2+1,j^\prime_2+1}\ket{j^\prime_2,j^\prime_2} \nonumber \\
      &= \mathcal{J}^-_{-1} \ket{j^\prime_2+1,j^\prime_2+1}\ket{j^\prime_2,j^\prime_2}
      + \frac{2j^\prime_2}{k} \left( \psi^-_{-\frac12}\psi^3_{-\frac12} + \chi^3_{-\frac12}\psi^-_{-\frac12} \right) \ket{j^\prime_2+1,j^\prime_2+1}\ket{j^\prime_2,j^\prime_2} \nonumber \\
      &\qquad + \frac{2j^\prime_2}{k}\, \chi^+_{-\frac12}\psi^-_{-\frac12} \ket{j^\prime_2+1,j^\prime_2+1}\ket{j^\prime_2,j^\prime_2-1} \ ,
\end{align}
and similarly for $\overline{\ket{\mathcal{W}^+_{2j^\prime_2,j^\prime_2,j^\prime_2}}}$. Here `$\cdots$' is the term that is obtained from $Q^{(2)}$ in \eqref{eq:brst-q1-q2}, which does not contribute to the $3$-pt function.\footnote{The $Q^{(0)}$ contribution is zero.} In the $3$-pt function considered here, $V_1$ and $V_3$ do not contain $\chi^a$ and therefore the terms involving them do not contribute. Similar formulas can be obtained more generally for $\mathcal{W}_{2j^\prime_2,m^\prime_2,\bar{m}^\prime_2}$. In fact, for the calculations done in Sections~\ref{sec:ope-i} and~\ref{sec:ope-ii}, we also need $\mathcal{W}_{p,-\frac{p}{2},-\frac{p}{2}}$ and $\mathcal{X}_{p,-\frac{p}{2},-\frac{p}{2}}$ at picture $P=0$. Similar to \eqref{eq:w-w-p=0}, we have ($p=1+2j^\prime$)
\begin{subequations} \label{eq:picture-raised-W-full}
\begin{equation} \label{eq:picture-raised-W}
P_+ \bar{P}_+ \mathcal{W}_{p,-\frac{p}{2},-\frac{p}{2}}(x,\bar{x};z,\bar{z}) = c \, \bar{c} \, V\Big(\ket{\mathcal{W}^+_{p,-\frac{p}{2},-\frac{p}{2}}} \overline{\ket{\mathcal{W}^+_{p,-\frac{p}{2},-\frac{p}{2}}}};x,\bar{x};z,\bar{z}\Big) + (\cdots) \ ,
\end{equation}
where
\begin{align} \label{eq:picture-raised-W-state}
\ket{\mathcal{W}^+_{p,-\frac{p}{2},-\frac{p}{2}}} &= G^{\text{tot}}_{-\frac{1}{2}} \, \psi^-_{-\frac{1}{2}} \ket{j^\prime+\tfrac{3}{2},j^\prime+\tfrac{3}{2}}\ket{j^\prime+\tfrac{1}{2},-j^\prime-\tfrac{1}{2}} \nonumber\\ &= \left[\mathcal{J}^-_{-1}+\frac{2j^\prime+1}{k}\left(\psi^-_{-\frac{1}{2}}\psi^3_{-\frac{1}{2}}-\chi^3_{-\frac{1}{2}}\psi^-_{-\frac{1}{2}}\right)\right]\ket{j^\prime+\tfrac{3}{2},j^\prime+\tfrac{3}{2}}\ket{j^\prime+\tfrac{1}{2},-j^\prime-\tfrac{1}{2}} \nonumber\\ &\quad+\frac{2j^\prime+1}{k}\,\chi^-_{-\frac{1}{2}}\psi^-_{-\frac{1}{2}}\ket{j^\prime+\tfrac{3}{2},j^\prime+\tfrac{3}{2}}\ket{j^\prime+\tfrac{1}{2},-j^\prime+\tfrac{1}{2}} \ .
\end{align}
\end{subequations}
We also have
\begin{subequations} \label{eq:picture-raised-X-full}
\begin{equation} \label{eq:picture-raised-X}
P_+ \bar{P}_+ \mathcal{X}_{p,-\frac{p}{2},-\frac{p}{2}}(x,\bar{x};z,\bar{z}) = c \, \bar{c} \, V\Big(\ket{\mathcal{X}^+_{p,-\frac{p}{2},-\frac{p}{2}}} \overline{\ket{\mathcal{X}^+_{p,-\frac{p}{2},-\frac{p}{2}}}};x,\bar{x};z,\bar{z}\Big) + (\cdots) \ ,
\end{equation}
where
\begin{align} \label{eq:picture-raised-X-state}
\ket{\mathcal{X}^+_{p,-\frac{p}{2},-\frac{p}{2}}} &= -G^{\text{tot}}_{-\frac{1}{2}} \, \chi^-_{-\frac{1}{2}} \ket{j^\prime+\tfrac{1}{2},j^\prime+\tfrac{1}{2}}\ket{j^\prime-\tfrac{1}{2},-j^\prime+\tfrac{1}{2}} \nonumber\\ &= -\left[\mathcal{K}^-_{-1}+\frac{2j^\prime+1}{k}\left(\chi^-_{-\frac{1}{2}}\chi^3_{-\frac{1}{2}}+\chi^-_{-\frac{1}{2}}\psi^3_{-\frac{1}{2}}\right)\right]\ket{j^\prime+\tfrac{1}{2},j^\prime+\tfrac{1}{2}}\ket{j^\prime-\tfrac{1}{2},-j^\prime+\tfrac{1}{2}} \nonumber\\ &\quad+\frac{2j^\prime+1}{k}\,\chi^-_{-\frac{1}{2}}\psi^-_{-\frac{1}{2}}\ket{j^\prime+\tfrac{1}{2},j^\prime+\tfrac{3}{2}}\ket{j^\prime-\tfrac{1}{2},-j^\prime+\tfrac{1}{2}} \ .
\end{align}
\end{subequations}
In both cases, the right-moving states are similar and as before, `$\cdots$' denotes the terms arising from $Q^{(2)}$ or $\bar{Q}^{(2)}$ which do not contribute to the $3$-pt functions considered in this paper.

Given appropriate vertex operators, one can then apply standard Ward identities to reduce the $3$-pt function in \eqref{eq:half-bps-3-pt-form} to $3$-pt functions of primaries considered in the previous sections, see Section~\ref{sec:2and3pt-results}. Using \texttt{Mathematica} for recursively applying these Ward identities, we obtain
\begin{align} \label{eq:half-bps-3-pt-ws}
      &\langle [\xi_0 \bar{\xi}_0 V_1](0,0;0,0) [P_+ \bar{P}_+ V_2](1,1;1,1) V_3(\infty,\infty;\infty,\infty)\rangle \\
      &\qquad = (1 + j^\prime_1 + j^\prime_2 + j^\prime_3)^2\, k^2\, D_k\!\left(1+j^\prime_1,1+j^\prime_2,1+j^\prime_3\right)
      C^\prime_k(j^\prime_1,j^\prime_2,j^\prime_3)\,
      \mathcal{W}_{\mathrm{S}^3}(j^\prime_i;m^\prime_i)\,\mathcal{W}_{\mathrm{S}^3}(j^\prime_i;\bar{m}^\prime_i) \ , \nonumber 
\end{align}
see eqs.~\eqref{eq:sl2-d}, \eqref{eq:su2-structure-constant}, \eqref{eq:su2-W} and \eqref{eq:1/2-bps-choice-mprime_i}. Substituting the $2$-pt and $3$-pt functions into \eqref{eq:half-bps-3-pt-form}, as shown in \cite{Gaberdiel:2007vu}, we get
\begin{align} \label{eq:half-bps-3-pt-result}
      C_{j^\prime_1,j^\prime_2,j^\prime_3} = \frac{\alpha(k)}{2\pi k} \times \frac{(1 + j^\prime_1 + j^\prime_2 + j^\prime_3)^2}{\sqrt{\prod_{i=1}^{3} (1+2j^\prime_i)}}\; \frac{\Gamma(j^\prime_{13}+1)\,\Gamma(j^\prime_{12}+1)}{\Gamma(2j^\prime_1+1)} \ .
\end{align}
Here we have explicitly used that (see eq.~(62) \cite{Gaberdiel:2007vu})
\begin{equation} \label{eq:sl2-su2-identity}
      2\pi\, D_k\!\left(1+j^\prime_1,1+j^\prime_2,1+j^\prime_3\right) C^\prime_k(j^\prime_1,j^\prime_2,j^\prime_3) = \sqrt{\prod_{i=1}^{3} B_k(1+j^\prime_i)} \ ,
\end{equation}
which holds given $\nu$ in \eqref{eq:little-gamma-x}.\footnote{We note that we have dropped the overall $N^{-\frac{1}{2}}$ factor out of the correlation functions with respect to \cite{Gaberdiel:2007vu}.} Comparing \eqref{eq:half-bps-3-pt-result} with eq.~(13) of \cite{Gaberdiel:2007vu} (see \cite{Lunin:2000yv,Lunin:2001pw,Dabholkar:2007ey}) we see that the $3$-pt function agrees with the symmetric orbifold computation provided that $\alpha(k)=2\pi k$, as in \eqref{eq:alpha-k}.

\section{Highest transcendental weight from the pure spinor formalism}
\label{apd:high-classical}

\subsection{Highest weight contributions}\label{app:highest-weight}

In~\cite{Alday:2026pij}, the authors computed the contribution of highest transcendental weight to the AdS Virasoro--Shapiro amplitude directly from the worldsheet, using the pure spinor formalism on $\text{AdS}_5\times\text{S}^5$. The essential idea is that the highest-weight contribution relies on the bosonic part of the worldsheet action. The result was also checked for several other backgrounds supported by pure RR flux, in particular for the first curvature correction to the dilaton amplitude in $\text{AdS}_3\times\text{S}^3\times\text{M}_4$. In this appendix, we check our bootstrap result against it for general KK charges at first curvature order and extend the bosonic computation to backgrounds with NSNS flux.

\paragraph{Highest weight RR contribution.}

Let us first recall the main result of~\cite{Alday:2026pij}. The four external states considered in the pure spinor formalism are half-BPS supergravity states. Remarkably, for computing the contribution of highest transcendental weight, the dependence on the external polarizations can be factored out, and the computation reduces to that of the curvature corrections to the Koba--Nielsen factor in the bosonic AdS sigma model, along the lines of Section~\ref{sec:soft-insertions}. After the Mellin and Borel transforms, these contributions exponentiate. In particular, for four punctures at $(0,z,1,\infty)$, the result takes the form
\beq\label{eq:ah-exponentiation}
 \cA^+(S,T)=\cK(S,T)\int_{\mathbb C}
 \frac{\rmd^2z}{|z|^{2S+2}|1-z|^{2T+2}}
 \exp\left[\frac{\alpha'}{R^2_{\rm AdS}}\cC_{\rm ws}(S,T;z,\bar z)\right]\, ,
\eeq
up to contributions of lower transcendental weight in the integrand at
each order. The flat-space kinematic prefactor follows from~\eqref{eq:ads-s-flat} and is given by 
\bes
 \cK(S,T)=-\sqrt{p_1p_2p_3p_4}\,
 \frac{C_sTU+C_tSU+C_uST}{U^2}\, .
\ees
The weight-three function is
\beq\label{eq:ah-cws}
\begin{aligned}
 \cC_{\rm ws}(S,T;z,\bar z)
 ={}&S^2\left[\cL_{000}-\frac12(\cL_{001}+\cL_{100})\right]\\
 &+T^2\left[\cL_{111}-\frac12(\cL_{011}+\cL_{110})\right]\\
 &+SU\cL_{010}+TU\cL_{101}+2S^2\zeta(3)\, ,
\end{aligned}
\eeq
where $U=-S-T$ and $\cL_W\equiv\cL_W(z,\bar z)$. This result holds for arbitrary $z,\bar z$.

Decomposing the worldsheet integrand by transcendental weight is ambiguous, as the integrand is defined only up to total derivatives. In~\cite{Alday:2026pij}, a convenient representation is obtained by eliminating spurious poles in the Mandelstam variables via integration by parts. Because each worldsheet derivative acting on an SVMPL lowers its weight by one, this procedure generates terms of lower transcendental weight. The result above captures the highest-weight contribution, of weight $3k$ at order $(\alpha'/R^2_{\rm AdS})^k$, in a representation where the correction to the Koba--Nielsen factor is polynomial in $S,T$.

\paragraph{Highest weight NSNS contribution.}

Let us now generalize the computation of~\cite{Alday:2026pij} to the NSNS
case. We expand the bosonic worldsheet fields around a constant zero-mode point $X$ in $\text{AdS}_3$,
\bes
 X(u)=X+\xi(u)+\cdots\, ,\qquad
 X^2=-R_{\rm AdS}^2\, ,\qquad X\cdot\xi(u)=0\, .
\ees
We first compute the fluctuation $\xi(u)$ at fixed $X$ and then integrate over the bulk point $X$. In Fock--Schwinger gauge, we have $B_{ab}(\xi)=\frac13H_{cab}\xi^c+\cdots$, with $H_{abc}=-2q\epsilon_{abc}/R_{\rm AdS}$. Consequently, the $B$-field part of the worldsheet action generates the cubic interaction
\beq\label{eq:ah-cubic}
 S_3^{(B)}=-\frac{2q}{3\alpha'R_{\rm AdS}}\int\rmd^2u\,
 \epsilon_{abc}\xi^a\partial\xi^b\bar\partial\xi^c\, .
\eeq
This interaction is of order $1/R_{\rm AdS}$. More precisely, after rescaling the fluctuations by $\sqrt{\alpha'}$, we can compare it with the quartic RR interaction,
\beq\label{eq:ah-curvature-orders}
 S_3^{(B)}=\cO\left(q\frac{\sqrt{\alpha'}}{R_{\rm AdS}}\right)\, ,
 \qquad
 S_4^{(G)}=\cO\left(\frac{\alpha'}{R_{\rm AdS}^2}\right)\, .
\eeq
Hence, at the order we are interested in, we need to consider two cubic insertions. Since the cubic interaction \eqref{eq:ah-cubic} has precisely the same form as the $B$-field insertion in~\eqref{eq:soft-H}, the counting of transcendental weights discussed in Section~\ref{sec:ansatz} applies directly. In particular, the highest-weight contribution comes from the contractions shown in Figure~\ref{fig:two-H-wick}(a), for which the two integrals factorize.

We therefore start by evaluating one cubic insertion.  
Following~\cite{Alday:2026pij}, we consider four punctures at $z_i$ with momenta $\hat k_i$, where the factor of $\ii$ in the plane-wave convention of Section~\ref{sec:ansatz} is absorbed into the momenta, $\hat k_i=\ii k_i/\sqrt{\alpha'}$. In the original normalization of $\xi$, the leading-order propagator is
\bes
 \langle\xi^a(u)\xi^b(v)\rangle_0
 =-\frac{\alpha'}{2}\eta^{ab}\log|u-v|^2\, .
\ees
For $K=\prod_{i=1}^4 :\!e^{\hat k_i\cdot\xi(z_i)}\!:$, we thus obtain
\bes
 \frac{\langle\xi^a(u)K\rangle_0}{\langle K\rangle_0}
 =-\frac{\alpha'}{2}\sum_i \hat k_i^a\log|u-z_i|^2\, .
\ees
We can now evaluate the correction to the Koba--Nielsen factor due to the cubic interaction. For the four punctures at $(0,z,1,\infty)$, the three cyclic permutations give identical contributions upon integration by parts. Using the integral in~\eqref{eq:soft-P2}, we obtain
\beq\label{eq:ah-w3}
 W_3\equiv-\frac{\langle S_3^{(B)}K\rangle_0}{\langle K\rangle_0}
 =\frac{q\alpha'^2}{4R_{\rm AdS}}
 \epsilon_{abc}\hat k_1^a\hat k_2^b\hat k_3^c\,P_2(z,\bar z)\, .
\eeq

Expanding $e^{-S_3^{(B)}}$ to second order, the term in which all six fields contract with the external vertices factorizes and gives $\tfrac12 W_3^2$. Since the two insertions already carry a factor of $\alpha'/R_{\rm AdS}^2$, it suffices to consider the leading-order Mellin and Borel transforms~\cite{Alday:2026pij}. With $\hat k_i^2\to0$ and $(\hat k_1\cdot \hat k_2,\hat k_2\cdot \hat k_3,\hat k_1\cdot \hat k_3)\to2(S,T,U)/\alpha'$, we find
\beq\label{eq:ah-gram}
 \left(\epsilon_{abc}\hat k_1^a\hat k_2^b\hat k_3^c\right)^2
 =-\det_{1\leq i,j\leq3}(\hat k_i\cdot \hat k_j)
 \longrightarrow-\frac{16STU}{\alpha'^3}\, .
\eeq
At order $\alpha'/R_{\rm AdS}^2$ and weight four, we thus obtain
\beq\label{eq:ah-nsns-weight-four}
 \cC_{1,4}^{\mathrm{NSNS},[4]}
 =-\frac{q^2}{2}STU\,P_2(z,\bar z)^2\, .
\eeq
This reproduces the dependence on $P_2$ anticipated by the soft-insertion argument in Section~\ref{sec:ansatz} and fixes its coefficient. In the following subsection we compare~\eqref{eq:ah-cws} and \eqref{eq:ah-nsns-weight-four} with the results of our worldsheet bootstrap.

\subsection{Comparison with the worldsheet bootstrap}\label{app:bootstrap-comparison}

Let us now compare the results of the previous subsection with the maximal weight part of the first curvature correction $\cA^{(1)}$ obtained from the worldsheet bootstrap in Section~\ref{sec:ansatz}.

\paragraph{Integration by parts.}

Following~\cite{Alday:2026pij}, we first use integration by parts to bring the worldsheet integrand into a suitable form without spurious poles. Recall that after the change of variables discussed in Section~\ref{sec:ws-crossing}, the three crossing sums
\eqref{eq:ws-tot-singlet}, \eqref{eq:ws-tot-mixed} and
\eqref{eq:ws-tot-vectors} take the form
\bes
 \cG_{\rm tot}=\cG_{ST}+|1-z|^2\cG_{SU}+|z|^2\cG_{UT}\, .
\ees
The subscripts indicate that the corresponding functions are evaluated at
\bes
 (S,T,z)\, ,\qquad
 \left(S,U,\frac{z}{z-1}\right)\, ,\qquad
 \left(U,T,\frac1z\right)\, ,
\ees
respectively, with the KK variables and flavor indices permuted accordingly.

Introducing the notation
\beq
 \mu(z,\bar z)=|z|^{-2S-2}|1-z|^{-2T-2}\, ,\qquad
 D_z=z(1-z)\partial_z\, ,\qquad
 D_{\bar z}=\bar z(1-\bar z)\partial_{\bar z}\, ,
\eeq
we have
\beq
 \partial_z\big[z(1-z)\mu(z,\bar z)\big]=-(S+Uz)\mu(z,\bar z)\, .
\eeq
Integrating by parts gives
\beq
 UzF\simeq-SF+D_zF\, ,\qquad
 U(1-z)F\simeq-TF-D_zF\, ,
\eeq
where $\simeq$ denotes equality upon integration against the measure $\rmd^2z\,\mu(z,\bar z)$. Similar relations hold for $\bar z$. Applying these identities to the two crossed terms, we obtain
\beq\label{eq:ah-ibp}
\begin{aligned}
 U^2\cG_{\rm tot}\simeq{}&
 U^2\cG_{ST}+T^2\cG_{SU}+S^2\cG_{UT}\\
 &+(D_z+D_{\bar z})\big(T\cG_{SU}-S\cG_{UT}\big)\\
 &+D_zD_{\bar z}\big(\cG_{SU}+\cG_{UT}\big)\, .
\end{aligned}
\eeq
Since each derivative acting on an SVMPL lowers its transcendental weight by one, only the first line of~\eqref{eq:ah-ibp} contributes at highest weight. We thus retain weight three at order $q^0$ and weight four at order $q^2$, and define
\beq \label{eq:ah-highest-sum}
 \widehat{\cG}=U^2\cG_{ST}+T^2\cG_{SU}+S^2\cG_{UT}\, .
\eeq

\paragraph{Comparison with the bootstrap.}

We now evaluate~\eqref{eq:ah-highest-sum} using the results of Sections~\ref{sec:solving-strategy}--\ref{sec:ws-mixed}. We suppress the KK charges in the following table and give the coefficients of $\delta^{IJ}$ and $\delta^{IJ}\delta^{KL}$ in the second and third rows, respectively.
\beq
\begin{array}{c|ccc}
\hline
 \text{Correlator} & \cG_{ST} & \cG_{SU} & \cG_{UT}\\
\hline
 \langle\cO\cO\cO\cO\rangle
 & \cG & \cG & \cG\\
 \langle\cO\cO\cO^I\cO^J\rangle
 & \cG_1^{\rm mix} & \cG_1^{\rm mix} & \cG_3^{\rm mix}\\
 \langle\cO^I\cO^J\cO^K\cO^L\rangle
 & \cG_s & \cG_s & \cG_u\\
\hline
\end{array}
\eeq
Using the crossing relations of the SVMPLs, we express all three terms in~\eqref{eq:ah-highest-sum} in terms of functions of $z,\bar z$. For instance, substituting~\eqref{eq:ws-scalar-seed} for $\langle\cO\cO\cO\cO\rangle$, the contribution proportional to $q^2$ simplifies to
\bes
\begin{aligned}
 \left.\widehat{\cG}\right|_{q^2}
 =-\frac{q^2}{4}\hat\sigma_2 STU
 \big(\cL_{0011}^s-\cL_{0110}^s\big)=-\frac{q^2}{8}\hat\sigma_2 STU\,P_2(z,\bar z)^2\, ,
\end{aligned}
\ees
where we used the shuffle identity $P_2(z,\bar z)^2=2(\cL_{0011}^s-\cL_{0110}^s)$.

Repeating the calculation for~\eqref{eq:ws-mixed-result} and~\eqref{eq:ws-vector-result}, restoring the flavor factors and including the pure RR contribution, we find for arbitrary KK charges
\beq\label{eq:ah-bootstrap-match}
\begin{aligned}
 \widehat{\cG}
 &=\frac{\hat\sigma_2}{4}\,\cF\, ,\\[2pt]
 \widehat{\cG}_{\rm mix}^{IJ}
 &=-\frac{TU}{2}\delta^{IJ}\,\cF\, ,\\[2pt]
 \widehat{\cG}^{IJKL}
 &=-\frac12\big(TU\delta^{IJ}\delta^{KL}
 +SU\delta^{IL}\delta^{JK}
 +ST\delta^{IK}\delta^{JL}\big)\cF\, ,
\end{aligned}
\eeq
where
\beq\label{eq:ah-universal}
 \cF(S,T;z,\bar z)
 =\underbrace{\cC_{\rm ws}(S,T;z,\bar z)}_{\text{weight }3}
 -\underbrace{\frac{q^2}{2}STU\,P_2(z,\bar z)^2}_{\text{weight }4}\, .
\eeq
In particular, all dependence on $\Sigma,m_s,m_t$ cancels in \eqref{eq:ah-bootstrap-match}. Combining the flavor structures in~\eqref{eq:ah-bootstrap-match},
we obtain
\beq
 \widehat{\cG}
 =-\frac12\big(C_sTU+C_tSU+C_uST\big)
 \left(\cC_{\rm ws}-\frac{q^2}{2}STU\,P_2(z,\bar z)^2\right)\, .
\eeq
Restoring the overall normalization in~\eqref{eq:ws-insertion} and dividing by $U^2$ as in~\eqref{eq:ah-ibp}, we find
\bes
 \frac{2\sqrt{p_1p_2p_3p_4}}{U^2}\widehat{\cG}
 =\cK(S,T)\cF(S,T;z,\bar z)\, ,
\ees
in precise agreement with~\eqref{eq:ah-cws} and~\eqref{eq:ah-nsns-weight-four}.

\subsection{High-energy limit}\label{app:ah-high-energy}

Let us now consider the high-energy limit discussed in Section~\ref{sec:high}.

\paragraph{RR case.}

In the pure RR case, the result follows immediately from Appendix~\ref{app:highest-weight} by evaluating the weight-three contribution~\eqref{eq:ah-cws} at the saddle point,
\beq
 W_0=\cC_{\rm ws}(S,T;z=z_0,\zb=z_0)\, ,\qquad z_0=\frac{S}{S+T}\, .
\eeq

\paragraph{NSNS case.}

The situation is slightly more subtle in the presence of NSNS flux. The highest-weight contribution~\eqref{eq:ah-nsns-weight-four}, of weight four, vanishes at the saddle point,
\beq
 -\frac{q^2}{2}STU\,P_2(z=z_0,\zb=z_0)^2=0\, .
\eeq
Since $P_2$ vanishes linearly at the saddle point and $z-z_0=O(|S|^{-1/2})$, the quadratic fluctuations around the saddle point of the weight-four contribution scale as $S^2$. On the other hand, the weight-three contribution is homogeneous of degree two in $S,T$ and thus contributes at the same order when evaluated at the saddle point.

Consequently, to obtain the leading high-energy behavior, we need both the quadratic fluctuations of the weight-four contribution and the saddle-point value of the weight-three contribution. Let us first compute the latter for arbitrary $z,\bar z$.

\paragraph{The connected contraction.}

Following the counting in Section~\ref{sec:ansatz}, we need to consider the contractions shown in Figure~\ref{fig:two-H-wick}(b), where the two cubic vertices are joined by a single propagator.

It is convenient to rescale $\xi$ by $\sqrt{\alpha'}$ and write
\beq
 \frac{\xi(u)}{\sqrt{\alpha'}}=X_0(u)+\eta(u)\, ,\qquad
 X_0(u)=-\frac{\sqrt{\alpha'}}{2} \sum_{i=1}^3 \hat k_i\log|u-z_i|^2\, ,
\eeq
where $X_0$ accounts for the contractions with the external vertices
at $(0,z,1,\infty)$ and $\eta$ has the free propagator
\bes
 \langle\eta^a(u)\eta^b(v)\rangle_0
 =-\frac12\eta^{ab}\log|u-v|^2\, .
\ees
Keeping the term linear in $\eta$ from the cubic interaction~\eqref{eq:ah-cubic}
and integrating by parts, we obtain
\beq\label{eq:ah-cubic-linear}
 \left.S_3^{(B)}\right|_{\text{linear in }\eta}
 =-\frac{2q\sqrt{\alpha'}}{R_{\rm AdS}}\int\rmd^2u\,\eta\cdot J\, ,
 \qquad J=\partial X_0\times\bar\partial X_0\, ,
\eeq
where $(v\times w)^a=\epsilon^a{}_{bc}v^bw^c$. Contracting the two $\eta$ fields in
$\tfrac12(S_3^{(B)})^2$, at order $\alpha'/R_{\rm AdS}^2$ we find
\beq\label{eq:ah-connected}
\begin{aligned}
 \cC_{1,4}^{\mathrm{NSNS},[3]}&=-q^2\cC_{HH}\, ,\\
 \cC_{HH}&=\int\rmd^2u\,\rmd^2v\,\log|u-v|^2\,J(u)\cdot J(v)\, .
\end{aligned}
\eeq

The integral over $v$ is precisely the dilogarithm integral~\eqref{eq:soft-P2},
\beq
 \int\rmd^2v\,\log|u-v|^2J(v)
 =\frac{\alpha'}{4}\sum_{1\leq i<j\leq3}
 (\hat k_i\times \hat k_j)
 P_2\left(\frac{u-z_i}{z_j-z_i},
 \frac{\bar u-\bar z_i}{\bar z_j-\bar z_i}\right).
\eeq
For the remaining integral, we map the two pairs of punctures to $(0,1)$
and $(0,a)$, with $a\in\mathbb C$, and use
\beq\label{eq:ah-p2-integral}
 \int_{\mathbb C}\rmd^2u\,P_2(u,\bar u)
 \left[\frac{1}{u(\bar u-\bar a)}-\frac{1}{(u-a)\bar u}\right]=2\cL_{010}(a)-\cL_{001}(a)-\cL_{100}(a)\, .
\eeq

As in Appendix~\ref{app:highest-weight}, the two insertions already carry a factor of $\alpha'/R_{\rm AdS}^2$, so it suffices to perform the leading-order Mellin and Borel transforms. These give
\beq
 \hat k_i^2\to0\, ,\qquad
 (\hat k_1\cdot \hat k_2,\hat k_2\cdot \hat k_3,\hat k_1\cdot \hat k_3)
 \to\frac{2}{\alpha'}(S,T,U)\, .
\eeq
Summing over the pairs of punctures and using the crossing relations of
the SVMPLs, we obtain
\beq\label{eq:ah-hh-words}
\begin{aligned}
 \cC_{HH}={}&6S^2\zeta(3)\\
 &+\frac{S(S+2T)}{2}\big(\cL_{001}+\cL_{100}-2\cL_{010}\big)\\
 &+\frac{T(2S+T)}{2}\big(\cL_{011}+\cL_{110}-2\cL_{101}\big)\, .
\end{aligned}
\eeq
Using the shuffle identities, we can express this result in terms of
the pure RR contribution~\eqref{eq:ah-cws} as
\beq\label{eq:ah-hh}
 \cC_{HH}=3\cC_{\rm ws}
 -\frac12(S\cL_0+T\cL_1)
 \big(S\cL_0^2+2U\cL_0\cL_1+T\cL_1^2\big)\, .
\eeq

\paragraph{Comparison with the worldsheet bootstrap.}

Before taking the high-energy limit, we can compare this result directly
with the worldsheet bootstrap for arbitrary $z,\bar z$.
In Appendix~\ref{app:bootstrap-comparison} we retained only the first
line of~\eqref{eq:ah-ibp}. To extract the weight-three contribution
proportional to $q^2$, we now need the second line,
\bes
 (D_z+D_{\bar z})\big(T\cG_{SU}^{[4]}-S\cG_{UT}^{[4]}\big)\, ,
\ees
where the superscript denotes the weight-four contribution, including
its factor of $q^2$. The last line of~\eqref{eq:ah-ibp} contributes
only at weight two in this sector.

After differentiation, we integrate by parts once more to eliminate the
remaining explicit factors of $z,\bar z$. For instance, for a word $W$
of length three, we have up to terms of weight two
\bes
\begin{aligned}
 D_z\cL_{0W}&=(1-z)\cL_W\simeq-\frac{T}{U}\cL_W\, ,\\
 D_z\cL_{1W}&=-z\cL_W\simeq\frac{S}{U}\cL_W\, .
\end{aligned}
\ees
The arguments of the SVMPLs remain arbitrary. Repeating the calculation
of Appendix~\ref{app:bootstrap-comparison} for the three correlators
in~\eqref{eq:ah-bootstrap-match}, we find
\beq\label{eq:ah-hh-bootstrap}
 \left[(D_z+D_{\bar z})\big(T\cG_{SU}^{[4]}-S\cG_{UT}^{[4]}\big)
 \right]_{\rm IBP}^{[3]}
 =\frac{q^2}{2}\big(C_sTU+C_tSU+C_uST\big)\cC_{HH}\, ,
\eeq
where the bracket denotes the weight-three part after integration by
parts. This agrees precisely with the connected contraction~\eqref{eq:ah-connected}
for arbitrary KK charges.

\paragraph{Evaluation at the saddle point.}

We can now take the high-energy limit. Following Section~\ref{sec:high},
we write
\bes
 L_0=\log|z_0|^2\, ,\qquad L_1=\log|1-z_0|^2\, ,\qquad
 \cS^{(0)}=SL_0+TL_1\, .
\ees
Expanding $P_2$ around the saddle point gives
\bes
 P_2(z,\bar z)=-\frac{U\cS^{(0)}}{ST}
 (\delta z-\delta\bar z)+\cdots\, ,
\ees
where $\delta z=z-z_0$ and $\delta\bar z=\bar z-z_0$.
Using the Gaussian integration $\langle(\delta z-\delta\bar z)^2\rangle=2ST/U^3$, we obtain
\beq\label{eq:ah-square-saddle}
 -\frac{q^2}{2}STU\,\langle P_2^2\rangle
 \simeq-q^2\big(\cS^{(0)}\big)^2\, .
\eeq
The weight-three contribution can simply be evaluated at the saddle
point. Combining~\eqref{eq:ah-hh} and~\eqref{eq:ah-square-saddle}, we
arrive at
\beq\label{eq:ah-high-even}
\begin{aligned}
 W_q&=W_0-q^2\cC_{HH}(S,T;z_0,z_0)-q^2\big(\cS^{(0)}\big)^2\\
 &=(1-3q^2)W_0+q^2\cS^{(0)}
 \left[\frac12\big(SL_0^2+2UL_0L_1+TL_1^2\big)-\cS^{(0)}\right]\, ,
\end{aligned}
\eeq
in perfect agreement with~\eqref{eq:high-even}.

\bibliographystyle{JHEP}
\bibliography{AdSMixDraft.bib}

\providecommand{\href}[2]{#2}\begingroup\raggedright\begin{thebibliography}{10}

\bibitem{Maldacena:1997re}
J.~M. Maldacena, \emph{{The Large $N$ limit of superconformal field theories and supergravity}}, \href{https://doi.org/10.1023/A:1026654312961}{\emph{Int. J. Theor. Phys.} {\bfseries 38} (1999) 1113} [\href{https://arxiv.org/abs/hep-th/9711200}{{\ttfamily hep-th/9711200}}].

\bibitem{Berkovits:2000fe}
N.~Berkovits, \emph{{Super Poincare covariant quantization of the superstring}}, \href{https://doi.org/10.1088/1126-6708/2000/04/018}{\emph{JHEP} {\bfseries 04} (2000) 018} [\href{https://arxiv.org/abs/hep-th/0001035}{{\ttfamily hep-th/0001035}}].

\bibitem{Alday:2026xfe}
L.~F. Alday, T.~Fleury, T.~Hansen, L.~N.~S. Martins and D.~Zavaleta, \emph{{Scattering amplitudes in AdS$_5\times$ S$^5$ from the pure spinor superstring}},  \href{https://arxiv.org/abs/2611.29622}{{\ttfamily 2611.29622}}.

\bibitem{Alday:2026pij}
L.~F. Alday and T.~Hansen, \emph{{AdS Virasoro-Shapiro from the Worldsheet}},  \href{https://arxiv.org/abs/2612.07797}{{\ttfamily 2612.07797}}.

\bibitem{Green:1981yb}
M.~B. Green and J.~H. Schwarz, \emph{{Supersymmetrical String Theories}}, \href{https://doi.org/10.1016/0370-2693(82)91110-8}{\emph{Phys. Lett. B} {\bfseries 109} (1982) 444}.

\bibitem{Bena:2003wd}
I.~Bena, J.~Polchinski and R.~Roiban, \emph{{Hidden Symmetries of the AdS$_5 \times S^5$ Superstring}}, \href{https://doi.org/10.1103/PhysRevD.69.046002}{\emph{Phys. Rev. D} {\bfseries 69} (2004) 046002} [\href{https://arxiv.org/abs/hep-th/0305116}{{\ttfamily hep-th/0305116}}].

\bibitem{Metsaev:1998it}
R.~R. Metsaev and A.~A. Tseytlin, \emph{{Type IIB superstring action in AdS(5) x S**5 background}}, \href{https://doi.org/10.1016/S0550-3213(98)00570-7}{\emph{Nucl. Phys. B} {\bfseries 533} (1998) 109} [\href{https://arxiv.org/abs/hep-th/9805028}{{\ttfamily hep-th/9805028}}].

\bibitem{Gromov:2013pga}
N.~Gromov, V.~Kazakov, S.~Leurent and D.~Volin, \emph{{Quantum Spectral Curve for Planar $\mathcal{N} = 4$ Super-Yang-Mills Theory}}, \href{https://doi.org/10.1103/PhysRevLett.112.011602}{\emph{Phys. Rev. Lett.} {\bfseries 112} (2014) 011602} [\href{https://arxiv.org/abs/1305.1939}{{\ttfamily 1305.1939}}].

\bibitem{Ekhammar:2026sli}
S.~Ekhammar, A.~Georgoudis and N.~Gromov, \emph{{Structure Constants of Planar N=4 SYM at Any Coupling}},  \href{https://arxiv.org/abs/2611.21843}{{\ttfamily 2611.21843}}.

\bibitem{Alday:2026jkn}
L.~F. Alday, S.~M. Chester, K.~Naderi and D.-l. Zhong, \emph{{Strong coupling spectrum of $\mathrm{AdS}_3\times \mathrm{S}^3$ from string field theory}},  \href{https://arxiv.org/abs/2609.19266}{{\ttfamily 2609.19266}}.

\bibitem{Cho:2026kue}
M.~Cho, J.~Gomide, J.~Scheinpflug and X.~Yin, \emph{{$AdS$ Leading Regge Trajectory from String Field Theory}},  \href{https://arxiv.org/abs/2611.31678}{{\ttfamily 2611.31678}}.

\bibitem{Cho:2026agh}
M.~Cho, J.~Gomide, R.~S. Pitombo and J.~Scheinpflug, \emph{{AdS Boundary Correlators from String Field Theory}},  \href{https://arxiv.org/abs/2612.35648}{{\ttfamily 2612.35648}}.

\bibitem{Alday:2023jdk}
L.~F. Alday, T.~Hansen and J.~A. Silva, \emph{{Emergent Worldsheet for the AdS Virasoro-Shapiro Amplitude}}, \href{https://doi.org/10.1103/PhysRevLett.131.161603}{\emph{Phys. Rev. Lett.} {\bfseries 131} (2023) 161603} [\href{https://arxiv.org/abs/2305.03593}{{\ttfamily 2305.03593}}].

\bibitem{Penedones:2010ue}
J.~Penedones, \emph{{Writing CFT correlation functions as AdS scattering amplitudes}}, \href{https://doi.org/10.1007/JHEP03(2011)025}{\emph{JHEP} {\bfseries 03} (2011) 025} [\href{https://arxiv.org/abs/1011.1485}{{\ttfamily 1011.1485}}].

\bibitem{Alday:2022uxp}
L.~F. Alday, T.~Hansen and J.~A. Silva, \emph{{AdS Virasoro-Shapiro from dispersive sum rules}}, \href{https://doi.org/10.1007/JHEP10(2022)036}{\emph{JHEP} {\bfseries 10} (2022) 036} [\href{https://arxiv.org/abs/2204.07542}{{\ttfamily 2204.07542}}].

\bibitem{Alday:2022xwz}
L.~F. Alday, T.~Hansen and J.~A. Silva, \emph{{AdS Virasoro-Shapiro from single-valued periods}}, \href{https://doi.org/10.1007/JHEP12(2022)010}{\emph{JHEP} {\bfseries 12} (2022) 010} [\href{https://arxiv.org/abs/2209.06223}{{\ttfamily 2209.06223}}].

\bibitem{Alday:2023mvu}
L.~F. Alday and T.~Hansen, \emph{{The AdS Virasoro-Shapiro amplitude}}, \href{https://doi.org/10.1007/JHEP10(2023)023}{\emph{JHEP} {\bfseries 10} (2023) 023} [\href{https://arxiv.org/abs/2306.12786}{{\ttfamily 2306.12786}}].

\bibitem{Fardelli:2023fyq}
G.~Fardelli, T.~Hansen and J.~A. Silva, \emph{{AdS Virasoro-Shapiro amplitude with KK modes}}, \href{https://doi.org/10.1007/JHEP11(2023)064}{\emph{JHEP} {\bfseries 11} (2023) 064} [\href{https://arxiv.org/abs/2308.03683}{{\ttfamily 2308.03683}}].

\bibitem{Wang:2025pjo}
B.~Wang, D.~Wu and E.~Y. Yuan, \emph{{Kaluza-Klein AdS Virasoro-Shapiro Amplitude near Flat Space}}, \href{https://doi.org/10.1103/v72s-rv7y}{\emph{Phys. Rev. Lett.} {\bfseries 135} (2025) 041603} [\href{https://arxiv.org/abs/2503.01964}{{\ttfamily 2503.01964}}].

\bibitem{Alday:2026ukh}
L.~F. Alday, \emph{{Worldsheet Factorisation and String Scattering in AdS}},  \href{https://arxiv.org/abs/2612.28047}{{\ttfamily 2612.28047}}.

\bibitem{Ekhammar:2026deo}
S.~Ekhammar, A.~Georgoudis, N.~Gromov and T.~Hansen, \emph{{AdS Virasoro-Shapiro Order 3: Return of the Integrability}},  \href{https://arxiv.org/abs/2612.29535}{{\ttfamily 2612.29535}}.

\bibitem{Ekhammar:2026pxr}
S.~Ekhammar, A.~Georgoudis, N.~Gromov and T.~Hansen, \emph{{AdS Virasoro-Shapiro Order 4: A New Hope}},  \href{https://arxiv.org/abs/2612.35480}{{\ttfamily 2612.35480}}.

\bibitem{Chester:2024esn}
S.~M. Chester, T.~Hansen and D.-l. Zhong, \emph{{The type IIA Virasoro-Shapiro amplitude in AdS$_{4}$ {\texttimes} CP$^{3}$ from ABJM theory}}, \href{https://doi.org/10.1007/JHEP05(2025)040}{\emph{JHEP} {\bfseries 05} (2025) 040} [\href{https://arxiv.org/abs/2412.08689}{{\ttfamily 2412.08689}}].

\bibitem{Alday:2024yax}
L.~F. Alday, S.~M. Chester, T.~Hansen and D.-l. Zhong, \emph{{The AdS Veneziano amplitude at small curvature}}, \href{https://doi.org/10.1007/JHEP05(2024)322}{\emph{JHEP} {\bfseries 05} (2024) 322} [\href{https://arxiv.org/abs/2403.13877}{{\ttfamily 2403.13877}}].

\bibitem{Alday:2024ksp}
L.~F. Alday and T.~Hansen, \emph{{Single-valuedness of the AdS Veneziano amplitude}}, \href{https://doi.org/10.1007/JHEP08(2024)108}{\emph{JHEP} {\bfseries 08} (2024) 108} [\href{https://arxiv.org/abs/2404.16084}{{\ttfamily 2404.16084}}].

\bibitem{Wang:2025owf}
B.~Wang, \emph{{Bootstrap AdS Veneziano amplitude with arbitrary Kaluza-Klein modes}}, \href{https://doi.org/10.1007/JHEP02(2026)201}{\emph{JHEP} {\bfseries 02} (2026) 201} [\href{https://arxiv.org/abs/2508.14968}{{\ttfamily 2508.14968}}].

\bibitem{Chester:2026lro}
S.~M. Chester, R.~Dempsey, P.~Ferrero and D.~R. Pavarini, \emph{{AdS$_4$ Veneziano amplitudes from flavored ABJM}},  \href{https://arxiv.org/abs/2612.22412}{{\ttfamily 2612.22412}}.

\bibitem{Cavaglia:2014exa}
A.~Cavagli{\`a}, D.~Fioravanti, N.~Gromov and R.~Tateo, \emph{{Quantum Spectral Curve of the $\mathcal N=$ 6 Supersymmetric Chern-Simons Theory}}, \href{https://doi.org/10.1103/PhysRevLett.113.021601}{\emph{Phys. Rev. Lett.} {\bfseries 113} (2014) 021601} [\href{https://arxiv.org/abs/1403.1859}{{\ttfamily 1403.1859}}].

\bibitem{Gromov:2014bva}
N.~Gromov, F.~Levkovich-Maslyuk, G.~Sizov and S.~Valatka, \emph{{Quantum spectral curve at work: from small spin to strong coupling in $ \mathcal{N} $ = 4 SYM}}, \href{https://doi.org/10.1007/JHEP07(2014)156}{\emph{JHEP} {\bfseries 07} (2014) 156} [\href{https://arxiv.org/abs/1402.0871}{{\ttfamily 1402.0871}}].

\bibitem{Binder:2019jwn}
D.~J. Binder, S.~M. Chester, S.~S. Pufu and Y.~Wang, \emph{{$ \mathcal{N} $ = 4 Super-Yang-Mills correlators at strong coupling from string theory and localization}}, \href{https://doi.org/10.1007/JHEP12(2019)119}{\emph{JHEP} {\bfseries 12} (2019) 119} [\href{https://arxiv.org/abs/1902.06263}{{\ttfamily 1902.06263}}].

\bibitem{Chester:2020dja}
S.~M. Chester and S.~S. Pufu, \emph{{Far beyond the planar limit in strongly-coupled $ \mathcal{N} $ = 4 SYM}}, \href{https://doi.org/10.1007/JHEP01(2021)103}{\emph{JHEP} {\bfseries 01} (2021) 103} [\href{https://arxiv.org/abs/2003.08412}{{\ttfamily 2003.08412}}].

\bibitem{Binder:2019mpb}
D.~J. Binder, S.~M. Chester and S.~S. Pufu, \emph{{AdS$_{4}$/CFT$_{3}$ from weak to strong string coupling}}, \href{https://doi.org/10.1007/JHEP01(2020)034}{\emph{JHEP} {\bfseries 01} (2020) 034} [\href{https://arxiv.org/abs/1906.07195}{{\ttfamily 1906.07195}}].

\bibitem{Behan:2023fqq}
C.~Behan, S.~M. Chester and P.~Ferrero, \emph{{Gluon scattering in AdS at finite string coupling from localization}}, \href{https://doi.org/10.1007/JHEP02(2024)042}{\emph{JHEP} {\bfseries 02} (2024) 042} [\href{https://arxiv.org/abs/2305.01016}{{\ttfamily 2305.01016}}].

\bibitem{Chester:2022sqb}
S.~M. Chester, \emph{{Bootstrapping 4d $ \mathcal{N} $ = 2 gauge theories: the case of SQCD}}, \href{https://doi.org/10.1007/JHEP01(2023)107}{\emph{JHEP} {\bfseries 01} (2023) 107} [\href{https://arxiv.org/abs/2205.12978}{{\ttfamily 2205.12978}}].

\bibitem{Seiberg:1999xz}
N.~Seiberg and E.~Witten, \emph{{The D1 / D5 system and singular CFT}}, \href{https://doi.org/10.1088/1126-6708/1999/04/017}{\emph{JHEP} {\bfseries 04} (1999) 017} [\href{https://arxiv.org/abs/hep-th/9903224}{{\ttfamily hep-th/9903224}}].

\bibitem{David:2002wn}
J.~R. David, G.~Mandal and S.~R. Wadia, \emph{{Microscopic formulation of black holes in string theory}}, \href{https://doi.org/10.1016/S0370-1573(02)00271-5}{\emph{Phys. Rept.} {\bfseries 369} (2002) 549} [\href{https://arxiv.org/abs/hep-th/0203048}{{\ttfamily hep-th/0203048}}].

\bibitem{Aharony:2024fid}
O.~Aharony and E.~Y. Urbach, \emph{{Type II string theory on AdS3{\texttimes}S3{\texttimes}T4 and symmetric orbifolds}}, \href{https://doi.org/10.1103/PhysRevD.110.046028}{\emph{Phys. Rev. D} {\bfseries 110} (2024) 046028} [\href{https://arxiv.org/abs/2406.14605}{{\ttfamily 2406.14605}}].

\bibitem{Berkovits:1999im}
N.~Berkovits, C.~Vafa and E.~Witten, \emph{{Conformal field theory of AdS background with Ramond-Ramond flux}}, \href{https://doi.org/10.1088/1126-6708/1999/03/018}{\emph{JHEP} {\bfseries 03} (1999) 018} [\href{https://arxiv.org/abs/hep-th/9902098}{{\ttfamily hep-th/9902098}}].

\bibitem{Giveon:1998ns}
A.~Giveon, D.~Kutasov and N.~Seiberg, \emph{{Comments on string theory on AdS(3)}}, \href{https://doi.org/10.4310/ATMP.1998.v2.n4.a3}{\emph{Adv. Theor. Math. Phys.} {\bfseries 2} (1998) 733} [\href{https://arxiv.org/abs/hep-th/9806194}{{\ttfamily hep-th/9806194}}].

\bibitem{Maldacena:2000hw}
J.~M. Maldacena and H.~Ooguri, \emph{{Strings in AdS(3) and SL(2,R) WZW model 1.: The Spectrum}}, \href{https://doi.org/10.1063/1.1377273}{\emph{J. Math. Phys.} {\bfseries 42} (2001) 2929} [\href{https://arxiv.org/abs/hep-th/0001053}{{\ttfamily hep-th/0001053}}].

\bibitem{Maldacena:2000kv}
J.~M. Maldacena, H.~Ooguri and J.~Son, \emph{{Strings in AdS(3) and the SL(2,R) WZW model. Part 2. Euclidean black hole}}, \href{https://doi.org/10.1063/1.1377039}{\emph{J. Math. Phys.} {\bfseries 42} (2001) 2961} [\href{https://arxiv.org/abs/hep-th/0005183}{{\ttfamily hep-th/0005183}}].

\bibitem{Maldacena:2001km}
J.~M. Maldacena and H.~Ooguri, \emph{{Strings in AdS(3) and the SL(2,R) WZW model. Part 3. Correlation functions}}, \href{https://doi.org/10.1103/PhysRevD.65.106006}{\emph{Phys. Rev. D} {\bfseries 65} (2002) 106006} [\href{https://arxiv.org/abs/hep-th/0111180}{{\ttfamily hep-th/0111180}}].

\bibitem{Chester:2024wnb}
S.~M. Chester and D.-l. Zhong, \emph{{AdS3{\texttimes}S3 Virasoro-Shapiro Amplitude with Ramond-Ramond Flux}}, \href{https://doi.org/10.1103/PhysRevLett.134.151602}{\emph{Phys. Rev. Lett.} {\bfseries 134} (2025) 151602} [\href{https://arxiv.org/abs/2412.06429}{{\ttfamily 2412.06429}}].

\bibitem{Jiang:2025oar}
H.~Jiang and D.-l. Zhong, \emph{{AdS$_{3}${\texttimes} S$^{3}$ Virasoro-Shapiro amplitude with KK modes}}, \href{https://doi.org/10.1007/JHEP02(2026)071}{\emph{JHEP} {\bfseries 02} (2026) 071} [\href{https://arxiv.org/abs/2508.06039}{{\ttfamily 2508.06039}}].

\bibitem{Jiang:2026xnh}
H.~Jiang, \emph{{D1-D5 CFT data from AdS$_{3}${\texttimes} S$^{3}$ Virasoro-Shapiro amplitude}}, \href{https://doi.org/10.1007/JHEP06(2026)077}{\emph{JHEP} {\bfseries 06} (2026) 077} [\href{https://arxiv.org/abs/2601.18646}{{\ttfamily 2601.18646}}].

\bibitem{Cavaglia:2021eqr}
A.~Cavagli{\`a}, N.~Gromov, B.~Stefa{\'n}ski, Jr., Jr. and A.~Torrielli, \emph{{Quantum Spectral Curve for AdS$_{3}$/CFT$_{2}$: a proposal}}, \href{https://doi.org/10.1007/JHEP12(2021)048}{\emph{JHEP} {\bfseries 12} (2021) 048} [\href{https://arxiv.org/abs/2109.05500}{{\ttfamily 2109.05500}}].

\bibitem{Ekhammar:2021pys}
S.~Ekhammar and D.~Volin, \emph{{Monodromy bootstrap for SU(2|2) quantum spectral curves: from Hubbard model to AdS$_{3}$/CFT$_{2}$}}, \href{https://doi.org/10.1007/JHEP03(2022)192}{\emph{JHEP} {\bfseries 03} (2022) 192} [\href{https://arxiv.org/abs/2109.06164}{{\ttfamily 2109.06164}}].

\bibitem{Cavaglia:2022xld}
A.~Cavagli{\`a}, S.~Ekhammar, N.~Gromov and P.~Ryan, \emph{{Exploring the Quantum Spectral Curve for AdS$_{3}$/CFT$_{2}$}}, \href{https://doi.org/10.1007/JHEP12(2023)089}{\emph{JHEP} {\bfseries 12} (2023) 089} [\href{https://arxiv.org/abs/2211.07810}{{\ttfamily 2211.07810}}].

\bibitem{Ekhammar:2026ykk}
S.~Ekhammar, N.~Gromov, B.~Stefa{\'n}ski, Jr. and C.~Thull, \emph{{Short Strings in Three-Dimensional Anti-de Sitter Space: From Weak to Strong Coupling}}, \href{https://doi.org/10.1103/3kxd-wjvs}{\emph{Phys. Rev. Lett.} {\bfseries 136} (2026) 251603} [\href{https://arxiv.org/abs/2601.21992}{{\ttfamily 2601.21992}}].

\bibitem{Caron-Huot:2024tzr}
S.~Caron-Huot, F.~Coronado and Z.~Zahraee, \emph{{Bootstrapping $ \mathcal{N} $ = 4 sYM correlators using integrability and localization}}, \href{https://doi.org/10.1007/JHEP05(2025)220}{\emph{JHEP} {\bfseries 05} (2025) 220} [\href{https://arxiv.org/abs/2412.00249}{{\ttfamily 2412.00249}}].

\bibitem{Taylor:2007hs}
M.~Taylor, \emph{{Matching of correlators in AdS(3) / CFT(2)}}, \href{https://doi.org/10.1088/1126-6708/2008/06/010}{\emph{JHEP} {\bfseries 06} (2008) 010} [\href{https://arxiv.org/abs/0709.1838}{{\ttfamily 0709.1838}}].

\bibitem{Rastelli:2019gtj}
L.~Rastelli, K.~Roumpedakis and X.~Zhou, \emph{{$\mathbf{AdS_3\times S^3}$ Tree-Level Correlators: Hidden Six-Dimensional Conformal Symmetry}}, \href{https://doi.org/10.1007/JHEP10(2019)140}{\emph{JHEP} {\bfseries 10} (2019) 140} [\href{https://arxiv.org/abs/1905.11983}{{\ttfamily 1905.11983}}].

\bibitem{Ferreira:2017pgt}
K.~Ferreira, M.~R. Gaberdiel and J.~I. Jottar, \emph{{Higher spins on AdS$_{3}$ from the worldsheet}}, \href{https://doi.org/10.1007/JHEP07(2017)131}{\emph{JHEP} {\bfseries 07} (2017) 131} [\href{https://arxiv.org/abs/1704.08667}{{\ttfamily 1704.08667}}].

\bibitem{Behan:2024srh}
C.~Behan and R.~S. Pitombo, \emph{{Mellin amplitudes for AdS$_{3}${\texttimes} S$^{3}$}}, \href{https://doi.org/10.1007/JHEP11(2024)059}{\emph{JHEP} {\bfseries 11} (2024) 059} [\href{https://arxiv.org/abs/2408.17420}{{\ttfamily 2408.17420}}].

\bibitem{Aprile:2020luw}
F.~Aprile and P.~Vieira, \emph{{Large $p$ explorations. From SUGRA to big STRINGS in Mellin space}}, \href{https://doi.org/10.1007/JHEP12(2020)206}{\emph{JHEP} {\bfseries 12} (2020) 206} [\href{https://arxiv.org/abs/2007.09176}{{\ttfamily 2007.09176}}].

\bibitem{Aprile:2021mvq}
F.~Aprile and M.~Santagata, \emph{{Two particle spectrum of tensor multiplets coupled to AdS3{\texttimes}S3 gravity}}, \href{https://doi.org/10.1103/PhysRevD.104.126022}{\emph{Phys. Rev. D} {\bfseries 104} (2021) 126022} [\href{https://arxiv.org/abs/2104.00036}{{\ttfamily 2104.00036}}].

\bibitem{Aprile:2025kfk}
F.~Aprile, C.~Behan, R.~S. Pitombo and M.~Santagata, \emph{{Simplicity of Mellin amplitudes for AdS3{\texttimes}S3}}, \href{https://doi.org/10.1103/6yjg-9mnz}{\emph{Phys. Rev. D} {\bfseries 112} (2025) L061902} [\href{https://arxiv.org/abs/2504.19770}{{\ttfamily 2504.19770}}].

\bibitem{Wen:2021lio}
C.~Wen and S.-Q. Zhang, \emph{{Notes on gravity multiplet correlators in AdS$_{3}$ {\texttimes} S$^{3}$}}, \href{https://doi.org/10.1007/JHEP07(2021)125}{\emph{JHEP} {\bfseries 07} (2021) 125} [\href{https://arxiv.org/abs/2106.03499}{{\ttfamily 2106.03499}}].

\bibitem{Giusto:2019pxc}
S.~Giusto, R.~Russo, A.~Tyukov and C.~Wen, \emph{{Holographic correlators in AdS$_3$ without Witten diagrams}}, \href{https://doi.org/10.1007/JHEP09(2019)030}{\emph{JHEP} {\bfseries 09} (2019) 030} [\href{https://arxiv.org/abs/1905.12314}{{\ttfamily 1905.12314}}].

\bibitem{Mack:2009mi}
G.~Mack, \emph{{D-independent representation of Conformal Field Theories in D dimensions via transformation to auxiliary Dual Resonance Models. Scalar amplitudes}},  \href{https://arxiv.org/abs/0907.2407}{{\ttfamily 0907.2407}}.

\bibitem{Dey:2017fab}
P.~Dey, K.~Ghosh and A.~Sinha, \emph{{Simplifying large spin bootstrap in Mellin space}}, \href{https://doi.org/10.1007/JHEP01(2018)152}{\emph{JHEP} {\bfseries 01} (2018) 152} [\href{https://arxiv.org/abs/1709.06110}{{\ttfamily 1709.06110}}].

\bibitem{Witten:1983ar}
E.~Witten, \emph{{Nonabelian Bosonization in Two-Dimensions}}, \href{https://doi.org/10.1007/BF01215276}{\emph{Commun. Math. Phys.} {\bfseries 92} (1984) 455}.

\bibitem{Friedan:1985ge}
D.~Friedan, E.~J. Martinec and S.~H. Shenker, \emph{{Conformal invariance, supersymmetry and string theory}}, \href{https://doi.org/10.1016/S0550-3213(86)80006-2}{\emph{Nucl. Phys. B} {\bfseries 271} (1986) 93}.

\bibitem{Kutasov:1998zh}
D.~Kutasov, F.~Larsen and R.~G. Leigh, \emph{{String theory in magnetic monopole backgrounds}}, \href{https://doi.org/10.1016/S0550-3213(99)00144-3}{\emph{Nucl. Phys. B} {\bfseries 550} (1999) 183} [\href{https://arxiv.org/abs/hep-th/9812027}{{\ttfamily hep-th/9812027}}].

\bibitem{Cho:2018nfn}
M.~Cho, S.~Collier and X.~Yin, \emph{{Strings in Ramond-Ramond Backgrounds from the Neveu-Schwarz-Ramond Formalism}}, \href{https://doi.org/10.1007/JHEP12(2020)123}{\emph{JHEP} {\bfseries 12} (2020) 123} [\href{https://arxiv.org/abs/1811.00032}{{\ttfamily 1811.00032}}].

\bibitem{Sen:2019jpm}
A.~Sen, \emph{{String Field Theory as World-sheet UV Regulator}}, \href{https://doi.org/10.1007/JHEP10(2019)119}{\emph{JHEP} {\bfseries 10} (2019) 119} [\href{https://arxiv.org/abs/1902.00263}{{\ttfamily 1902.00263}}].

\bibitem{Gaberdiel:1997ia}
M.~R. Gaberdiel and B.~Zwiebach, \emph{{Tensor constructions of open string theories. 1: Foundations}}, \href{https://doi.org/10.1016/S0550-3213(97)00580-4}{\emph{Nucl. Phys. B} {\bfseries 505} (1997) 569} [\href{https://arxiv.org/abs/hep-th/9705038}{{\ttfamily hep-th/9705038}}].

\bibitem{Sen:2016bwe}
A.~Sen, \emph{{Reality of Superstring Field Theory Action}}, \href{https://doi.org/10.1007/JHEP11(2016)014}{\emph{JHEP} {\bfseries 11} (2016) 014} [\href{https://arxiv.org/abs/1606.03455}{{\ttfamily 1606.03455}}].

\bibitem{Gaberdiel:2007vu}
M.~R. Gaberdiel and I.~Kirsch, \emph{{Worldsheet correlators in AdS(3)/CFT(2)}}, \href{https://doi.org/10.1088/1126-6708/2007/04/050}{\emph{JHEP} {\bfseries 04} (2007) 050} [\href{https://arxiv.org/abs/hep-th/0703001}{{\ttfamily hep-th/0703001}}].

\bibitem{Zamolodchikov:1986bd}
A.~B. Zamolodchikov and V.~A. Fateev, \emph{{Operator Algebra and Correlation Functions in the Two-Dimensional Wess-Zumino SU(2) x SU(2) Chiral Model}}, {\emph{Sov. J. Nucl. Phys.} {\bfseries 43} (1986) 657}.

\bibitem{Dotsenko:1990zb}
V.~S. Dotsenko, \emph{{Solving the SU(2) conformal field theory with the Wakimoto free field representation}}, \href{https://doi.org/10.1016/0550-3213(91)90424-V}{\emph{Nucl. Phys. B} {\bfseries 358} (1991) 547}.

\bibitem{Teschner:1997ft}
J.~Teschner, \emph{{On structure constants and fusion rules in the SL(2,C) / SU(2) WZNW model}}, \href{https://doi.org/10.1016/S0550-3213(99)00072-3}{\emph{Nucl. Phys. B} {\bfseries 546} (1999) 390} [\href{https://arxiv.org/abs/hep-th/9712256}{{\ttfamily hep-th/9712256}}].

\bibitem{Teschner:1999ug}
J.~Teschner, \emph{{Operator product expansion and factorization in the H+(3) WZNW model}}, \href{https://doi.org/10.1016/S0550-3213(99)00785-3}{\emph{Nucl. Phys. B} {\bfseries 571} (2000) 555} [\href{https://arxiv.org/abs/hep-th/9906215}{{\ttfamily hep-th/9906215}}].

\bibitem{Headrick:Virasoro}
M.~Headrick, ``{Virasoro.nb, a Mathematica package for the Virasoro algebra}.''

\bibitem{Brown:2004ugm}
F.~C.~S. Brown, \emph{{Polylogarithmes multiples uniformes en une variable}}, \href{https://doi.org/10.1016/j.crma.2004.02.001}{\emph{Compt. Rend. Math.} {\bfseries 338} (2004) 527}.

\bibitem{Duhr:2019tlz}
C.~Duhr and F.~Dulat, \emph{{PolyLogTools {\textemdash} polylogs for the masses}}, \href{https://doi.org/10.1007/JHEP08(2019)135}{\emph{JHEP} {\bfseries 08} (2019) 135} [\href{https://arxiv.org/abs/1904.07279}{{\ttfamily 1904.07279}}].

\bibitem{Alday:2023pzu}
L.~F. Alday, T.~Hansen and M.~Nocchi, \emph{{High Energy String Scattering in AdS}}, \href{https://doi.org/10.1007/JHEP02(2024)089}{\emph{JHEP} {\bfseries 02} (2024) 089} [\href{https://arxiv.org/abs/2312.02261}{{\ttfamily 2312.02261}}].

\bibitem{Cardona:2010qf}
C.~A. Cardona and I.~Kirsch, \emph{{Worldsheet four-point functions in $AdS_3/CFT_2$}}, \href{https://doi.org/10.1007/JHEP01(2011)015}{\emph{JHEP} {\bfseries 01} (2011) 015} [\href{https://arxiv.org/abs/1007.2720}{{\ttfamily 1007.2720}}].

\bibitem{Barone:2025vww}
E.~Barone, S.~Iguri, N.~Kovensky and J.~H. Toro, \emph{{Superstring four-point functions in AdS$_{3}${\texttimes} S$^{3}${\texttimes} T$^{4}$}}, \href{https://doi.org/10.1007/JHEP03(2026)119}{\emph{JHEP} {\bfseries 03} (2026) 119} [\href{https://arxiv.org/abs/2510.15732}{{\ttfamily 2510.15732}}].

\bibitem{Eberhardt:2019ywk}
L.~Eberhardt, M.~R. Gaberdiel and R.~Gopakumar, \emph{{Deriving the AdS$_{3}$/CFT$_{2}$ correspondence}}, \href{https://doi.org/10.1007/JHEP02(2020)136}{\emph{JHEP} {\bfseries 02} (2020) 136} [\href{https://arxiv.org/abs/1911.00378}{{\ttfamily 1911.00378}}].

\bibitem{Dei:2021yom}
A.~Dei and L.~Eberhardt, \emph{{String correlators on AdS$_{3}$: four-point functions}}, \href{https://doi.org/10.1007/JHEP09(2021)209}{\emph{JHEP} {\bfseries 09} (2021) 209} [\href{https://arxiv.org/abs/2107.01481}{{\ttfamily 2107.01481}}].

\bibitem{Dei:2022pkr}
A.~Dei and L.~Eberhardt, \emph{{String correlators on $\text{AdS}_3$: Analytic structure and dual CFT}}, \href{https://doi.org/10.21468/SciPostPhys.13.3.053}{\emph{SciPost Phys.} {\bfseries 13} (2022) 053} [\href{https://arxiv.org/abs/2203.13264}{{\ttfamily 2203.13264}}].

\bibitem{Iguri:2026lxp}
S.~Iguri, N.~Kovensky and J.~H. Toro, \emph{{Knizhnik-Zamolodchikov equations and the analytic structure of strings in AdS$_{3}$}}, \href{https://doi.org/10.1007/JHEP12(2026)057}{\emph{JHEP} {\bfseries 12} (2026) 057} [\href{https://arxiv.org/abs/2609.35495}{{\ttfamily 2609.35495}}].

\bibitem{Dei:2021xgh}
A.~Dei and L.~Eberhardt, \emph{{String correlators on AdS$_{3}$: three-point functions}}, \href{https://doi.org/10.1007/JHEP08(2021)025}{\emph{JHEP} {\bfseries 08} (2021) 025} [\href{https://arxiv.org/abs/2105.12130}{{\ttfamily 2105.12130}}].

\bibitem{Alexanian:2023}
S.~Alexanian and A.~Kuznetsov, \emph{{On the Barnes double gamma function}}, \href{https://doi.org/10.1080/10652469.2023.2238115}{\emph{Integral Transforms Spec. Funct.} {\bfseries 34} (2023) } [\href{https://arxiv.org/abs/2208.13876}{{\ttfamily 2208.13876}}].

\bibitem{Billingham:1997}
J.~Billingham and A.~C. King, \emph{{Uniform asymptotic expansions for the Barnes double gamma function}}, \href{https://doi.org/10.1098/rspa.1997.0098}{\emph{Proc. Roy. Soc. Lond. A} {\bfseries 453} (1997) 1817}.

\bibitem{Matsumoto:2002}
K.~Matsumoto, \emph{{Asymptotic Expansions of Double Gamma-Functions and Related Remarks}},  in \emph{Analytic Number Theory} (C.~Jia and K.~Matsumoto, eds.), vol.~6 of \emph{Developments in Mathematics}, pp.~243--268.
\newblock Kluwer Academic Publishers, 2002.
\newblock \href{https://doi.org/10.1007/978-1-4757-3621-2_16}{DOI}.

\bibitem{Collier:2018exn}
S.~Collier, Y.~Gobeil, H.~Maxfield and E.~Perlmutter, \emph{{Quantum Regge Trajectories and the Virasoro Analytic Bootstrap}}, \href{https://doi.org/10.1007/JHEP05(2019)212}{\emph{JHEP} {\bfseries 05} (2019) 212} [\href{https://arxiv.org/abs/1811.05710}{{\ttfamily 1811.05710}}].

\bibitem{Benjamin:2024cvv}
N.~Benjamin, S.~Collier, A.~Maloney and V.~Meruliya, \emph{{Resurgence in Liouville theory}}, \href{https://doi.org/10.1007/JHEP01(2025)038}{\emph{JHEP} {\bfseries 01} (2025) 038} [\href{https://arxiv.org/abs/2408.14574}{{\ttfamily 2408.14574}}].

\bibitem{Lunin:2000yv}
O.~Lunin and S.~D. Mathur, \emph{{Correlation functions for M**N / S(N) orbifolds}}, \href{https://doi.org/10.1007/s002200100431}{\emph{Commun. Math. Phys.} {\bfseries 219} (2001) 399} [\href{https://arxiv.org/abs/hep-th/0006196}{{\ttfamily hep-th/0006196}}].

\bibitem{Lunin:2001pw}
O.~Lunin and S.~D. Mathur, \emph{{Three point functions for M(N) / S(N) orbifolds with N=4 supersymmetry}}, \href{https://doi.org/10.1007/s002200200638}{\emph{Commun. Math. Phys.} {\bfseries 227} (2002) 385} [\href{https://arxiv.org/abs/hep-th/0103169}{{\ttfamily hep-th/0103169}}].

\bibitem{Dabholkar:2007ey}
A.~Dabholkar and A.~Pakman, \emph{{Exact chiral ring of AdS(3) / CFT(2)}}, \href{https://doi.org/10.4310/ATMP.2009.v13.n2.a2}{\emph{Adv. Theor. Math. Phys.} {\bfseries 13} (2009) 409} [\href{https://arxiv.org/abs/hep-th/0703022}{{\ttfamily hep-th/0703022}}].

\end{thebibliography}\endgroup

\end{document}